\documentclass{article}

\usepackage{arxiv}

\usepackage{amssymb, amsthm}
\usepackage{physics, siunitx}
\DeclareSIUnit{\pressurebar}{bar}
\usepackage{isomath}
\usepackage{mathtools}
\usepackage{caption}
\usepackage{suffix}
\usepackage[referable]{threeparttablex}
\usepackage{multirow}
\usepackage{xspace}
\usepackage[section]{placeins}
\usepackage{dirtree}
\usepackage{mathrsfs}

\usepackage{algorithm}
\usepackage[noend]{algpseudocode}
    \algnewcommand{\TRUE}{\textbf{true}}
    \algnewcommand{\FALSE}{\textbf{false}}
    \algnewcommand{\OR}{\textbf{ or }}
    \algnewcommand{\AND}{\textbf{ and }}
    \algnewcommand{\VAR}{\texttt}

\usepackage{enumitem}
\usepackage{appendix}
    \let\appendixpagenameorig\appendixpagename
    \renewcommand{\appendixpagename}{\centering\Large\appendixpagenameorig}

\usepackage{graphicx}
\usepackage{tikz}
\usetikzlibrary{shapes, arrows, arrows.meta, chains, positioning, decorations.pathmorphing,decorations.pathreplacing, matrix, patterns}
\usepackage[
    pdfencoding=unicode,
    psdextra,
    colorlinks,
]{hyperref}
\hypersetup{
    pdftitle={meltPoolFoam: An open-source solver for the simulation of melt pool dynamics and material redistribution in laser melting},
    pdfauthor={Daniil V. Panov, Oleg A. Rogozin, Oleg V. Vasilyev},
    colorlinks=true,
    allcolors = {blue!50!black}
}

\newcounter{RayTracing}
\newcommand{\RTcase}{\Comment{\refstepcounter{RayTracing}Case \theRayTracing}}

\newcommand{\tran}{\mathsf{T}}

\DeclareSIUnit{\wtpercent}{wt\%}
\newcommand{\mysi}[1]{\si[per-mode=reciprocal]{#1}}

\NewDocumentCommand{\myoverbracetext}{m}{\text{#1}\\}
\NewDocumentCommand\myoverbrace{ O{\int} m >{\SplitList{\\}}m }
{%
    \overbrace{\vphantom{#1}#2}^{\substack{\ProcessList{#3}{\myoverbracetext}}}
}
\NewDocumentCommand{\myunderbracetext}{m}{\text{#1}\\}
\NewDocumentCommand\myunderbrace{ O{\int} m >{\SplitList{\\}}m }
{%
    \underbrace{\vphantom{#1}#2}_{\substack{\ProcessList{#3}{\myunderbracetext}}}
}

\newcommand\Dv[2][]{\frac{\mathrm{D}#1}{\mathrm{D}#2}}
\WithSuffix\newcommand\Dv*[2][]{\mathrm{D}#1/\mathrm{D}#2}

\newcommand{\gradf}[1]{\grad_{\!\! #1}}

\newcommand{\Abso}{A}
\newcommand{\Refl}{R}
\newcommand{\sol}{\text{S}}
\newcommand{\liq}{\text{L}}
\newcommand{\met}{\text{M}}
\newcommand{\gas}{\text{G}}
\newcommand{\boil}{\text{b}}
\newcommand{\melt}{\text{m}}
\newcommand{\laser}{\ell}

\newcommand{\fus}{\text{fus}}
\newcommand{\fusion}[1]{{#1}_\fus}
\newcommand{\evapor}[1]{{#1}_\text{vap}}
\newcommand{\newt}[1]{{#1}^{n+1}}
\newcommand{\oldt}[1]{{#1}^{n}}
\newcommand{\oldi}[1]{{#1}^{*}}
\newcommand{\zeri}[1]{{#1}^{0}}
\newcommand{\average}[1]{\langle #1 \rangle}

\newcommand{\corr}{\text{corr}}
\newcommand{\sigm}{\mathcal{S}}

\newcommand{\reference}{\text{ref}}

\newcommand{\bv}{\vb*{v}}
\newcommand{\bn}{\vu*{n}}
\newcommand{\bs}{\vu*{s}}

\newcommand{\bx}{\vb*{x}}

\newcommand{\bp}{\vb*{p}}
\newcommand{\btau}{\tensorsym{\tau}}

\newcommand{\phiM}{\phi_{\liq\met}}

\newcommand{\axissi}[1]{[\si{#1}]}

\title{meltPoolFoam: An open-source solver for the simulation of melt pool dynamics and material redistribution in laser melting}

\author{%
  \begin{tabular}{@{}c@{\hspace{2.5em}}c@{\hspace{2.5em}}c@{}}
    \textbf{Daniil V. Panov}\,\textsuperscript{a,}\thanks{Corresponding authors.} &
    \textbf{Oleg A. Rogozin}\,\textsuperscript{a,b} &
    \textbf{Oleg V. Vasilyev}\,\textsuperscript{a,}\footnotemark[1] \\[3pt]
    \small\texttt{Daniil.Panov@skoltech.ru} &
    \small\texttt{oleg.rogozin@phystech.edu} &
    \small\texttt{O.Vasilyev@skoltech.ru}
  \end{tabular}\\[10pt]
  \textsuperscript{a}\,Center for Materials Technologies,\\
  Skolkovo Institute of Science and Technology, Moscow, Russia\\[5pt]
  \textsuperscript{b}\,Federal Research Center ``Computer Science and Control'',\\
  Russian Academy of Sciences, Moscow, Russia%
}
\makeatletter
\renewcommand{\@maketitle}{%
  \vbox{%
    \hsize\textwidth
    \linewidth\hsize
    \vskip 0.05in
    \hrule height 2\p@
    \vskip 0.15in
    \vskip -\parskip%
    \centering
    {\LARGE\sc \@title\par}
    \vskip 0.18in
    \vskip -\parskip
    \hrule height 2\p@
    \vskip 0.26in
    \@author\par
    \vskip 0.2in \@minus 0.05in \center{\today} \vskip 0.1in
  }
}
\makeatother

\begin{document}
\vspace*{-0.25in}
\maketitle

\begin{abstract}
An open-source OpenFOAM-based solver, \texttt{meltPoolFoam}, is introduced for the simulation of laser-induced melt pool dynamics and material redistribution. In evaporation-dominated regimes, typical for laser welding and powder bed fusion, a novel ray-tracing algorithm, tightly coupled with the geometric volume-of-fluid method, captures beam propagation and multiple reflections on the reconstructed free surface, while the sub-surface temperature reconstruction provides an accurate evaluation of the interface temperature that governs the recoil pressure and evaporative cooling. In thermocapillary-dominated regimes, typical for laser polishing and structuring by remelting, the temperature-dependent density is combined with a dedicated mass-correction procedure and advanced curvature evaluation methods to resolve the micrometer-scale surface deformation. The solver is validated against experimental data on pulsed, single-track, and multiple-track laser melting of three alloys, covering the thermocapillary-dominated and evaporation-dominated regimes. The source code of the solver is publicly available for independent use and community-driven development.
\end{abstract}

\begingroup
\small
\setlength{\parskip}{2pt}
\setlength{\parindent}{0pt}
\section*{Program summary}

\textbf{Program title:} \texttt{meltPoolFoam}

\textbf{CPC Library link to program files:} To be added by the Technical Editor.

\textbf{Developer's repository link:} \url{https://github.com/meltPoolFoam/meltPoolFoam}

\textbf{Licensing provisions:} GNU General Public License 3 (GPLv3)

\textbf{Programming language:} C++

\textbf{Nature of problem:} Laser-induced melting and material redistribution with coupled heat transfer, phase change, molten-metal flow, free-surface deformation, and evaporation. The solver covers thermocapillary-dominated melting and evaporation-dominated keyhole formation, including multiple beam reflections and volumetric expansion.

\textbf{Solution method:} The coupled conservation equations are solved by the finite-volume method with geometric volume-of-fluid interface capturing and an enthalpy formulation for melting and solidification. Ray tracing on the reconstructed interface evaluates Fresnel absorption and multiple reflections. Sub-surface temperature reconstruction determines evaporative cooling and recoil pressure, while mass correction accounts for volumetric expansion and shrinkage.
\endgroup
\clearpage

\section{Introduction}
\label{sec:introduction}

Modern manufacturing technologies, including laser welding, additive manufacturing, and laser surface processing, rely on a focused laser beam to melt the material locally. In each of these processes, the redistribution of molten metal can be controlled by varying technical parameters such as the laser power, beam diameter or scan speed. The dynamics of the resulting melt pool are governed by the combined effects of melting and solidification, capillary- and thermocapillary-driven convection, evaporation-induced recoil pressure, and thermal expansion and shrinkage. Since these phenomena are coupled and occur over disparate spatial and temporal scales, it is difficult to predict the outcome of laser melting for given processing conditions. In particular, the flow of molten metal redistributes heat within the melt pool, thereby affecting the extent of melting, and contributes to the deformation of the free surface.

Numerical simulation has become an essential tool for predicting the outcome of laser melting. In the mesoscale models considered in this work, heat transfer, fluid flow, and free-surface deformation are treated as coupled processes at the scale of an individual melt pool, allowing the processing conditions to be related to the resulting material redistribution. This predictive capability has attracted broad interest in both academic and industrial research communities~\cite{DAL20162,King2015}. In laser powder bed fusion, simulations are used to relate the formation of pores and surface defects to the processing conditions, providing a basis for strategies to reduce these defects~\cite{Khairallah2016SLMSimulation}. In laser welding, thermal--fluid models are used to predict keyhole penetration and process-induced porosity, allowing their influence on weld integrity to be assessed~\cite{Panwisawas2017Keyhole}. In laser polishing, the surface topography can be estimated in advance for a given alloy by combining numerical simulation with data assimilation~\cite{Panov2026DataAsimilation}.

Melt pool simulation has been advanced by a number of research groups~\cite{Khairallah2016SLMSimulation,Zakirov2020EBMSimulation,Ebrahimi2020} using diverse modeling approaches. These include the lattice Boltzmann method~\cite{Korner2013LBM}, smoothed particle hydrodynamics~\cite{Meier2021SPH}, the mass-of-fluid method~\cite{Zenz2024MassOfFluid}, and hybrid sharp--diffuse interface models~\cite{Much2026MeltPoolDG}. Among commercial computational fluid dynamics platforms, FLOW-3D offers dedicated modules for additive manufacturing and welding~\cite{Flow3DOnline}. Many of these computational tools, however, have been developed as proprietary or closed-source codes. Although the scientific advances they embody reach the broader research community through publications, access to the underlying source code remains restricted, limiting independent scrutiny, reproducibility, and further development.

Open-source solvers, by contrast, enable independent verification, promote reproducibility, and allow researchers to adapt and extend the code to their specific needs. These benefits are particularly important in multiphysics simulations, whose implementation details cannot be fully conveyed in a journal article. Only a limited number of open-source solvers for mesoscale laser--matter interaction have been developed to date. Examples include the finite element framework \texttt{MeltPoolDG}~\cite{Much2026MeltPoolDG} and the OpenFOAM-based \texttt{laserbeamFoam} toolkit~\cite{Flint2023LaseBF}, both of which couple thermal and hydrodynamic models to predict melt pool dynamics. The built-in OpenFOAM solver \texttt{icoReactingMultiphaseInterFoam} has also been adapted for laser-induced melt pool simulations, as demonstrated by Wirth et al.~\cite{Wirth2022Marangoni}, who extended it to account for thermocapillary forces.

In view of the limited availability of such tools, the open-source solver \texttt{meltPoolFoam} is introduced in the present work for the simulation of laser-induced melt pool dynamics and material redistribution. The solver is built from state-of-the-art components, thereby enabling investigators to perform high-fidelity simulations of industrial and scientific problems. For processes such as laser additive manufacturing and laser welding, where evaporation significantly affects material redistribution, the solver applies a newly developed ray-tracing algorithm that exploits the interface reconstructed by the geometric volume-of-fluid (VoF) method to model beam propagation. The algorithm is complemented by sub-surface temperature reconstruction, which accurately evaluates the interface temperature governing the recoil pressure and evaporative cooling. For processes such as laser polishing and structuring by remelting, where volumetric expansion critically affects the surface topography, the solver captures this effect by combining the temperature-dependent density with a mass-correction procedure. For both classes of problems, the advanced curvature evaluation methods of Scheufler~and~Roenby~\cite{Scheufler2023Roenby} are applied to increase the accuracy of the simulations.

The remainder of this paper is organized as follows. The mathematical model for laser melting is formulated in Sec.~\ref{sec:model}, where the propagation and absorption of laser radiation are treated in the geometric optics approximation. The numerical methods and the structure of the software package are described in Secs.~\ref{sec:num-methods} and~\ref{sec:implem-det}, respectively. In Sec.~\ref{sec:benchmarks}, the sub-surface temperature reconstruction is first verified for one-dimensional laser heating against analytical and numerical reference solutions, followed by verification of the ray-tracing algorithm for an irradiated sphere. The simulation results are then compared with experimental data for three benchmark cases. In the thermocapillary-dominated regime, single-track melting of stainless steel 316L is considered. In the evaporation-dominated regime, single-track melting of nickel alloy 718 on a bare plate and multiple-track melting with and without a powder layer are investigated. Transient keyhole dynamics are studied during single-point and single-track melting of Ti--6Al--4V. Conclusions are drawn in Sec.~\ref{sec:conclusions}. The thermophysical properties used in the simulations and the complete pseudocode of the ray-tracing algorithm are given in Appendices~\ref{app:properties} and~\ref{app:ray-tracing}, respectively.

\section{Mathematical model}
\label{sec:model}

The mathematical model for laser-induced multiphase flow with melting and solidification is based on the formulation presented by Panov et al.~\cite{Panov2025} for the thermocapillary-dominated regime. In the present work, this model is extended to regimes in which evaporation is significant. The propagation of laser radiation is described in the geometric optics approximation, and the absorptivity at the gas--metal interface is evaluated as a function of angle of incidence using Fresnel's relations.

The mathematical model is formulated for a fixed physical domain $\Omega$, which includes three distinct phases, namely gas, liquid metal, and solid metal. The phases are distinguished by two primary variables, the metal volume fraction $\alpha \in [0,1]$ and the liquid metal volume fraction $\phi \in [0,\alpha]$. The regions occupied entirely by gas and by metal correspond to $\alpha=0$ and $\alpha=1$, respectively. For $\alpha>0$, the metal is entirely solid when $\phi=0$ and entirely liquid when $\phi=\alpha$. In the mushy region, the solid and liquid phases coexist, and $\phi \in (0,\alpha)$.
The density is expressed as a weighted mixture
\begin{equation}
    \rho = (1-\alpha) \rho_\gas + \phi \rho_\liq(T) + (\alpha - \phi) \rho_\sol,
    \label{eq:density}
\end{equation}
where $\rho_\gas$, $\rho_\liq$, and $\rho_\sol$ represent the densities of the gas, liquid metal, and solid metal, respectively. The gas and solid metal densities are assumed constant, whereas the liquid metal density $\rho_\liq$ may depend on the temperature $T$.

The specific enthalpy $h$ of the multiphase system is defined by
\begin{equation}
    \rho h = (1 - \alpha) \rho_\gas h_\gas + \phi \rho_\liq h_\liq + (\alpha-\phi) \rho_\sol h_\sol ,
    \label{eq:whole_enthalpy}
\end{equation}
with specific enthalpies for the individual phases defined at temperature $T$ as follows:
\begin{align}
    h_\gas &= h_{\gas 0} +  \int_{T_\text{ref}}^T c_{p\gas} ( \xi) \dd\xi, \\
    h_\sol &=  h_{\sol 0} + \int_{T_\text{ref}}^T c_{p\sol} ( \xi) \dd\xi, \\
    h_\liq &= h_\sol(T_\melt) + \int_{T_\melt}^T c_{p\liq} (\xi) \dd\xi + h_\fus,
\end{align}
where $h_{\gas 0}$ and $h_{\sol 0}$ are the specific enthalpies at the reference temperature $T_\text{ref}$, $c_{p\text{P}}$ denotes the specific heat capacity for each phase $\text{P} \in \left\{\gas, \liq, \sol \right\}$, $T_\melt$ is the melting temperature, and $h_\fus$ is the latent heat of fusion. The reference temperature is $T_\text{ref} = \SI{0}{\K}$, and the baseline enthalpies $h_{\gas 0}$ and $h_{\sol 0}$ are set to zero.

The solid phase is modeled using Brinkman penalization~\cite{arquis-caltagirone:1984}, which is based on Brinkman's extension~\cite{brinkman:1947a,brinkman:1947b} of Darcy's law~\cite{darcy:1856}. This approach was further extended by Voller and Prakash~\cite{1087EntVollerhalpyPorosity} to model the mushy zone in phase-transition problems. In the present work, the mushy zone is treated as a porous medium with finite permeability, while the solid phase is modeled with much lower permeability.

Surface momentum and heat sources along the gas--metal interface are effectively modeled using a delta function defined along the normal to the interface, a representation equivalent to the corresponding jump conditions. In the numerical implementation, the gas--metal interface is represented by a thin layer across which the metal volume fraction varies continuously from zero in the gas to unity in the metal. The gradient $\grad\alpha$ defines the normal direction pointing from the gas to the metal region, with $\bn_\alpha \equiv \grad\alpha/|\grad\alpha|$ defining the unit normal vector across the interface. The function $|\grad \alpha|$ serves as the thickened delta function in the normal direction, effectively replacing the interface conditions with localized volume sources distributed across the thin interface region~\cite{Brackbill1992CSF}.

Considering the assumptions outlined above, together with Eqs.~\eqref{eq:density}--\eqref{eq:whole_enthalpy}, the Brinkman penalization approximation of the solid phase, and the interfacial sources distributed across the layer, the conservation equations for mass, momentum and energy  are formulated as follows:
\begin{gather}
  \pdv{\alpha}{t} +  \div (\alpha \bv) = \div \bv,
  \label{eq:advection_VOF}\\
  \div \bv = - \frac{(\rho_\liq  - \rho_\sol)D_t \phi + \phi \dv{\rho_\liq}{T} D_t T}{\phi \rho_\liq + (1-\phi) \rho_\sol},
  \label{eq:mass_conservation}\\
  \begin{multlined}
      \pdv{\rho\bv}{t}
      + \div (\rho \bv \otimes \bv)
      =
      - \grad p
      + \grad \vdot \btau
      - \myunderbrace{K\alpha\frac{(\alpha-\phi)^2}{\phi^2 + \epsilon}\bv}{Brinkman penalization}  \\
      - \myunderbrace{\gamma\qty(\div\bn_\alpha)\grad\alpha}{surface tension}
      + \myunderbrace{\dv{\gamma}{T}\qty(\bn_\alpha\cp\grad{T}\cp\bn_\alpha)|\grad \alpha|}{Marangoni force}
      + \myunderbrace{\displaystyle\frac{3-\evapor{b}}4 \evapor{p}\grad \alpha}{recoil pressure}, \label{eq:momentum_conservation}
  \end{multlined}\\
      \pdv{\rho h}{t}
      + \div (\rho \bv h)
      = \ \div (k \grad{T})
      + \myunderbrace{q_\laser |\grad \alpha|}{laser heat source}
      - \myunderbrace{\frac{\evapor{b}\evapor{p}\evapor{h}}
            {(2\pi RT/M_\liq)^{1/2}}|\grad \alpha|}{evaporative cooling} \label{eq:h_eq}
\end{gather}
where $\bv$ is the velocity of the mixture and $p$ is the dynamic pressure. The viscous stress tensor is given by $\btau = \mu [\grad \bv + (\grad \bv)^\tran ] - \frac{2}{3} \mu(\div \bv) \vb{I}$ with the viscosity $\mu$ defined by Eq.~\eqref{eq:viscosity}. Here, $\gamma$ is the surface tension, $k$ is the thermal conductivity, and $D_t \equiv \pdv*{t} + \bv\vdot\grad$ is the material derivative. The parameters $K$ and $\epsilon$ are used for Brinkman penalization.
In the recoil pressure and evaporative cooling terms, $\evapor{b}$ is the evaporation coefficient and $\evapor{p}$ is the saturated vapor pressure. The latent heat of evaporation, the universal gas constant, and the molar mass of the metal are denoted by $\evapor{h}$, $R$, and $M_\liq$, respectively. The heat flux $q_\laser$ is the laser power absorbed per unit area of the gas--metal interface.
The first term in the numerator of Eq.~\eqref{eq:mass_conservation} accounts for the contribution to the dilatation rate due to the density change upon melting or solidification in the mushy region, while the second accounts for the thermal expansion of the liquid metal.
Since the solid phase is modeled using Brinkman penalization, the same viscosity is used for the solid and liquid metal phases, so that the viscosity of the mixture is given by
\begin{equation}
    \mu = (1-\alpha) \mu_\gas + \alpha \mu_\liq,
    \label{eq:viscosity}
\end{equation}
where $\mu_\gas$ and $\mu_\liq$ are the viscosities of the gas and molten metal, respectively. Similarly, the thermal conductivity of the mixture is given by the volume-weighted average of the phase conductivities,
\begin{equation}\label{eq:conductivity}
    k = (1-\alpha)k_\gas + \phi k_\liq + (\alpha - \phi) k_\sol.
\end{equation}
Equations~\eqref{eq:advection_VOF} and \eqref{eq:mass_conservation} describe mass conservation in the gas and metal phases, respectively, and Eq.~\eqref{eq:mass_conservation} reduces to the divergence-free condition in the gas and solid metal phases, whereas in the liquid metal and mushy regions the same equation allows a nonzero dilatation rate.
Evaporation contributes to the recoil pressure and the heat loss at the surface. The associated transfer of mass from the metal to the gas is neglected in the continuity equations.

The first under-braced source term in Eq.~\eqref{eq:momentum_conservation} represents the Brinkman penalization term. The parameters $K$ and $\epsilon$ are selected such that the damping rate in the solid metal phase is of order $\mathcal{O}\qty(K/(\rho_\sol \epsilon))$, resulting in an exponentially fast $\mathcal{O}\qty(\exp(-Kt/(\rho_\sol \epsilon)))$ decay of velocity to zero. In the mushy region, where the liquid metal volume fraction is $\phi \in (0,\alpha)$, the damping rate becomes of order $\mathcal{O}\qty(K/\rho_{\text{mushy}})$, with $\rho_{\text{mushy}}$ being the average density between the solid and liquid phases.

The next two interfacial force terms in Eq.~\eqref{eq:momentum_conservation} describe the normal and tangential components of the surface tension force, where the curvature of the gas--metal interface is calculated as $ - \div \bn_\alpha$. The second term represents the Marangoni force, which acts tangentially to the gas--metal interface. The tangential component of the temperature gradient $\grad T$ is calculated as $\bn_\alpha \cp \grad T \cp \bn_\alpha$.

The last term in Eq.~\eqref{eq:momentum_conservation} accounts for the recoil pressure at the gas--metal interface~\cite{Klassen2014Evaporation}. The saturated vapor pressure $\evapor{p}$ is given by the Clausius--Clapeyron equation
\begin{equation}\label{eq:p_evapor}
    \evapor{p}(T) = p_0\exp\!\left(\dfrac{M_\liq\,\evapor{h}}{R}\left(\dfrac{1}{T_\boil}-\dfrac{1}{T}\right)\right),
\end{equation}
where $p_0$ is the ambient pressure and $T_\boil$ is the boiling temperature at the ambient pressure. The last term in Eq.~\eqref{eq:h_eq} represents the evaporative cooling described by the Hertz--Knudsen equation with evaporation coefficient $\evapor{b} = 0.82$, given in Refs.~\cite{Klassen2014Evaporation,anisimov1968evaporation}.

The laser heat source $q_\laser$ in Eq.~\eqref{eq:h_eq} is derived in the geometric optics approximation.
The gas is transparent and optically homogeneous, so that light propagates along straight rays. When several elementary beams reach the same element of the gas--metal interface, their incident powers are summed neglecting interference.
At the gas--metal interface $\Gamma_\alpha$, the incident light is partly reflected specularly and partly transmitted into the metal.
The penetration depth of the transmitted light, of the order of $\lambda/(4\pi\kappa)$, where $\lambda$ is the laser wavelength and $\kappa$ is the imaginary part of the complex refractive index $\sqrt{\varepsilon}$ of the metal in Eqs.~\eqref{eq:A}--\eqref{eq:Rperp}, is much smaller than the physical scales of interest and the radius of curvature of $\Gamma_\alpha$.
The transmitted power is therefore postulated to be absorbed at the point where the light meets $\Gamma_\alpha$, so that the laser energy is deposited on the interface.
The partial polarization of the reflected light is neglected, and the reflected and transmitted fractions of the incident power at every hit follow from the Fresnel relations for randomly polarized light.
The rays are traced from the laser source to the instantaneous position of the gas--metal interface $\Gamma_\alpha$.
At the laser exit, the beam is specified on a cross-section $\Sigma$ perpendicular to the beam axis. Each point of $\Sigma$ is identified by its two-dimensional position vector $\vb*{\xi}$ measured from the intersection of the beam axis with $\Sigma$. The beam is represented as a continuous family of elementary beams, one through every point $\vb*{\xi}\in\Sigma$, and the elementary beam $\vb*{\xi}$ carries the differential power $I_\laser(\vb*{\xi})\dd[2]{\vb*{\xi}}$, where the beam intensity $I_\laser$ is the power per unit area of $\Sigma$.
The laser power is accordingly the cross-sectional integral
\begin{equation}\label{eq:ovv2-power}
    P_\laser=\int_\Sigma I_\laser(\vb*{\xi})\dd[2]{\vb*{\xi}}.
\end{equation}
The ray $\vb*{\xi}$ crosses the transparent gas in the initial unit direction $\bs_0(\vb*{\xi})$ and enters $\Omega$ at the point $\bx_0(\vb*{\xi})$ of the illuminated part $\Gamma_{\rm in}$ of the boundary $\partial\Omega$.
The initial direction is the same for all rays of a collimated beam, $\bs_0(\vb*{\xi})=\bs_\laser$, and varies with $\vb*{\xi}$ in a converging or diverging beam.

\begin{figure}[!t]
    \centering
    \definecolor{figNavy}{rgb}{0.0564, 0.0564, 0.47}
    \definecolor{figMaroon}{rgb}{0.59, 0.0767, 0.1195}
    \definecolor{figAmber}{HTML}{EC7014}
    \definecolor{figEdge}{HTML}{666666}
    \tikzset{
        ovvmetal/.style={fill=figNavy!12},
        ovvinterface/.style={thick},
        ovvray/.style={->, draw=figMaroon, decorate, decoration={snake, amplitude=.35mm, segment length=1.8mm, post length=2.2mm}},
        ovvbeam/.style={->, draw=figMaroon!45, thin},
        ovvvector/.style={->, thick},
        ovvlbl/.style={inner sep=1.2pt, font=\footnotesize},
    }
    \begin{tikzpicture}[>={Stealth[scale length=1.3]}, scale=1.08]
        \coordinate (c0) at (-3.5, 1);
        \coordinate (t4) at (1.75, 1);
        \coordinate (c1) at (-3.5, -3);
        \coordinate (c2) at (1.75, -3);
        \coordinate (p0) at (-3.5, 0.5);
        \coordinate (pS) at (-2.95, 0.35);
        \coordinate (bl) at (-2.75, -1.26);
        \coordinate (bk) at (-1.5, -2.25);
        \coordinate (bj) at (0.75, -1.5);
        \coordinate (b4) at (1.75, 0.3);
        \fill[ovvmetal] (p0)
            to[out=-5, in=150] (pS)
            to[out=-30, in=95] (bl)
            to[out=275, in=170] (bk)
            to[out=-10, in=234.2] (bj)
            to[out=54.2, in=255] (b4)
            -- (c2) -- (c1) -- cycle;
        \draw[ovvinterface] (p0)
            to[out=-5, in=150] node[above, ovvlbl] {$\Gamma_\alpha$} (pS)
            to[out=-30, in=95] (bl)
            to[out=275, in=170] (bk)
            to[out=-10, in=234.2] (bj)
            to[out=54.2, in=255] (b4);
        \draw[figEdge, thin] (c0) -- (c1) -- (c2) -- (t4);
        \draw[densely dotted, figEdge] (c0) -- (t4);
        \node[ovvlbl, anchor=south] at (-2.55, 1) {$\Gamma_{\rm in}$};
        \draw[figEdge, thin] (0.02,1.52) -- (1.48,1.52);
        \node[ovvlbl, anchor=east] at (0.02,1.52) {$\Sigma$};
        \foreach \x in {0.15,0.35,0.55,0.95,1.15,1.35}
            \draw[ovvbeam] (\x,1.52) -- (\x,1.06);
        \node[ovvlbl, anchor=west] at (1.42,1.27) {$\bs_\laser$};
        \draw[ovvray] (0.75,1.52) to (bj);
        \draw[ovvray, draw=figAmber] (bj) to (bk);
        \draw[ovvray, draw=figAmber!65] (bk) to (bl);
        \draw[ovvray, draw=figAmber!35] (bl) to (-0.51,1.26);
        \fill (0.75,1) circle[radius=1.4pt];
        \node[ovvlbl, anchor=north east] at (0.66,0.94) {$\bx_0$};
        \fill (0.75,1.52) circle[radius=1.4pt];
        \node[ovvlbl, anchor=south] at (0.75,1.55) {$\vb*{\xi}$};
        \draw[ovvvector] (bj) -- +(-35.8:0.6) node[ovvlbl, anchor=west] {$\bn_1$};
        \draw[ovvvector] (bk) -- +(-100:0.6) node[ovvlbl, anchor=east] {$\bn_2$};
        \draw[ovvvector] (bl) -- +(185:0.6) node[ovvlbl, anchor=north west] {$\bn_3$};
        \fill (bj) circle[radius=1.4pt];
        \fill (bk) circle[radius=1.4pt];
        \fill (bl) circle[radius=1.4pt];
        \node[ovvlbl, anchor=west] at (1.12,-1.33) {$\bx_1$};
        \node[ovvlbl, anchor=west] at (-1.15,-2.62) {$\bx_2$};
        \node[ovvlbl, anchor=west] at (-2.45,-1.2) {$\bx_3$};
        \node[ovvlbl, anchor=east] at (0.68,0.3) {$\bs_0$};
        \node[ovvlbl] at (-0.1,-1.32) {$\bs_1$};
        \node[ovvlbl] at (-1.75,-1.5) {$\bs_2$};
        \node[ovvlbl] at (-1.9,0.3) {$\bs_3$};
        \fill (-0.75,1) circle[radius=1.4pt];
        \node[font=\footnotesize] at (-0.875,-3.4) {(a)};
    \end{tikzpicture}\hspace{2em}
    \begin{tikzpicture}[>={Stealth[scale length=1.3]}, scale=1.3995]
        \fill[ovvmetal] (-1.1,1.1) -- (1.1,-1.1) -- (1.1,-1.5) -- (-1.1,-1.5) -- cycle;
        \draw[figEdge, thin] (-1.1,1.1) -- (-1.1,-1.5) -- (1.1,-1.5) -- (1.1,-1.1);
        \draw[ovvinterface] (-1.1,1.1) -- (1.1,-1.1);
        \node[ovvlbl, anchor=south west] at (-1.1,1.15) {$\Gamma_\alpha$};
        \foreach \x in {-0.35,-0.175,0,0.175,0.35}
            \draw[->, draw=figMaroon, thin] (\x,1.75) -- (\x,-\x);
        \draw[|-|, thin] (-0.35,1.92) -- (0.35,1.92);
        \node[ovvlbl, anchor=south] at (0,1.96) {$\dd[2]{\vb*{\xi}}$};
        \node[ovvlbl, anchor=west] at (0.42,1.4) {$\bs_\laser$};
        \draw[line width=1.6pt] (-0.35,0.35) -- (0.35,-0.35);
        \node[ovvlbl, anchor=south west] at (0.42,-0.3) {$\dd S$};
        \draw[densely dashed, gray] (0,0) -- (0,-0.9);
        \draw[ovvvector] (0,0) -- (-0.4596,-0.4596) node[ovvlbl, anchor=north east] {$\bn$};
        \draw[thin] (0,-0.32) arc[start angle=-90, end angle=-135, radius=0.32];
        \node[ovvlbl] at (-0.19,-0.64) {$\theta_1$};
        \node[font=\footnotesize] at (0,-1.86) {(b)};
    \end{tikzpicture}
    \caption[elementary beams and a ray tube]{Elementary beams and a ray tube.
        (a)~The elementary beam $\vb*{\xi}$ leaves the cross-section $\Sigma$ of the beam, enters $\Omega$ at $\bx_0$ on $\Gamma_{\rm in}$, and is reflected at $\bx_1$, $\bx_2$, and $\bx_3$ before leaving $\Omega$, so that $N(\vb*{\xi})=3$.
        The powers absorbed at the three hits, expressed as fractions of the power carried by the elementary beam at the laser exit, are
        $\eta_1=\Abso_1$, $\eta_2=(1-\Abso_1)\Abso_2$, and $\eta_3=(1-\Abso_1)(1-\Abso_2)\Abso_3$.
        (b)~For a collimated beam, a tube of elementary beams with the cross-section $\dd[2]{\vb*{\xi}}$ meets $\Gamma_\alpha$ at the first hit over the footprint $\dd S$ with $\dd[2]{\vb*{\xi}}=\cos\theta_1\,\dd S$.}
    \label{fig:ovv-rays}
\end{figure}
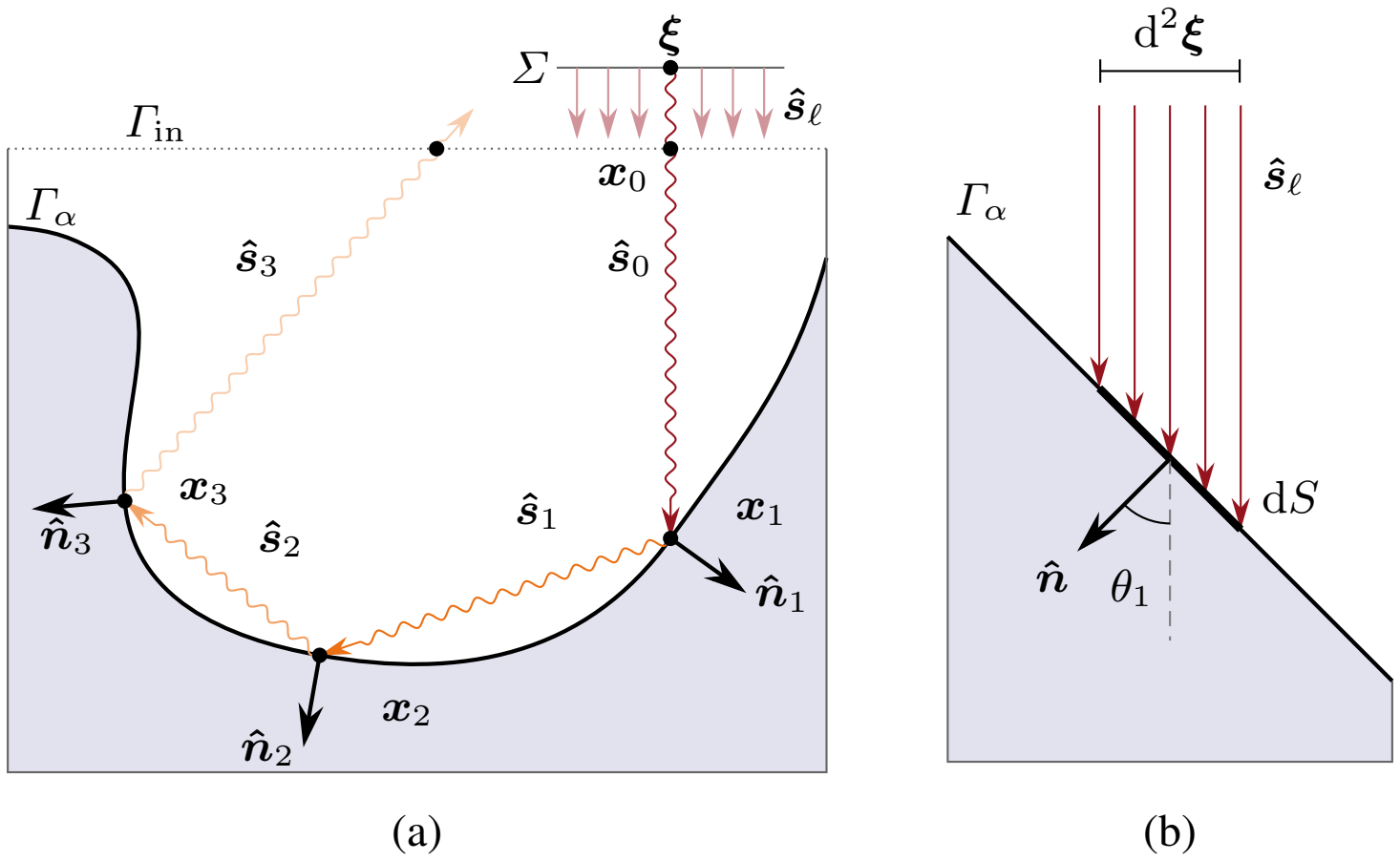

Each elementary beam follows a broken line of straight segments between successive reflections, as shown in Fig.~\ref{fig:ovv-rays}(a).
The $m$-th reflection $\bx_m(\vb*{\xi})$ of the ray $\vb*{\xi}$, $m\ge1$, is the first intersection of the half-line $\bx_{m-1}(\vb*{\xi})+s\bs_{m-1}(\vb*{\xi})$, $s>0$, with $\Gamma_\alpha$, and the ray leaves $\Omega$ when the half-line reaches $\partial\Omega$ without meeting $\Gamma_\alpha$.
The number of reflections $N(\vb*{\xi})$ before the ray leaves $\Omega$ can vary from ray to ray. The hit index of ray $\vb*{\xi}$ runs over $m=1,\dots,N(\vb*{\xi})$, with $N(\vb*{\xi})=0$ for a ray that misses the metal.
The unit normal $\bn_m(\vb*{\xi})=\bn_\alpha\qty\big(\bx_m(\vb*{\xi}))$ at the hit points into the metal, so that $\cos\theta_m=\bs_{m-1}(\vb*{\xi})\vdot\bn_m(\vb*{\xi})>0$ is the cosine of the angle of incidence, and the specular reflection gives the direction of the next segment
\begin{equation}\label{eq:ovv2-reflection}
    \bs_m(\vb*{\xi})=\bs_{m-1}(\vb*{\xi})-2\qty\big(\bs_{m-1}(\vb*{\xi})\vdot\bn_m(\vb*{\xi}))\,\bn_m(\vb*{\xi}).
\end{equation}
The absorptivity $\Abso_m(\vb*{\xi})$ at the hit is evaluated by Eqs.~\eqref{eq:A}--\eqref{eq:Rperp} with the angle of incidence $\theta=\theta_m$, and the fraction $1-\Abso_m(\vb*{\xi})$ of the incident power is reflected at $\bx_m(\vb*{\xi})$ and continues along $\bs_m(\vb*{\xi})$ to the next hit.
The remaining fraction $\Abso_m(\vb*{\xi})$ is transmitted into the metal and absorbed at the hit.

At the laser exit, the elementary beam carries the power $I_\laser(\vb*{\xi})\dd[2]{\vb*{\xi}}$. The power incident at $\bx_m(\vb*{\xi})$ is equal to this initial power multiplied by the reflectivities $\left(1-\Abso_j(\vb*{\xi})\right)$ of all preceding reflections $j<m$. The fraction of this initial power absorbed at $\bx_m(\vb*{\xi})$ is
\begin{equation}\label{eq:ovv2-eta}
    \eta_m(\vb*{\xi})
    =\Abso_m(\vb*{\xi})\prod_{j=1}^{m-1}\qty\big(1-\Abso_j(\vb*{\xi})),
    \qquad m=1,\dots,N(\vb*{\xi}),
\end{equation}
where the empty product for $m=1$ equals one.
In Eq.~\eqref{eq:ovv2-eta}, the absorptivity at the current hit is multiplied by the product of the reflectivities at the preceding hits. The sum of $\eta_m(\vb*{\xi})$ over all hits of the ray telescopes into the power balance
\begin{equation}\label{eq:ovv2-balance}
    \sum_{m=1}^{N(\vb*{\xi})}\eta_m(\vb*{\xi})+\prod_{j=1}^{N(\vb*{\xi})}\qty\big(1-\Abso_j(\vb*{\xi}))=1,
\end{equation}
where the product is the ratio of the power leaving $\Omega$ to the power of the elementary beam at the laser exit. For trapped rays with an infinite number of reflections, the product goes to zero.

The elementary beams that pass through the area element $\dd[2]{\vb*{\xi}}$ around $\vb*{\xi}$ form a ray tube, which carries the power $I_\laser(\vb*{\xi})\dd[2]{\vb*{\xi}}$ from $\Sigma$ and loses power only at the hits since the gas is transparent.
The tube meets $\Gamma_\alpha$ at the $m$-th hit over the area element $\dd S$ around $\bx_m(\vb*{\xi})$, and the projection $\cos\theta_m\,\dd S$ of $\dd S$ on the plane normal to $\bs_{m-1}(\vb*{\xi})$ is the cross-section of the tube at the hit, as shown in Fig.~\ref{fig:ovv-rays}.
The tube carries to the hit the power remaining after the preceding reflections as in Eq.~\eqref{eq:ovv2-eta}, and the intensity $I_m(\vb*{\xi})$ of the incident light, the power per unit area normal to the ray, therefore follows from
\begin{equation}\label{eq:ovv2-tube}
    I_m(\vb*{\xi})\,\bs_{m-1}(\vb*{\xi})\vdot\bn_m(\vb*{\xi})\,\dd S
    =I_\laser(\vb*{\xi})\prod_{j=1}^{m-1}\qty\big(1-\Abso_j(\vb*{\xi}))\dd[2]{\vb*{\xi}},
\end{equation}
which relates the area element $\dd S$ of $\Gamma_\alpha$ to the area element $\dd[2]{\vb*{\xi}}$ of the beam cross-section.
For a collimated beam, the first hit has the incident intensity $I_1=I_\laser$.
At later hits, divergence or convergence of the ray tube changes its cross-section, so that $I_m$ differs from $I_\laser\prod_{j<m}(1-\Abso_j)$ by the ratio of the tube cross-sections at $\Sigma$ and at the hit.

Several elementary beams may reach the same point $\bx\in\Gamma_\alpha$, either directly or after one or more reflections at other points of $\Gamma_\alpha$. The points $\vb*{\xi}$ at which the corresponding rays cross $\Sigma$ form the set
\begin{equation}\label{eq:ray-beam-subset}
    \Sigma_{\bx}=\qty{\vb*{\xi}\in\Sigma:\ \bx\in\qty\big{\bx_1(\vb*{\xi}),\dots,\bx_{N(\vb*{\xi})}(\vb*{\xi})}}=\qty{\vb*{\xi}',\vb*{\xi}'',\dots}.
\end{equation}
The power absorbed on the area element $\dd S$ around $\bx$ is the sum of the absorbed powers $\eta_m I_\laser\dd[2]{\vb*{\xi}}$ of the ray tubes around these rays, where $m$ is the number of the hit at which the ray $\vb*{\xi}\in\Sigma_{\bx}$ reaches $\bx$ and $\dd[2]{\vb*{\xi}}$ is the area element of $\Sigma$ whose tube covers $\dd S$ at this hit,
\begin{equation}\label{eq:ovv2-q-dS}
    q_\laser(\bx)\,\dd S=\sum_{\substack{\vb*{\xi}\in\Sigma_{\bx},\ 1\le m\le N(\vb*{\xi}):\\ \bx_m(\vb*{\xi})=\bx}}\eta_m(\vb*{\xi})\,I_\laser(\vb*{\xi})\dd[2]{\vb*{\xi}},
    \qquad \bx\in\Gamma_\alpha.
\end{equation}
A point reached by the direct ray $\vb*{\xi}'$ and by the ray $\vb*{\xi}''$ reflected once elsewhere on $\Gamma_\alpha$, for example, receives the absorbed powers $\eta_1(\vb*{\xi}')\,I_\laser(\vb*{\xi}')\dd[2]{\vb*{\xi}'}$ and $\eta_2(\vb*{\xi}'')\,I_\laser(\vb*{\xi}'')\dd[2]{\vb*{\xi}''}$ of two ray tubes that start in different parts of the beam cross-section.
The tube relation~\eqref{eq:ovv2-tube} multiplied by $\Abso_m$ converts each term of Eq.~\eqref{eq:ovv2-q-dS} into $\Abso_m I_m\cos\theta_m\,\dd S$, and the heat source is thereby concentrated on the interface,
\begin{equation}\label{eq:ovv2-Q-surface}
    Q_\laser=q_\laser\,\delta_\Gamma,
    \qquad
    q_\laser(\bx)=\sum_{\substack{\vb*{\xi}\in\Sigma_{\bx},\ 1\le m\le N(\vb*{\xi}):\\ \bx_m(\vb*{\xi})=\bx}}\Abso_m(\vb*{\xi})\,I_m(\vb*{\xi})\,\bs_{m-1}(\vb*{\xi})\vdot\bn_\alpha(\bx),
\end{equation}
where $\delta_\Gamma$ is the surface delta function of $\Gamma_\alpha$ with unit integral along the normal across $\Gamma_\alpha$.
Upon integration of Eq.~\eqref{eq:ovv2-q-dS} over $\Gamma_\alpha$, every area element $\dd[2]{\vb*{\xi}}$ of $\Sigma$ is counted once for each of the hits $m=1,\dots,N(\vb*{\xi})$, so that the integral of $Q_\laser$ over $\Omega$ equals the laser power~\eqref{eq:ovv2-power} less the power that leaves $\Omega$, in accordance with Eq.~\eqref{eq:ovv2-balance}.
The set $\Sigma_{\bx}$ is empty at the points of $\Gamma_\alpha$ that no ray reaches, where $q_\laser=0$, whereas at a directly illuminated point that receives no reflected light the set $\Sigma_{\bx}$ of a collimated beam consists of the single beam point of the direct ray with $m=1$ and $I_1=I_\laser$, and the flux~\eqref{eq:ovv2-Q-surface} reduces to $q_\laser=\Abso_1 I_\laser\,\bs_\laser\vdot\bn_\alpha$.
The reduced flux with a constant absorptivity is the simplified source used when free-surface deformation has a negligible influence on beam propagation.

In the numerical model, the interface is represented by the transition layer $0<\alpha<1$ of finite thickness. Replacing $\delta_\Gamma$ by the thickened delta function $\abs{\grad\alpha}$, whose integral along the normal across the layer equals one, converts Eq.~\eqref{eq:ovv2-Q-surface} into the term $q_\laser\abs{\grad\alpha}$ of Eq.~\eqref{eq:h_eq}, with $q_\laser$ extended along the normal across the layer.
This approximation preserves the absorbed power of every element of $\Gamma_\alpha$ to leading order in the ratio of the layer thickness to the radius of curvature of $\Gamma_\alpha$.
The evaluation of the source with a finite set of rays on the mesh is described in Sec.~\ref{sec:ray-tracing}.

The directional absorptivity $A$ is evaluated at the angle of incidence $\theta$ between the direction $\bs$ of the incident ray and the unit normal $\bn$ at the hit, $\cos\theta=\bs\vdot\bn$.
For randomly or circularly polarized light,
\begin{equation}\label{eq:A}
    \Abso=1-\frac{\Refl_\parallel+\Refl_\perp}{2},
\end{equation}
where $\Refl_\parallel$ and $\Refl_\perp$ are the directional reflectivities for the parallel and perpendicular polarizations given by Fresnel's relations~\cite{landau1984electrodynamics}:
\begin{gather}
    \Refl_\parallel = \abs{\frac{\varepsilon\cos\theta - \sqrt{\varepsilon - \sin^2\theta}}
        {\varepsilon\cos\theta + \sqrt{\varepsilon - \sin^2\theta}}}^2, \label{eq:Rparallel}\\
    \Refl_\perp = \abs{\frac{\cos\theta - \sqrt{\varepsilon - \sin^2\theta}}
        {\cos\theta + \sqrt{\varepsilon - \sin^2\theta}}}^2, \label{eq:Rperp}
\end{gather}
where $\varepsilon = (n + \mathrm{i}\kappa)^2$ is the complex permittivity of the metal, with $n$ and $\kappa$ being the real and imaginary parts of its refractive index.

The energy equation is formulated in terms of enthalpy alone, assuming isothermal phase change, as in Ref.~\cite{fedorenko1975difference}. Unlike the standard enthalpy formulation found in Ref.~\cite{Voller1992GeneralEnthalpy},  the liquid metal volume fraction $\phi$ and the temperature gradient $\grad T$ are both expressed in terms of enthalpy. The temperature $T$ is also derived from Eq.~\eqref{eq:whole_enthalpy}, with the specific heat capacities and the liquid density at most linear in temperature, as the solution of a second-order polynomial equation. The temperature gradient $\grad T$ in Eq.~\eqref{eq:h_eq} is expressed in terms of specific enthalpy by differentiating Eq.~\eqref{eq:whole_enthalpy} as follows:

\begin{equation}\label{eq:temperature_gradient}
    \grad T = \frac{ \rho\grad h
        - (\rho_\sol(h - h_\sol) - \rho_\liq(h - h_\liq))\grad\phi
        - (\rho_\gas(h - h_\gas) - \rho_\sol(h - h_\sol))\grad\alpha}
        {\rho c_p + \phi \rho_\liq^\prime(h_\liq - h)},
\end{equation}
where $\rho_\liq^\prime = \dv*{\rho_\liq}{T}$, and the mixture heat capacity $c_p$ is defined by the following equation:
\begin{equation}\label{eq:heat_capacity}
    \rho c_p = (1-\alpha)\rho_\gas c_{p\gas} + \phi\rho_\liq c_{p\liq} + (\alpha-\phi)\rho_\sol c_{p\sol}.
\end{equation}

The liquid metal volume fraction can be explicitly evaluated from Eq.~\eqref{eq:whole_enthalpy} as a function of specific enthalpy $h$ and metal volume fraction $\alpha$:
\begin{equation}
    \phi =
    \begin{cases}
        \begin{aligned}
        &0,  &h \leq h_1, \\
        &\frac{\alpha\rho_1(h-h_1)}{\rho_1(h-h_1) + \rho_2(h_2-h)}, &h_1  < h < h_2, \\
        &\alpha, &h \geq  h_2,
        \end{aligned}
    \end{cases}
    \label{eq:phi}
\end{equation}
where
\begin{equation}
    \begin{cases}
    \rho_1 = (1-\alpha)\rho_\gas + \alpha\rho_\sol, \\
    \rho_2 = (1-\alpha)\rho_\gas + \alpha\rho_\liq(T_\melt),\\
    \rho_1h_1 = (1-\alpha)\rho_\gas h_\gas(T_\melt) + \alpha\rho_\sol h_\sol(T_\melt), \\
    \rho_2h_2 = (1-\alpha)\rho_\gas h_\gas(T_\melt) + \alpha\rho_\liq(T_\melt)h_\liq(T_\melt).
    \end{cases}
\end{equation}

In particular, $\phi(\alpha=1,h = h_\melt) = 1/2$, where
\begin{equation}\label{eq:h_m}
    h_\melt = \frac{h_1\rho_1 + h_2\rho_2}{\rho_1 + \rho_2}.
\end{equation}

\section{Numerical methods}
\label{sec:num-methods}

The governing differential equations are solved using a cell-centered finite-volume method (FVM) implemented in OpenFOAM~\cite{Weller1998OpenFoam}, with the \texttt{interIsoFoam} solver serving as the basis for the implementation. The essential modifications to the algorithm are detailed in this section. The source code structure is described in Sec.~\ref{sec:implem-det}.

The governing equations are advanced in time using a segregated algorithm. For clarity, the time discretization is described here for the backward Euler method. In practice, similar higher-order implementations can be used.
The symbols $\newt{\psi}, \oldi{\psi}, \oldt{\psi}, \zeri{\psi}$ denote the current value of $\psi$, the value from the previous iteration, the value from the previous time step, and the value at the initial time step, respectively, while $\Delta t$ denotes the time step.

\subsection{\texorpdfstring{Advection of the metal volume fraction}{Advection of the metal volume fraction}}\label{subsec:vof}

The advection equation~\eqref{eq:advection_VOF} for the metal volume fraction is integrated using the geometric VoF method~\cite{hirt1981volume}, specifically the \texttt{isoAdvector} scheme, which, compared to algebraic VoF, offers improved advection accuracy, interface sharpness, volume conservation, and boundedness~\cite{roenby2016computational, scheufler2019geomvof}. For accurate simulations of the phase-transition processes, maintaining interface sharpness and boundedness of the volume fraction is critical due to the strong interaction between the smeared volume fraction of gas and the Brinkman penalization.

In the original study, Roenby et al.~\cite{roenby2016computational} introduced conservative \emph{bounding} and non-conservative \emph{clipping} procedures to enforce strict boundedness of the volume fraction, i.e., $\alpha\in[0,1]$. Similarly, the \texttt{interIsoFoam} implementation includes a \emph{snapping} procedure that sets $\alpha$ to $0$ or $1$ as it approaches either bound. Mass conservation errors arise from clipping and snapping. According to the same study, non-conservative clipping is rarely required for incompressible cases. However, in the variable-density case, the presence of a nonzero dilatation rate on the right-hand side of Eq.~\eqref{eq:advection_VOF} makes these procedures essential to prevent unphysical values of $\alpha$. The approach proposed to mitigate these mass conservation errors is presented in Sec.~\ref{subseq:mass_conserv}.

\subsection{Energy equation}\label{subsec:energy}

Given the updated volume fraction $\newt\alpha$, the discretization of the energy equation~\eqref{eq:h_eq} for specific enthalpy $h$ is expressed as follows:
\begin{equation}\label{eq:h_scheme}
    \begin{split}
     \frac{\oldi{\rho}\newt{h} - \oldt{\rho}\oldt{h}}{\Delta t}
    &+ \div(\oldi{\rho}\oldt{\bv}\newt{h})
    = \div\frac{\oldi{\rho} \oldi{k}\grad{\newt{h}}}{\oldi{\rho} \oldi{c}_p + \oldi\phi\oldi{\rho_\liq^\prime\!} (\oldi{h}_\liq - \oldi{h})}\\
    & - \div(\oldi{k} \frac{\rho_\sol(\oldi{h} - \oldi{h}_\sol ) - \oldi\rho_\liq(\oldi{h} - \oldi{h}_\liq)}{\oldi{\rho}\oldi{c}_p + \oldi\phi\oldi{\rho_\liq^\prime\!} (\oldi{h}_\liq - \oldi{h})}\grad\oldi\phi)\\
    & - \div(\oldi{k} \frac{
        \rho_\gas(\oldi{h} - \oldi{h}_\gas)-\rho_\sol(\oldi{h} - \oldi{h}_\sol)
      }{\oldi{\rho}\oldi{c}_p + \oldi\phi\oldi{\rho_\liq^\prime\!} (\oldi{h}_\liq - \oldi{h})}\grad\newt\alpha)\\
    & - \frac{\evapor{b}\evapor{h}}{(2\pi R/M_\liq)^{1/2}} \frac{\evapor{p}(\newt{T})}{(\newt{T})^{1/2}} |\gradf{\oldi{\rho}\!\oldi{c}_p} \newt\alpha|\\
    & +  q_\laser(\newt{t})|\gradf{\oldi{\rho}\!\oldi{c}_p} \newt\alpha|.
    \end{split}
\end{equation}
The notation $\gradf{f}\alpha$ is used to denote $\grad\alpha$, rescaled at the interface as
\begin{equation}\label{eq:rescaled_factor}
    \gradf{f}\alpha = \frac{2f(\alpha, T)}{f_\gas(0) + \phiM f_\liq(1,T) + (1-\phiM)f_\sol(1,T)}\grad\alpha,
\end{equation}

where $f$ stands for a mixture property such as $\rho$ or $\rho c_p$, whose values in the pure gas, liquid metal, and solid metal are $f_\gas$, $f_\liq$, and $f_\sol$, and $\phiM$ is the fraction of the metal that is liquid, defined in the region $\alpha>0$ such that
\begin{equation}\label{eq:phi_met}
    \phi = \alpha \mbox{$\phiM$}.
\end{equation}
This approach, originally introduced by Brackbill et al.~\cite{Brackbill1992CSF} to enforce density-independent acceleration due to surface tension in the momentum equation, is employed here to prevent spurious overheating of the gas phase resulting from interface thickening.

For the simplified source, Eq.~\eqref{eq:ovv2-Q-surface} without reflections and with a constant absorptivity, the absorbed flux is evaluated directly at the current time:
\begin{equation}\label{eq:disc-q-laser-simple}
    q_\laser(\bx,\newt{t})
    = A I_\laser(\bx,\newt{t})\,
      \bn_{\newt\alpha}(\bx)\vdot\bs_\laser,
\end{equation}
where $I_\laser(\bx,\newt{t})$ is the beam intensity at the point of $\Sigma$ on the line through $\bx$ parallel to $\bs_\laser$, taken at the time $\newt{t}$.
In the general case, the laser source term in Eq.~\eqref{eq:h_scheme} is evaluated by the ray-tracing algorithm of Sec.~\ref{sec:ray-tracing}.

\subsection{\texorpdfstring{Ray tracing}{Ray tracing}}\label{sec:ray-tracing}

At time $\newt{t}$, the laser heat source in Eq.~\eqref{eq:ovv2-Q-surface} of Sec.~\ref{sec:model} is evaluated by tracing a finite number of rays. Since the displacement of the gas--metal interface during the passage of light through $\Omega$ is negligible, the interface reconstructed from $\newt\alpha$ is held fixed during ray tracing.
The cross-section $\Sigma$ at the laser exit is partitioned into elementary areas $\Delta\Sigma_i$, $i=1,\dots,N_{\rm ray}$, with the rays passing through each area forming an elementary beam. The $i$th elementary beam is represented by the ray through the center $\vb*{\xi}_i$ of $\Delta\Sigma_i$ and carries the power
\begin{equation}\label{eq:ovv2-Pi}
    P_0^i=\int_{\Delta\Sigma_i}I_\laser(\vb*{\xi})\dd[2]{\vb*{\xi}}\approx I_\laser(\vb*{\xi}_i)\,\Delta\Sigma_i,
\end{equation}
where the sum of the integrals over all elementary areas is equal to the total laser power~\eqref{eq:ovv2-power}.
The subscript $0$ in $P_0^i$ denotes the initial power at the laser exit. The ray representing elementary beam $i$ is traced from the entry point $\bx_0(\vb*{\xi}_i)$ on $\Gamma_{\rm in}$ in the initial direction $\bs_0(\vb*{\xi}_i)$. Since the gas is transparent, the elementary beam enters $\Omega$ with the same power $P_0^i$.
Ray $i$ follows the path of the elementary beam $\vb*{\xi}_i$, and each quantity associated with the path carries the superscript $i$, as in $\bx^i_m=\bx_m(\vb*{\xi}_i)$, $\Abso^i_m=\Abso_m(\vb*{\xi}_i)$, $\eta^i_m=\eta_m(\vb*{\xi}_i)$, and $N^i=N(\vb*{\xi}_i)$.
The elementary areas are small enough for an interface cell to be illuminated by several elementary beams.
For an elementary beam that undergoes successive specular reflections at a resolved gas--metal interface, the power absorbed at hit $m$ is $P_0^i\eta^i_m$. This power is absorbed at the surface in the optical model of Sec.~\ref{sec:model}. The numerical approximation describing the redistribution of that power among the cells of the interfacial layer is discussed in detail in Section~\ref{sec:algorithm}.

Let $\Delta P^i_{k,c}$ denote the power assigned to cell $c$ in the $k$-th contribution from elementary beam  $i$, including contributions from its branches. The set of these contributions is denoted by $\mathcal{K}_{i,c}$.
The resulting cell-averaged source in cell $c$ of volume $V_c$ is
\begin{equation}\label{eq:ovv2-Qc}
    \frac{1}{V_c}\int_{V_c}q_\laser\abs{\grad\alpha}\,\dd V
    \approx Q_{\laser,c}
    =\frac{1}{V_c}\sum_{i=1}^{N_{\rm ray}}
      \sum_{k\in\mathcal{K}_{i,c}}\Delta P^i_{k,c},
    \qquad
    \Delta P^i_{k,c}\geq 0,
\end{equation}
where the sum over an empty set is zero. At hit $m$ in a sequence of resolved hits, the contributions associated with the absorption of $P_0^i\eta^i_m$ sum to this power if it is fully assigned within the domain. In a cell in which only a fraction of the incident beam interacts with the metal, the reflected, absorbed and passing powers are determined separately by Eq.~\eqref{eq:ray-power-split}. The share of the absorbed power assigned to a cell depends on the estimated length of the ray segment in the metal and on the metal volume fraction of the cell. The resulting partition of the absorbed power among the interfacial cells is the geometric counterpart of the rescaled-gradient formulation, in which the fraction assigned to each cell is proportional to the integral of $\abs{\gradf{f}\alpha}$ across that cell.

The ray-tracing algorithm described below evaluates the volumetric laser source in Eq.~\eqref{eq:ovv2-Qc}. It is formulated for general unstructured meshes and uses the Lagrangian particle tracking capabilities of OpenFOAM~\cite{macpherson2009particle}. The distinguishing feature of the present approach is the use of the piecewise-linear gas--metal interface reconstructed by the geometric VoF method. The sub-cell geometry is used to determine the ray--surface intersection points and local normals accurately and hence to determine the directions of reflection and refraction. The implementation obeys the general laws of geometric optics, namely specular reflection (Eq.~\eqref{eq:ovv2-reflection}), Snell's law of refraction (Eq.~\eqref{eq:Snell}), and Fresnel's relations for the energy partitioning between the reflected and absorbed branches (Eqs.~\eqref{eq:A}--\eqref{eq:Rperp}).

\subsubsection{Algorithm description}
\label{sec:algorithm}

Ray tracing functionality is implemented using the Lagrangian tracking routine of OpenFOAM. Each segment of an elementary beam is represented by a Lagrangian particle that stores the current position $\bp$ of the segment within the mesh, the unit propagation direction $\bs$, the initial power $P_0$, and the remaining power $P$. At the entry point on $\Gamma_{\rm in}$, $\bp=\bx_0(\vb*{\xi}_i)$, $\bs=\bs_0(\vb*{\xi}_i)$, and $P=P_0=P_0^i$, where $P_0^i$ is the entry power of elementary beam $i$ given by Eq.~\eqref{eq:ovv2-Pi} and $P_0$ is the power assigned to a branch at its creation. Each ray is traced from cell to cell until its power has been fully absorbed or the ray leaves the domain.

The three types of events comprise the eleven cases shown in Fig.~\ref{fig:cases} and treated individually in Algorithm~\ref{alg:ray_tracing} of Appendix~\ref{app:ray-tracing}. In the absence of interaction, the ray passes through a transparent cell with $\alpha = 0$ or misses the reconstructed interface (Cases~\ref{case:gas_only}, \ref{case:no_longer_absorb}, and~\ref{case:no_hitting}), so that neither the power $P$ nor the direction $\bs$ is affected.

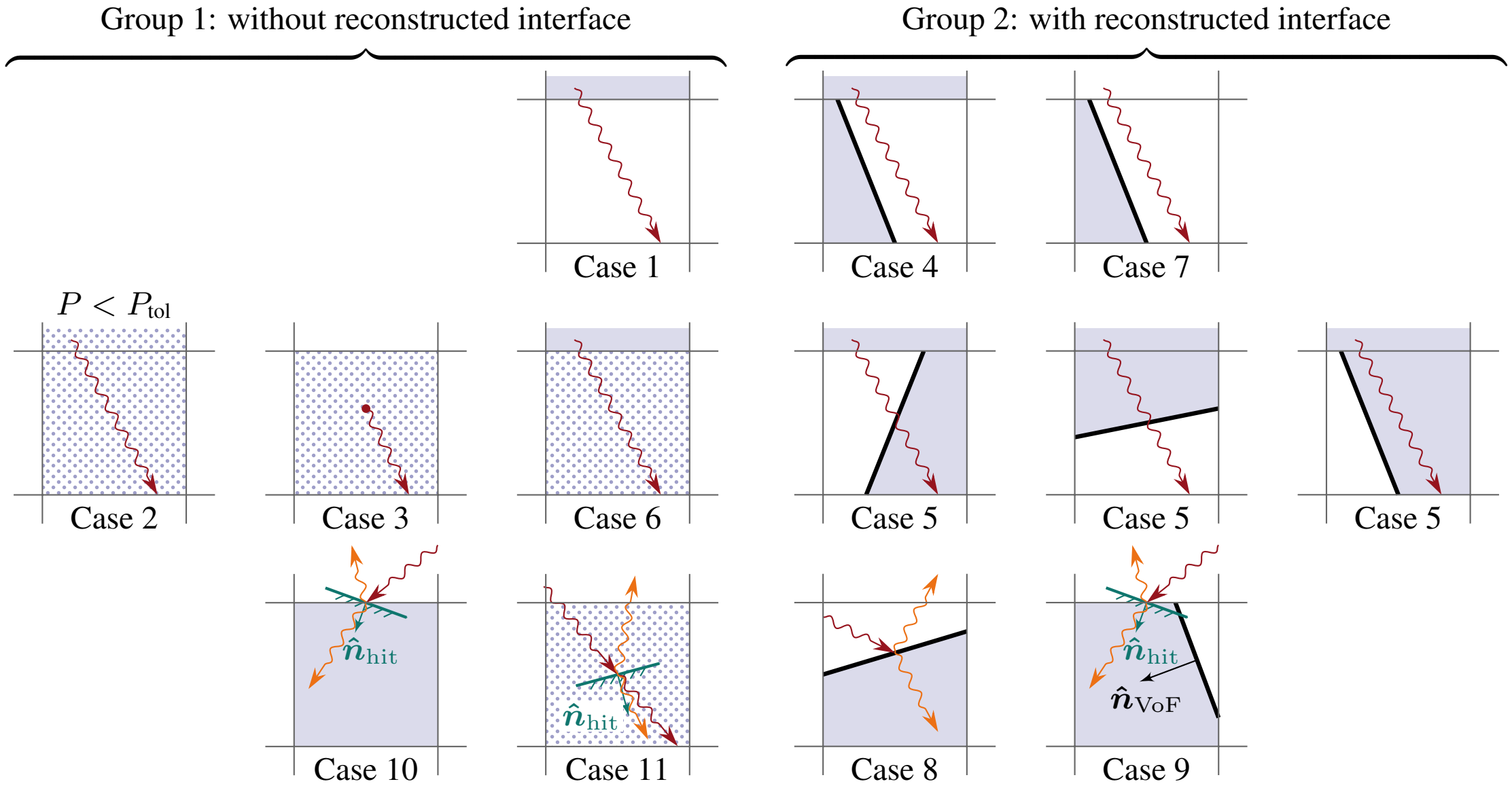
\begin{figure}[tbp]
    \centering
    \footnotesize
    \definecolor{figNavy}{rgb}{0.0564, 0.0564, 0.47}
    \definecolor{figMaroon}{rgb}{0.59, 0.0767, 0.1195}
    \definecolor{figEdge}{HTML}{666666}
    \definecolor{figAmber}{HTML}{EC7014}
    \definecolor{figGreen}{HTML}{0F766E}
    \newlength{\CellSize}\setlength{\CellSize}{1.4cm}
    \begin{tikzpicture}[
            metal/.style={fill=figNavy!15},
            unknown/.style={pattern=crosshatch dots, pattern color=figNavy!40},
            interface/.style={very thick},
            interface2/.style={thick, postaction={draw, thin, decorate,
                decoration={border, angle=-135, amplitude=.1cm, segment length=1mm, pre length=2mm}}},
            cell/.style={execute at end cell={
                \draw[figEdge, thin] (-\DS, -\DS) grid[step=\CellSize] (1+\DS, 1+\DS);
            }},
            ray/.style={->, draw=figMaroon, decorate, decoration={snake, amplitude=.4mm, segment length=2mm, post length=2mm}},
            ray2/.style={ray, draw=figAmber},
            vector/.style={->, >=latex'},
            >={Stealth[scale length=1.25]},
            x=\CellSize, y=\CellSize
        ]
        \pgfmathsetmacro{\DS}{0.2}
        \pgfmathsetmacro{\AxisSpace}{1.75}

        \newcommand*\MyRay{
            \draw[ray] (0.2, 1+0.4*\DS) -- (0.8, 0);
        }
        \newcommand*\MetalAbove{
            \fill[metal] (0, 1) rectangle (1, 1+0.8*\DS);
        }
        \newcommand*\nHat[1]{
            \draw[interface2, figGreen, rotate=#1] (C) +(-0.3, 0) -- +(0.3, 0);
            \draw[vector, figGreen, rotate=#1] (C) to +(0, -0.3) coordinate (normal);
        }
        \newcommand*\ScatterAtFace{
            \coordinate (C) at (0.5, 1);
            \begin{scope}[vector/.append style={shorten >=3pt}]\nHat{-20}\end{scope}\node[figGreen, below right, xshift=-3.3pt, yshift=2.4pt, inner sep=0.5pt] at (normal) {$\bn_{\rm hit}$};
            \draw[ray] (1, 1.4) -- (C);
            \draw[ray2] (C) -- (0.4, 1.4);
            \draw[ray2] (C) -- (0.1, 0.4);
        }
        \newcommand*\CaseNumber[1]{
            \node[below] at (0.5, 0) {Case #1};
        }
        \matrix (m1) [cell,
            above delimiter={\{\hspace{-5pt}},
            label={[yshift=3pt]above: Group 1: without reconstructed interface},
            column sep={\AxisSpace*\CellSize,between origins},
            row sep={\AxisSpace*\CellSize,between origins}
        ] {
            & &
            \MetalAbove\MyRay\CaseNumber{1}
            \\
            \fill[unknown] (0, 0) rectangle (1, 1+0.8*\DS);
            \node[above,inner sep=0.5pt] at (0.5, 1.21) {$P < P_\text{tol}$};
            \MyRay\CaseNumber{2}
            &
            \fill[unknown] (0, 0) rectangle (1, 1);
            \draw[ray] (0.5, 0.6) coordinate (C) -- (0.8, 0);
            \draw[figMaroon, fill=figMaroon] (C) circle[radius=1pt];
            \CaseNumber{3}
            &
            \fill[unknown] (0, 0) rectangle (1, 1);
            \MetalAbove\MyRay\CaseNumber{6}
            \\ &
            \fill[metal] (0, 0) rectangle (1, 1);
            \ScatterAtFace\CaseNumber{10}
            &
            \fill[unknown] (0, 0) rectangle (1, 1);
            \coordinate (C) at (0.5, 0.5);
            \nHat{15}\node[figGreen, left, xshift=-1.5pt, yshift=0pt, inner sep=0.6pt, fill=white] at (normal) {$\bn_{\rm hit}$};
            \draw[ray, rotate around={40:(C)}] (0.5, 1.3) -- (C);
            \draw[ray, rotate around={40:(C)}] (C) -- (0.5, -0.15);
            \draw[ray2, rotate around={-10:(C)}] (C) -- (0.5, 1.2);
            \draw[ray2, rotate around={25:(C)}] (C) -- (0.5, 0);
            \CaseNumber{11}
            \\
        };
        \matrix (m2) [cell, right=of m1, xshift=-5mm,
            above delimiter={\{\hspace{-5pt}},
            label={[yshift=3pt]above:Group 2: with reconstructed interface},
            column sep={\AxisSpace*\CellSize,between origins},
            row sep={\AxisSpace*\CellSize,between origins}
        ] {
            \fill[metal] (0, 0) -- (0, 1) -- (0.1, 1) -- (0.5, 0) -- cycle;
            \draw[interface] (0.1, 1) -- (0.5, 0);
            \MetalAbove\MyRay\CaseNumber{4}
            &
            \fill[metal] (0, 0) -- (0, 1) -- (0.1, 1) -- (0.5, 0) -- cycle;
            \draw[interface] (0.1, 1) -- (0.5, 0);
            \MyRay\CaseNumber{7}
            & \\
            \fill[metal] (0.3, 0) -- (0.7, 1) -- (1, 1) -- (1, 0) -- cycle;
            \draw[interface] (0.3, 0) -- (0.7, 1);
            \MetalAbove\MyRay\CaseNumber{5}
            &
            \fill[metal] (0, 1) -- (0, 0.4) -- (1, 0.6) -- (1, 1) -- cycle;
            \draw[interface] (0, 0.4) -- (1, 0.6);
            \MetalAbove\MyRay\CaseNumber{5}
            &
            \fill[metal] (1, 0) -- (1, 1) -- (0.1, 1) -- (0.5, 0) -- cycle;
            \draw[interface] (0.1, 1) -- (0.5, 0);
            \MetalAbove\MyRay\CaseNumber{5}
            \\
            \fill[metal] (0, 0) -- (0, 0.5) -- (1, 0.8) -- (1, 0) -- cycle;
            \draw[interface] (0, 0.5) -- coordinate (C) (1, 0.8);
            \draw[ray] (0, 0.9) -- (C);
            \draw[ray2] (C) -- (0.8, 0.1);
            \draw[ray2] (C) -- (0.8, 1.2);
            \CaseNumber{8}
            &
            \fill[metal] (0, 0) -- (0, 1) -- (0.7, 1) coordinate (P1) -- (1, 0.2) coordinate (P2) -- (1, 0) -- cycle;
            \draw[interface] (P1) -- coordinate (C) (P2);
            \draw[vector, rotate around={-90:(C)}] (C) -- (1, 0.2) coordinate (normal);
            \node[below, xshift=2pt, yshift=2pt] at (normal) {$\bn_{\rm VoF}$};
            \ScatterAtFace\CaseNumber{9}
            \\
        };
    \end{tikzpicture}
    \caption[Classification of the ray--interface interaction cases]{
        Classification of the ray--interface interaction cases in Alg.~\ref{alg:ray_tracing}.
        The wavy arrows show the ray paths in a square cell,
        with maroon denoting the incident ray and its continuation in Case~11 and orange denoting the reflected and refracted rays.
        The solid white and light navy areas represent gas and metal,
        while the transition cells ($0<\alpha<1$) in which the interface has not been reconstructed are filled with navy dots.
        The three rows correspond to no interaction, absorption, and scattering.
        The teal solid lines show the estimated interface position,
        whereas in Group~2 the interface reconstructed by the VoF method is shown by the thick black line. The normal to the reconstructed interface and the normal selected at the hit are denoted by $\bn_{\rm VoF}$ and $\bn_{\rm hit}$, respectively. The remaining power of the branch is $P$ and the power cutoff is $P_\text{tol}$.
    }
    \label{fig:cases}
\end{figure}

At an interface hit, the reflected branch follows the direction $\bs^{\rm r}$ of Eq.~\eqref{eq:ovv2-reflection}, in which $\bs_{m-1}$ and $\bn_m$ stand for the incident direction $\bs$ and the selected normal $\bn_{\rm hit}$.
To distribute the absorbed laser power among the cells in the interfacial layer, the transmitted ray is traced in the refracted direction
\begin{equation}\label{eq:refraction}
    \bs^{\rm a} = \cos\theta^{\rm a}\qty(\bn_{\rm hit}
        + \frac{\bs - \qty(\bs\vdot\bn_{\rm hit})\bn_{\rm hit}}
        {\Re\sqrt{\varepsilon - \sin^2\theta}}),
\end{equation}
where $\cos\theta=\bs\vdot\bn_{\rm hit}$ is the cosine of the angle of incidence, and the refraction angle $\theta^{\rm a}$ is given by the generalized form of Snell's law~\cite{modest2013radiative}
\begin{equation}\label{eq:Snell}
    \tan\theta^{\rm a} = \frac{\sin\theta}{\Re\sqrt{\varepsilon - \sin^2\theta}}.
\end{equation}
At oblique incidence, the refracted ray is inclined to the interface normal, so that the distribution of the absorbed power among the cells generally differs from that obtained with the rescaled gradient for the simplified source. However, for the metals considered in this paper,  the small angle of refraction fully justifies treating the absorbing branch as normal to the interface in the local reconstruction of the absorbed flux for the interface sharply resolved by the geometric VoF method.
The formulation can be further extended to partially transparent materials by accounting for the  ray propagation along the refraction direction.

Let $\bp$ and $\bx_{\rm f}$ denote the initial point of the ray segment in the current cell and its intersection with the exit face, respectively. The length of this segment is $\Delta s=\abs{\bx_{\rm f}-\bp}$. The position of a hit along the segment is specified by the dimensionless parameter $\zeta_{\rm hit}$, so that $\bx_{\rm hit}=\bp+\zeta_{\rm hit}(\bx_{\rm f}-\bp)$. For an interior hit (Case~\ref{case:internal_hit}), $\zeta_{\rm hit}$ is obtained by intersecting the ray with the reconstructed interface. For a hit at the entrance to the cell (Cases~\ref{case:face_hit} and~\ref{case:only_metal}), $\zeta_{\rm hit}=0$.
In Case~\ref{case:scatter_without_interface}, the interface has not been reconstructed, and the hit position is approximated by $\zeta_{\rm hit}=1-\alpha$.
The selected normal is $\bn_{\rm hit}=\bn_{\rm VoF}$ for an interior reconstructed hit (Case~\ref{case:internal_hit}), and $\bn_{\rm hit}=\bn_\alpha$ for face hits and cells without reconstruction (Cases~\ref{case:face_hit}--\ref{case:scatter_without_interface}).
The interacting fraction is $\chi=\alpha$ in an unresolved transition cell (Case~\ref{case:scatter_without_interface}) and $\chi=1$ otherwise.
With $A_{\rm hit}$ evaluated from Fresnel's relations~\eqref{eq:A}--\eqref{eq:Rperp}, the reflected, absorbed, and passing powers are
\begin{equation}\label{eq:ray-power-split}
    P^{\rm r}=\chi(1-A_{\rm hit})P,
    \qquad P^{\rm a}=\chi A_{\rm hit}P,
    \qquad P^{\rm pass}=(1-\chi)P.
\end{equation} Here $P$ is the incident power immediately before the split. Both $P_0$ and $P$ are initialized to $P^{\rm r}$ for the reflected branch and to $P^{\rm a}$ for the absorbing branch. If $P^{\rm pass}>0$, the incident branch continues with $P=P^{\rm pass}$, while $P_0$ remains unchanged.
In cells containing metal, the power assigned to the cell depends on the estimated length $\ell_\met$ of the ray segment in the metal (Cases~\ref{case:low_energy}, \ref{case:first_absorbing_cell}, \ref{case:absorb_with_interface}, and~\ref{case:absorb_without_interface}). For a segment crossing the reconstructed interface in Case~\ref{case:absorb_with_interface}, $\ell_\met=(1-\zeta_{\rm hit})\Delta s$ if the ray enters the metal and $\ell_\met=\zeta_{\rm hit}\Delta s$ if it leaves the metal. For a segment wholly in the metal, $\ell_\met=\Delta s$. The full segment length is also used in Cases~\ref{case:low_energy}, \ref{case:first_absorbing_cell}, and~\ref{case:absorb_without_interface}. In each absorption step, the contribution to the cell is $\Delta P=\min\{P,P_0\min(\ell_\met/\Delta x,\alpha)\}$, where $\Delta x=V_c^{1/3}$. After each absorption step, the remaining power $P$ is reduced by $\Delta P$, while $P_0$ remains fixed for the lifetime of the branch. Each increment $\Delta P$ is one of the contributions $\Delta P^i_{k,c}$ in Eq.~\eqref{eq:ovv2-Qc}.

\subsection{Pressure-velocity coupling}

After the energy equation has been solved, the momentum equation~\eqref{eq:momentum_conservation} and the dilatation constraint~\eqref{eq:mass_conservation} are solved together using a projection method similar to the pressure-implicit with splitting of operators (PISO) algorithm~\cite{Issa1986}. However, whereas the standard PISO algorithm enforces a divergence-free velocity field, the projection step enforces  the dilatation rate constraint~\eqref{eq:mass_conservation} to account for the solid--liquid density jump and thermal density variations.
The momentum equation is discretized as follows:
\begin{equation}\label{eq:v_scheme}
    \begin{multlined}
    \frac{\newt{\rho}\newt{\bv} - \oldt{\rho}\oldt{\bv}}{\Delta t}
    + \div(\newt{\rho}\oldi{\bv} \otimes \newt{\bv}) = -\grad\newt{p}
    + \div(\newt{\mu}\qty(\grad\newt{\bv} + (\grad\oldi{\bv})^\tran))\\
    - \frac{2}{3}\grad\qty(\newt{\mu}\div\oldi{\bv})
    - K\newt{\alpha}\frac{(\newt{\alpha}-\newt{\phi})^2}{(\newt{\phi})^2+\epsilon}\newt{\bv}
    - \newt{\gamma}(\div\bn_{\newt\alpha})\grad\newt{\alpha}\\
    + \dv{\newt{\gamma}}{T}\qty(\bn_{\newt\alpha}\cp\grad{\newt T}\cp\bn_{\newt\alpha})|\gradf{\newt\rho}\newt\alpha|
    + \frac{3-\evapor{b}}{4}\evapor{p}(\newt{T})\grad\newt{\alpha},
    \end{multlined}
\end{equation}
which can be rewritten as
\begin{equation}
    \newt{\bv} = \mathcal{A}^{-1}\qty(\newt{\vb*{r}} - \mathcal{H}(\oldi{\bv}, \oldt{\bv}) - \grad \newt{p}),
    \label{eq:new_velocity}
\end{equation}
where $\mathcal{A}$ is the diagonal part of the discretized momentum operator, $\mathcal{H}(\oldi{\bv}, \oldt{\bv})$ consists of the off-diagonal matrix coefficients for all neighboring cells multiplied by the corresponding velocities, and $\newt{\vb*{r}}$ represents the source terms.

Since the metal density is an explicit function of the volume fractions $\alpha$ and $\phi$,
as well as the temperature $T$, the continuity equation is not directly integrated.
Instead, the cell-centered dilatation rate is obtained from the continuity equation
\begin{equation}\label{eq:div_vel}
    \newt{(\div\bv)} = - \frac{\qty(\rho_{\liq\melt} - \rho_\sol)\oldi{D}_t\newt{\phi}
        + \newt{\phi}\newt{\rho_\liq^\prime}\oldi{D}_t\newt{T}}
        {\newt{\phi}\newt{\rho_\liq} + \qty(1-\newt{\phi})\rho_\sol},
\end{equation}
where $\rho_{\liq\melt} = \rho_\liq(T_\melt)$ is the liquid density at the melting temperature, at which the isothermal phase change occurs, and
\begin{equation}
    \oldi{D}_t\newt\psi = \frac{\newt{\psi} - \oldt{\psi}}{\Delta t} + \oldi{\bv} \vdot \grad{\newt{\psi}}
\end{equation}
is the discretized form of the material derivative.
Taking the divergence of Eq.~\eqref{eq:new_velocity} yields the variable-coefficient Poisson equation for the updated pressure
\begin{equation}
    \newt{(\div\bv)}  = \div(\mathcal{A}^{-1}\qty(\newt{\vb*{r}} - \mathcal{H}(\oldi{\bv}, \oldt{\bv}))) - \div(\mathcal{A}^{-1} \grad \newt{p}).
    \label{eq:poisson_equation}
\end{equation}
The updated pressure $\newt{p}$ is obtained by solving Eq.~\eqref{eq:poisson_equation}, whose left-hand side is calculated from Eq.~\eqref{eq:div_vel}, and
the velocity $\newt{\bv}$ is then updated by substituting $\newt{p}$ into Eq.~\eqref{eq:new_velocity}.

The built-in face-centered continuum surface force discretization is well balanced for high density ratios~\cite{Francois2006FcCSF}. Therefore, density scaling, i.e., the rescaling~\eqref{eq:rescaled_factor} with $f=\rho$, is not applied in the surface tension and recoil pressure terms that use this discretization, whereas it is applied in the cell-centered thermocapillary term. In practice, while density scaling can reduce the computing time by damping the forces in the gas phase, applying it to the surface tension and recoil pressure terms deteriorates the mesh convergence.

For the balanced formulation, the dominant error arises from inaccurate curvature evaluation~\cite{Francois2006FcCSF,Scheufler2023Roenby}, which is especially critical where capillary and thermocapillary phenomena are the primary driving forces. To reduce this error, the advanced curvature evaluation methods originally implemented for the geometric VoF method in OpenFOAM by Scheufler and Roenby~\cite{Scheufler2023Roenby} are employed, namely the height function method, the parabolic fit method, and the reconstructed distance function method.

\subsection{Smoothing of liquid metal fraction}

As discussed in Ref.~\cite{Panov2025}, enthalpy methods introduce a stepwise movement of the phase front. To mitigate this effect, the piecewise form of $\phi(h)$ defined by Eq.~\eqref{eq:phi} is smoothed. A similar approach is also used in Refs.~\cite{Budak1965Smoothing, Azaiez2016SmoothingMelting}.
For this purpose, the liquid fraction within the metal, $\phiM$, is approximated using a smooth sigmoid function
\begin{equation}\label{eq:sigmoid_def}
    \phiM(h) = \sigm\qty(\frac{\rho_1(h-h_1)}{\rho_1(h-h_1) + \rho_2(h_2-h)} - \frac12),
\end{equation}
where $\sigm(\xi) \in (0,1)$ is defined such that $\sigm(0) = 1/2$ and $\sigm'(0) = 1$.
In the numerical examples in this work, the following sigmoid function is used
\begin{equation}\label{eq:erf_sigmoid}
    \sigm(\xi) = \frac12\erf\qty(\sqrt{\pi}\,\xi) + \frac12.
\end{equation}

\subsection{Mass correction}\label{subseq:mass_conserv}

The numerical implementation presented above does not ensure exact mass conservation,
which poses a challenge for problems where global mass conservation in the metal phase is essential.
The spurious mass variation stems from the bounding procedures of Sec.~\ref{subsec:vof} and, predominantly, from approximation errors in the dilatation rate computed from Eq.~\eqref{eq:div_vel}. Due to the elliptic nature of the pressure equation~\eqref{eq:poisson_equation}, these errors propagate over the entire melt pool,  and affect the motion of the gas--metal interface governed by the advection equation~\eqref{eq:advection_VOF}. The accumulation of these errors leads to a progressive deterioration of the mass balance, necessitating the introduction of a mass-correction procedure.

To account for these numerical inaccuracies, the continuity equation for the metal phase is modified as follows:
\begin{equation}\label{eq:mass_cons_corr}
    \pdv{\rho_\met}{t} + \div (\rho_\met \bv) = \phi \dot\rho_\corr,
\end{equation}
where $\rho_\met = \phi \rho_\liq + (\alpha - \phi)\rho_\sol$
and $\dot\rho_\corr(t)$ is the correction source term that compensates for the mass imbalance.
In the absence of molten metal flow across the domain boundary, $\dot\rho_\corr(t)$ can be determined from a proportional control applied to the global mass conservation:
\begin{equation}\label{eq:global_mass_cons_corr}
    \dv{m_\met(t)}{t} = - \frac{m_\met(t) - m_\met(0)}{\tau},
\end{equation}
where
\begin{equation}\label{eq:mass}
    m_\met(t) = \int_\Omega \rho_\met \dd{V}
\end{equation}
is the total mass of the metal and $\tau$ is the time scale of the mass-correction feedback,
which governs the duration over which the mass correction is enforced.
Substituting Eq.~\eqref{eq:mass_cons_corr} into Eq.~\eqref{eq:global_mass_cons_corr} gives the correction term
\begin{equation}\label{eq:rho_corr}
    \dot\rho_\corr = -\frac{m_\met - m_\met(0)}{V_\liq \tau},
\end{equation}
where $V_\liq = \int_\Omega \phi \dd{V}$ is the volume of the liquid metal.

The discretization of Eq.~\eqref{eq:mass_cons_corr}, written with $\phi=\alpha\phiM$ of Eq.~\eqref{eq:phi_met} and combined with the advection equation~\eqref{eq:advection_VOF}, finally gives
\begin{equation}\label{eq:divU_corrected}
  \newt{(\div\bv)} = - \newt\alpha\frac{\qty(\rho_{\liq\melt} - \rho_\sol)\oldi{D}_t\newt{\phiM}
    + \newt{\phiM}\qty(\newt{\rho_\liq^\prime\!} \oldi{D}_t \newt{T} - \newt{\dot\rho}_\corr)}
        {\newt{\phiM} \newt\rho_\liq + \qty(1-\newt{\phiM}) \rho_\sol}.
\end{equation}

Unlike direct mass-injection methods, such as those described in Refs.~\cite{Zenz2024MassOfFluid,Koch2016bublecollapse}, where global mass conservation is enforced through direct density adjustment, the present approach achieves mass conservation indirectly. Specifically, the dilatation rate equation~\eqref{eq:mass_conservation} is modified to incorporate a source term analogous to a volumetric injection distributed uniformly over the melt. In the projection step, the corrected dilatation rate enters the pressure equation~\eqref{eq:poisson_equation}, and the resulting pressure gradient corrects the velocity through Eq.~\eqref{eq:new_velocity}. The next advection step transports the metal volume fraction with the corrected velocity and thus adjusts the position of the gas--metal interface without directly modifying the density field.

\subsection{Sub-surface temperature reconstruction}\label{subseq:temp_reconstruction}

In evaporation-dominated regimes, the recoil pressure in Eq.~\eqref{eq:momentum_conservation} and the evaporative cooling in Eq.~\eqref{eq:h_eq} are the dominant interfacial source terms. Both are proportional to the saturated vapor pressure~\eqref{eq:p_evapor}, which depends exponentially on the interface temperature, so that an accurate evaluation of the interface temperature is crucial for predictive simulations.

In the cell-centered FVM, however, the temperature available for evaluating the source terms is the cell-averaged value $\average{T}$, whereas the interface sources are driven by the temperature $T_s$ of the gas--metal interface itself. In the VoF method, the sources are distributed over at least two cells, so that some of the evaluation points lie farther from the interface.

To estimate the magnitude of this error, consider a laser beam heating the metal surface. The material below the interface sustains a temperature gradient of order $q_\laser/k_\met$, where $k_\met = \phiM k_\liq + (1 - \phiM) k_\sol$ is the thermal conductivity of the metal. Consequently, $\average{T}$ underestimates $T_s$ by an $\order{\Delta x}$ amount, where $\Delta x$ is the element size, irrespective of the formal order of the discretization scheme, so that resolving this error by mesh refinement alone would require significant computational resources.

To overcome this limitation, the interface temperature is reconstructed from the stored cell-centered values using the sub-cell information provided by the geometric VoF method and the ray-tracing algorithm. Since $k_\gas \ll k_\met$, the net absorbed flux is conducted into the metal, and the heat-flux jump condition at the interface reads
\begin{equation}\label{eq:temp_jump}
    -k_\met \pdv{T}{n}\bigg|_s = q_\laser - \evapor{q}(T_s),
\end{equation}
where $n$ is the local normal coordinate increasing into the metal along $\bn_\alpha$. The quantities $\evapor{q}(T_s)$ and $q_\laser$ denote the evaporative heat flux $\evapor{b}\evapor{h}\evapor{p}(T_s)(2\pi RT_s/M_\liq)^{-1/2}$ of Eq.~\eqref{eq:h_eq} and the local absorbed laser flux, respectively. To reconstruct $T_s$ from $\average{T}$, the difference between these temperatures must first be related to the normal temperature gradient in Eq.~\eqref{eq:temp_jump}. With tangential variations neglected, the temperature in the metal is expanded about the interface at $n=0$ as $T(n)=T_s+T_s'n+\order{n^2}$, where $T_s'$ is the normal temperature gradient at the interface. Averaging this expansion over the volume $V_\met$ occupied by the metal in a near-interface cell gives $\average{T}_\met=T_s+T_s'd+\order{\Delta x^2}$, where $d=V_\met^{-1}\int_{V_\met}n\,\dd V$ is the normal distance from the interface to the centroid of this volume. When the contribution of the gas to the cell-averaged temperature is negligible, $\average{T}\simeq\average{T}_\met$. Substituting $T_s'$ from Eq.~\eqref{eq:temp_jump} into the expression for $\average{T}_\met$ and neglecting terms of order $\Delta x^2$ gives
\begin{equation}\label{eq:Ts_reconstruction}
    T_s = \average{T} + \frac{d}{k_\met}\qty\Big(q_\laser - \evapor{q}(T_s)).
\end{equation}
The reconstruction has an $\order{\Delta x^2}$ truncation error and is implicit in $T_s$.

For a given cell-averaged temperature, the solution of Eq.~\eqref{eq:Ts_reconstruction} for $T_s$ requires the absorbed flux $q_\laser$ and the normal distance $d$ in each laser-heated cell of the interfacial layer. The cell-averaged volumetric source $Q_{\laser,c}$ is obtained by ray tracing, while the metal volume fraction and the interface geometry are determined by the geometric VoF method. Since the absorbed power is distributed among two cells, the fraction $w_c$ assigned to cell $c$ is needed to recover $q_\laser$ from $Q_{\laser,c}$. In the mixed interface cell,  the fraction assigned to the mixed cell is taken to be its metal volume fraction, $w_c=\alpha$.
In the next cell in the direction of elementary ray propagation, adjacent to the interface cell, the distance to the interface $d$ and the absorbed flux $q_\laser$  are not available locally, and therefore are estimated from the rescaled gradient used for the simplified source.  The local reconstruction parameters are evaluated as
\begin{equation}\label{eq:percell}
    q_\laser=\frac{Q_{\laser,c}\Delta x}{w_c},
    \qquad
    (w_c,d_c)=
    \begin{cases}
        \left(\alpha,\ \dfrac{\alpha\Delta x}{2}\right)
        & \text{in the mixed interface cell},\\[8pt]
        \left(w_\nabla,\ \left(\dfrac32-w_\nabla\right)\Delta x\right)
        & \text{in the full-metal cell below},
    \end{cases}
\end{equation}
where
\begin{equation}
    w_\nabla=\left|\gradf{\rho c_p}\alpha\right|_c\Delta x,
    \qquad
    \Delta x=V_c^{1/3}.
\end{equation}
Thus, $q_\laser$ and $d$ are obtained from the local source, volume-fraction field, and rescaled gradient, without requiring the laser-beam parameters.

Since Eq.~\eqref{eq:Ts_reconstruction} is implicit in $T_s$, the equation is solved by Newton iterations at a negligible computational cost. The reconstructed temperature then replaces the cell temperature $\newt{T}$, that is, $\average{T}$, in the evaluation of the recoil pressure in Eq.~\eqref{eq:v_scheme} and of the evaporative cooling in Eq.~\eqref{eq:h_scheme} within the near-interface cells.

\subsection{Solution procedure}

The overall solution procedure is summarized in Algorithm~\ref{alg:pres}.
The discrete equations are advanced to the final time $t_\text{end}$ using a segregated algorithm. At each time step, at least two outer iterations are performed to ensure the coupled convergence of the primary variables. Within each outer iteration, inner iterations are performed to solve the enthalpy equation~\eqref{eq:h_scheme} and the pressure equation~\eqref{eq:poisson_equation}. The convergence criteria for these inner iterations are determined by user-specified parameters.

 \begin{algorithm}[H]
         \caption{Implemented solution procedure.}
         \label{alg:pres}
         \begin{algorithmic}
             \State Set initial conditions for $\alpha$, $\bv$, and $T$.
             \State Calculate $h^0$ and $\phi^0$ from $\alpha^0$ and $T^0$.
             \While{$\oldt{t}<t_\text{end}$}
                 \State Update time $\newt{t} = \oldt{t} + \Delta{t}$.
                 \While{not converged (outer correction loop)}
                     \State Find $\alpha$ as a solution of Eq.~\eqref{eq:advection_VOF} using VoF.
                     \State Calculate the laser heat source using ray-tracing Algorithm~\ref{alg:ray_tracing}
                         or Eq.~\eqref{eq:disc-q-laser-simple}.
                     \State Calculate $\phi$ from $\alpha$ and ${h}$ using Eqs.~\eqref{eq:phi_met}
                         and \eqref{eq:sigmoid_def}.
                     \State Calculate $\rho$, $k$, and $c_p$ using Eqs.~\eqref{eq:density},
                         \eqref{eq:conductivity}, and~\eqref{eq:heat_capacity}.
                     \State Calculate $T_s$ using Eqs.~\eqref{eq:Ts_reconstruction}
                         and~\eqref{eq:percell}.
                     \While{not converged (enthalpy correction loop)}
                         \State Find $h$ as a solution of Eq.~\eqref{eq:h_eq} using scheme~\eqref{eq:h_scheme}.
                         \State Calculate $\phi$ from ${h}$ using Eqs.~\eqref{eq:phi_met}
                             and \eqref{eq:sigmoid_def}.
                         \State Calculate ${T}$ from ${h}$ and $\phi$ using Eq.~\eqref{eq:whole_enthalpy}.
                         \State Calculate $\rho$, ${k}$, and ${c}_p$ from Eqs.~\eqref{eq:density},
                             \eqref{eq:conductivity}, and~\eqref{eq:heat_capacity}.
                         \State Calculate $T_s$ using Eqs.~\eqref{eq:Ts_reconstruction}
                             and~\eqref{eq:percell}.
                     \EndWhile
                     \State Calculate $\dot\rho_\corr$ using Eqs.~\eqref{eq:mass}
                         and~\eqref{eq:rho_corr}.
                     \While{not converged (pressure correction loop)}
                         \State Calculate corrected $\div\bv$ using Eq.~\eqref{eq:divU_corrected}.
                         \State Find ${p}$ as a solution of Eq.~\eqref{eq:poisson_equation}.
                         \State Calculate $\bv$ from ${p}$ using Eq.~\eqref{eq:new_velocity}.
                     \EndWhile
                 \EndWhile
             \EndWhile
         \end{algorithmic}
     \end{algorithm}

\section{Project structure}
\label{sec:implem-det}
The \texttt{meltPoolFoam} solver is built upon the OpenFOAM infrastructure, which it modifies and extends with new modules. The source code is distributed at \url{https://github.com/meltPoolFoam/meltPoolFoam} under the GNU General Public License, version 3, and is compiled with OpenFOAM-v2406. The directory structure of the project is presented in Fig.~\ref{fig:structure}, and the individual directories are outlined below.

\FloatBarrier
\begin{center}
\begin{minipage}{0.84\textwidth}
\small
\dirtree{%
.1 /meltPoolFoam.
.2 Allwmake\DTcomment{build script for the entire project}.
.2 applications/.
.3 generatePowderBed/\DTcomment{utility to create powder bed particle distributions}.
.3 meltPoolFoam/\DTcomment{main solver}.
.2 libraries/.
.3 gasMetalThermalProperties/\DTcomment{temperature-dependent gas and metal properties}.
.3 laserHeatSource/\DTcomment{laser heat source models (Gaussian, top hat)}.
.3 movingReferenceFrame/\DTcomment{moving reference frame for translating domain}.
.3 sigmoidFunction/\DTcomment{functions for mushy zone}.
.3 trueArrhenius/\DTcomment{temperature-dependent viscosity model}.
.3 TwoPhaseFlowModel/\DTcomment{interface curvature methods}.
.2 run/\DTcomment{tutorial and benchmark cases}.
.2 src/\DTcomment{supporting header files}.
.2 tools/\DTcomment{visualization and automation tools}.
}
\par
\captionsetup{hypcap=false}
\captionof{figure}{Directory structure of the \texttt{meltPoolFoam} project.}
\label{fig:structure}\end{minipage}
\end{center}

\subsubsection*{Applications}
The \texttt{applications} directory contains the source code for two programs. The first one is the \texttt{meltPoolFoam} solver, which implements the model and numerical methods described in Secs.~\ref{sec:model} and~\ref{sec:num-methods}. The second is \texttt{generatePowderBed}, which generates the initial powder bed as a field of the metal volume fraction $\alpha$. Both applications are fully integrated with the OpenFOAM infrastructure, and their usage is demonstrated in the benchmark cases.

\subsubsection*{Libraries}
The libraries can also be used in other OpenFOAM applications. The \texttt{TwoPhaseFlowModel} library, which provides the curvature evaluation methods of Sec.~\ref{sec:num-methods}, is based in part on the work of Scheufler and Roenby~\cite{Scheufler2023Roenby}. The \texttt{movingReferenceFrame} library implements the moving reference frame with both uniform and non-uniform reference velocity profiles. The remaining libraries, namely \texttt{gasMetalThermalProperties}, \texttt{laserHeatSource}, \texttt{sigmoidFunction}, and \texttt{trueArrhenius}, handle the thermophysical properties and the case setup.

\subsubsection*{Remaining modules}
The general-purpose header files are stored in \texttt{src}. Utilities for reproducing the results, including ParaView visualization scripts, are provided in \texttt{tools}.

\subsubsection*{Running cases}
The \texttt{run} directory contains various tutorial and benchmark cases considered here and in previous studies~\cite{Panov2025}. The recommended starting point for a new user is the \texttt{singleTrackPowderBed316LTutorial} case, a computationally inexpensive single-track melting problem in which the principal features of the solver are illustrated.

\section{Benchmark cases}
\label{sec:benchmarks}

The test cases of this section are used to illustrate the operation of the solver, to verify the temperature reconstruction, and to compare the predictions with experimental data. The computationally inexpensive \texttt{run/singleTrackPowderBed316LTutorial} case serves as an introduction to the solver, while the remaining cases are benchmarks. In the one-dimensional laser heating problem of Sec.~\ref{sbsc:1d-heating}, the sub-surface temperature reconstruction is verified against analytical and fine-mesh reference solutions. The ray-tracing algorithm is then verified for an irradiated sphere in Sec.~\ref{sbsc:ray-tracing-verification}. In the first benchmark, \texttt{run/singleTrackThermocapillary316L}, laser melting of stainless steel 316L is simulated under thermocapillary-dominated conditions, following the study by Panov~et~al.~\cite{Panov2026DataAsimilation}. In the second benchmark, \texttt{run/singleTrackIN718AMBench2025}, single- and multiple-track melting of nickel alloy 718 are simulated under the conditions of the Additive Manufacturing Benchmark Challenge of the National Institute of Standards and Technology~\cite{AMBench2025}. In the final benchmark, \texttt{run/stationaryKeyholeTi64Cunningham2019}, the predictions of transient keyhole formation in Ti--6Al--4V are compared with the \textit{in situ} X-ray images obtained by Cunningham~et~al.~\cite{Cunningham2019Xray}.

\suppressfloats[t]
\subsection{\texorpdfstring{One-dimensional laser heating}{One-dimensional laser heating}}\label{sbsc:1d-heating}

The effect of the sub-surface temperature reconstruction introduced in Sec.~\ref{subseq:temp_reconstruction} is assessed in one-dimensional laser heating test problems for which accurate reference solutions are available. In one set of simulations, the heat sources are distributed across the interfacial layer following Brackbill~et~al.~\cite{Brackbill1992CSF}. In the other set, the single-cell approach of the \texttt{laserBeamFoam} solver~\cite{Flint2023LaseBF} is used. In this case, all the energy is deposited into one cell selected according to the metal volume fraction. The surface temperature and the corresponding recoil pressure are compared with the reference solutions.

The reference is the problem of laser heating of a semi-infinite metal occupying $z \geq 0$:
\begin{equation}\label{eq:app_reference}
    (\rho c_p)_\met\pdv{T}{t} = k_\met\pdv[2]{T}{z}, \qquad
    -k_\met \pdv{T}{z}\bigg|_{z=0} = q_\laser - \evapor{q}(T_s), \qquad
    T(z,0) = T_0,
\end{equation}
where $k_\met$ and $(\rho c_p)_\met$ are the thermal conductivity and the volumetric heat capacity of the metal, $T_s = T(0,t)$ is the surface temperature, $\evapor{q}$ is the evaporative heat flux defined in Eq.~\eqref{eq:h_eq}, $T_0 = \SI{293}{\K}$ is the initial temperature, and the constant absorbed flux $q_\laser = \SI{3.0e9}{\W\per\square\m}$ is switched on at $t = 0$. When evaporation is not considered ($\evapor{q} = 0$), the problem admits an analytical time-dependent solution. For cases that include evaporation, the reference solution is obtained numerically on a fine mesh with $\Delta z = \SI{0.02}{\micro\m}$.

The one-fluid counterpart of problem~\eqref{eq:app_reference} is posed on the fixed finite domain $z \in [-l_\gas, l_\met]$, where the gas layer of thickness $l_\gas = \SI{50}{\micro\m}$ lies above a metal layer of thickness $l_\met = \SI{0.95}{\milli\m}$, which is sufficient to approximate a semi-infinite domain over the time interval considered. The metal fraction equals $\alpha = 1$ in the metal, $\alpha = 0$ in the gas, and $\alpha = 0.5$ in the interface cell, to which the surface temperature is attributed. The temperature is governed by
\begin{equation}\label{eq:app_onefluid}
    \rho c_p \pdv{T}{t} = \pdv{}{z}\qty(k\pdv{T}{z}) + \qty\Big(q_\laser - \evapor{q}(T))\,\delta_\Gamma,
\end{equation}
where $\delta_\Gamma$ is the surface delta function of Eq.~\eqref{eq:ovv2-Q-surface}, which localizes the surface sources, the mixture properties are defined by Eqs.~\eqref{eq:conductivity} and~\eqref{eq:heat_capacity}, and adiabatic conditions are imposed on both boundaries. The delta function is approximated either by the rescaled gradient of the metal fraction defined in Eq.~\eqref{eq:rescaled_factor}, following Brackbill~et~al.~\cite{Brackbill1992CSF}, or by the single-cell deposit:
\begin{equation}\label{eq:app_delta}
    \delta_\Gamma = |\gradf{\rho c_p}\alpha|
    \qquad \text{or} \qquad
    \delta_\Gamma =
    \begin{cases}
        1/\Delta z & \text{in the first cell with } \alpha \geq 0.5,\\
        0 & \text{otherwise}.
    \end{cases}
\end{equation}
Since the interface cell has $\alpha = 0.5$, both conventions of the single-cell criterion are considered. With $\alpha \geq 0.5$, the whole energy is deposited into the interface cell, whereas with the strict inequality $\alpha > 0.5$, it is deposited one cell deeper. Equation~\eqref{eq:app_onefluid} is discretized following the implementation of Sec.~\ref{sec:num-methods} with the backward Euler scheme in time. The metal properties are constant and correspond to Ti--6Al--4V (Table~\ref{tab:properties_phase_Ti64}), while the heat capacity of the gas is negligible, $(\rho c_p)_\gas/(\rho c_p)_\met = 10^{-5}$, with equal thermal diffusivities of the phases. The element size is refined from $\Delta z = \SI{50}{\micro\m}$ down to \SI{0.625}{\micro\m}, with the time step scaled proportionally to the element size, and the errors are evaluated at the stage of developed evaporation, $t = \SI{0.8}{\milli\s}$.

As the surface temperature governs the driving forces in the evaporation-dominated regimes, its evaluation is the primary target of the comparison. With reconstruction, the surface temperature is the value $T_s$ given by Eq.~\eqref{eq:Ts_reconstruction}, whereas without reconstruction it is the temperature $T_{\alpha=0.5}$ of the interface cell. The relative errors in the surface temperature and in the recoil pressure integrated across the interfacial layer are defined as
\begin{equation}\label{eq:app_errors}
    \mathcal{E}_T = \frac{\abs{T - T_s^\text{ref}}}{T_s^\text{ref}},
    \qquad
    \mathcal{E}_P = \frac{1}{\evapor{p}\qty(T_s^\text{ref})}\abs{\int \evapor{p}(T) \abs{\gradf{\rho c_p}\alpha} \dd{z} - \evapor{p}\qty(T_s^\text{ref})},
\end{equation}
where $T$ denotes the surface temperature obtained by each method, evaluated in each cell of the interfacial layer for $\mathcal{E}_P$, and $T_s^\text{ref}$ is the surface temperature of the reference solution.

\begin{figure}[t]
    \setlength{\unitlength}{0.0025\textwidth}
    \begin{picture}(400, 175)
    \put(10,20){
        \put(0, 0){\includegraphics[width=0.46\textwidth]{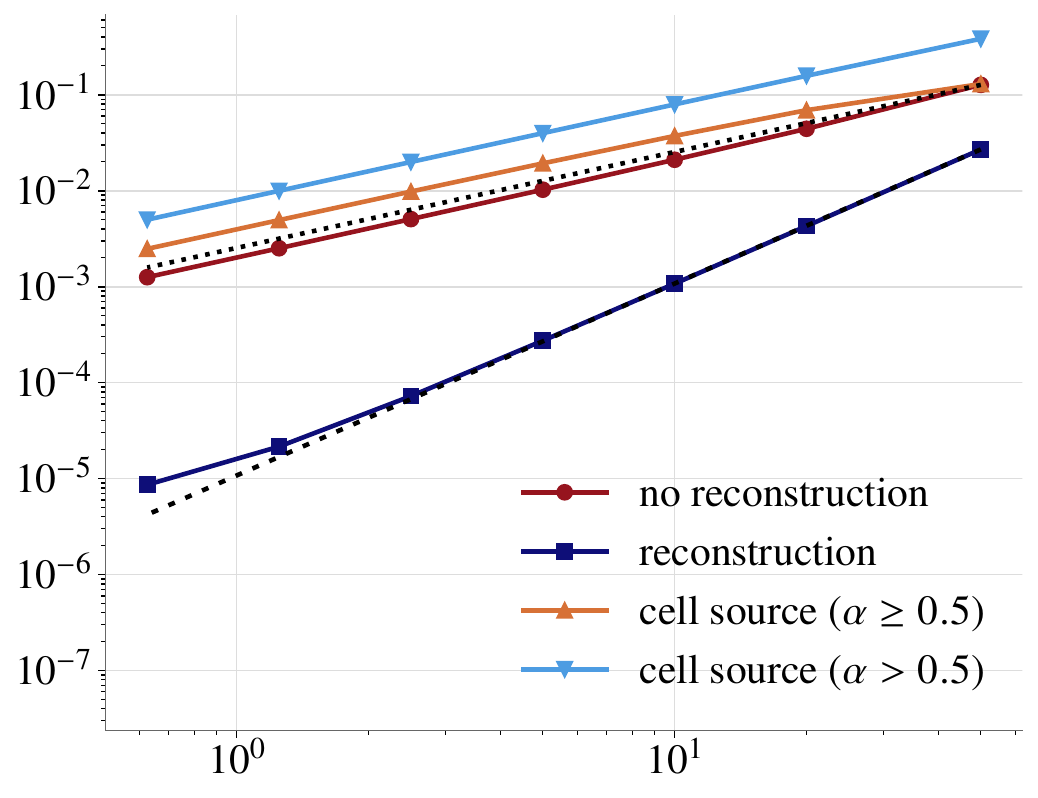}}
        \put(88, -20){(a)}
        \put(65, -8){\footnotesize{Element size $\axissi{\micro\m}$}}
        \put(-8, 45){\rotatebox{90}{\footnotesize Relative error $\mathcal{E}_T$}}
        \put(200, 0){\includegraphics[width=0.46\textwidth]{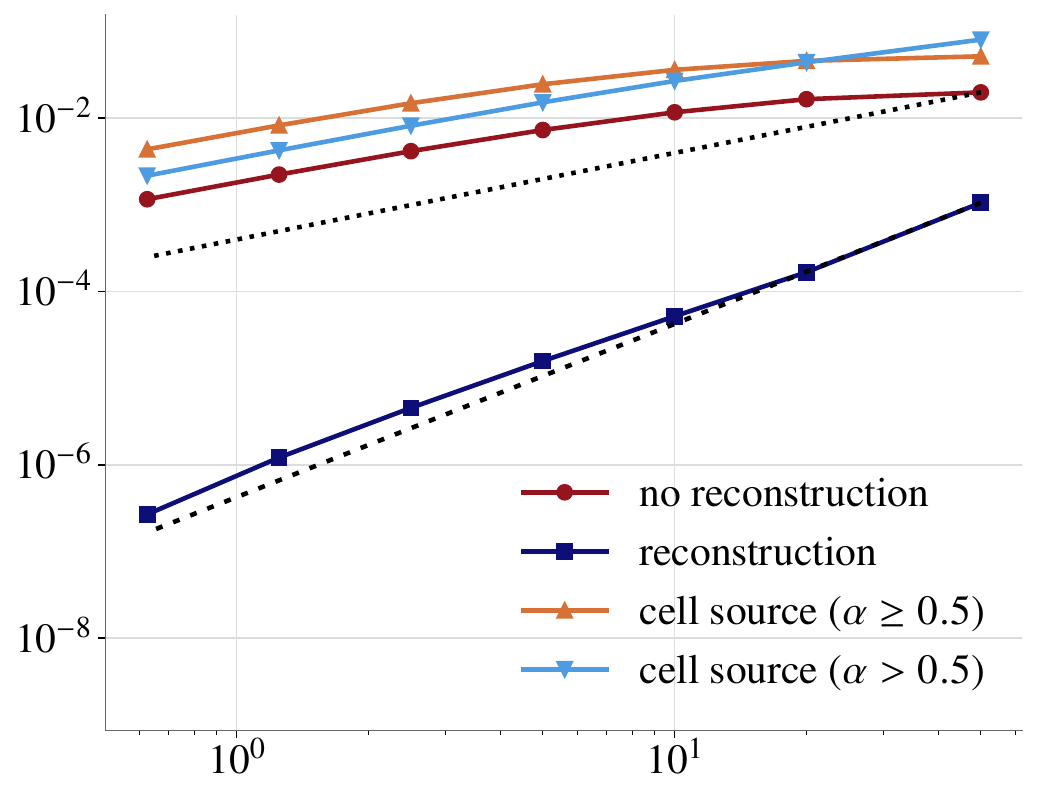}}
        \put(288, -20){(b)}
        \put(265, -8){\footnotesize{Element size $\axissi{\micro\m}$}}
        \put(192, 45){\rotatebox{90}{\footnotesize Relative error $\mathcal{E}_T$}}
        }
    \end{picture}
    \caption{Mesh convergence of the surface temperature error $\mathcal{E}_T$ at $t = \SI{0.8}{\milli\s}$ for the one-dimensional laser heating problem (a) without and (b) with evaporation, evaluated against the analytical solution and the sharp-interface reference solution, respectively. The dotted and dashed lines indicate the first and second orders of convergence.}
    \label{fig:recon_Ts_convergence}
\end{figure}
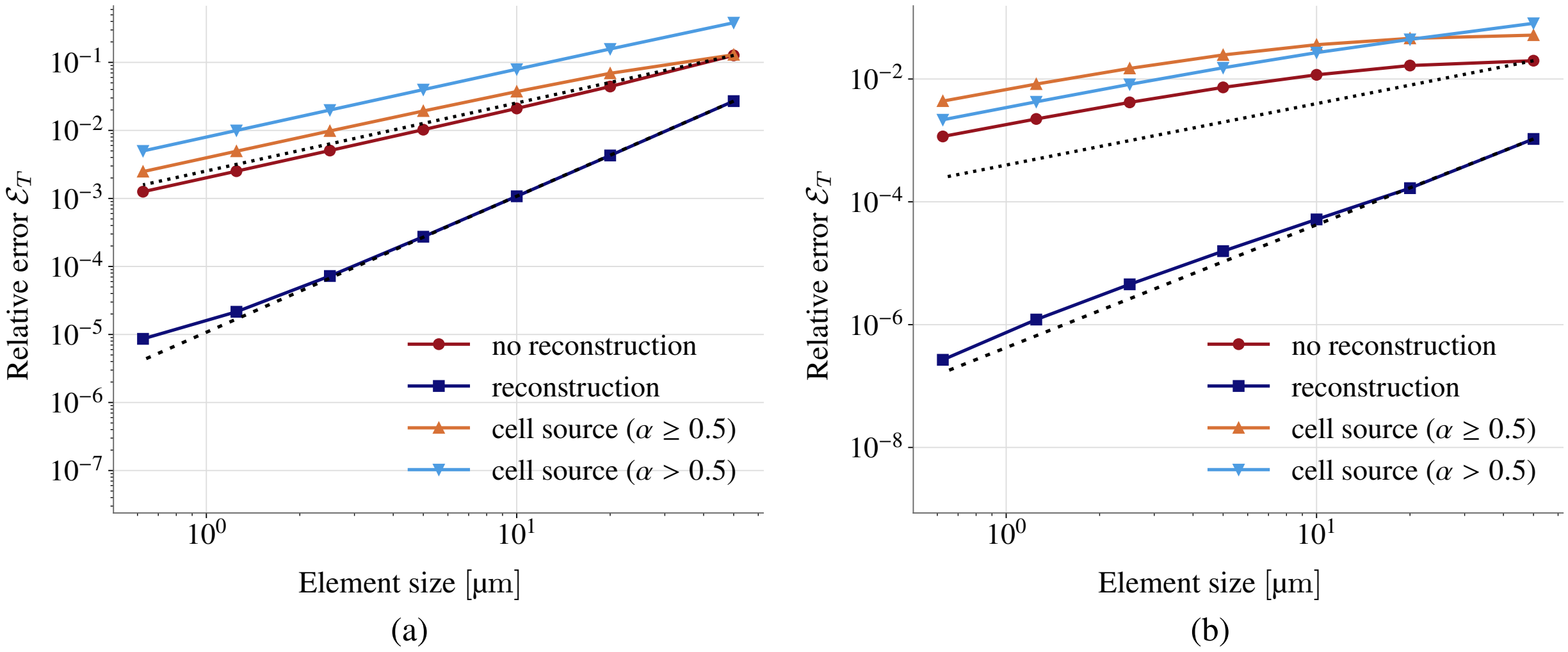

The mesh convergence of $\mathcal{E}_T$ is presented in Fig.~\ref{fig:recon_Ts_convergence}. In both cases, the reconstruction improves the prediction of the surface temperature both in the order of convergence, which increases from the first to the second, and in the overall accuracy. In particular, with evaporation, the error of $T_s$ on the coarsest mesh is smaller than the error of $T_{\alpha=0.5}$ on the $40\times$ finer one. All the approaches without the reconstruction remain first order with substantially larger errors, irrespective of the formal order of the discretization scheme.

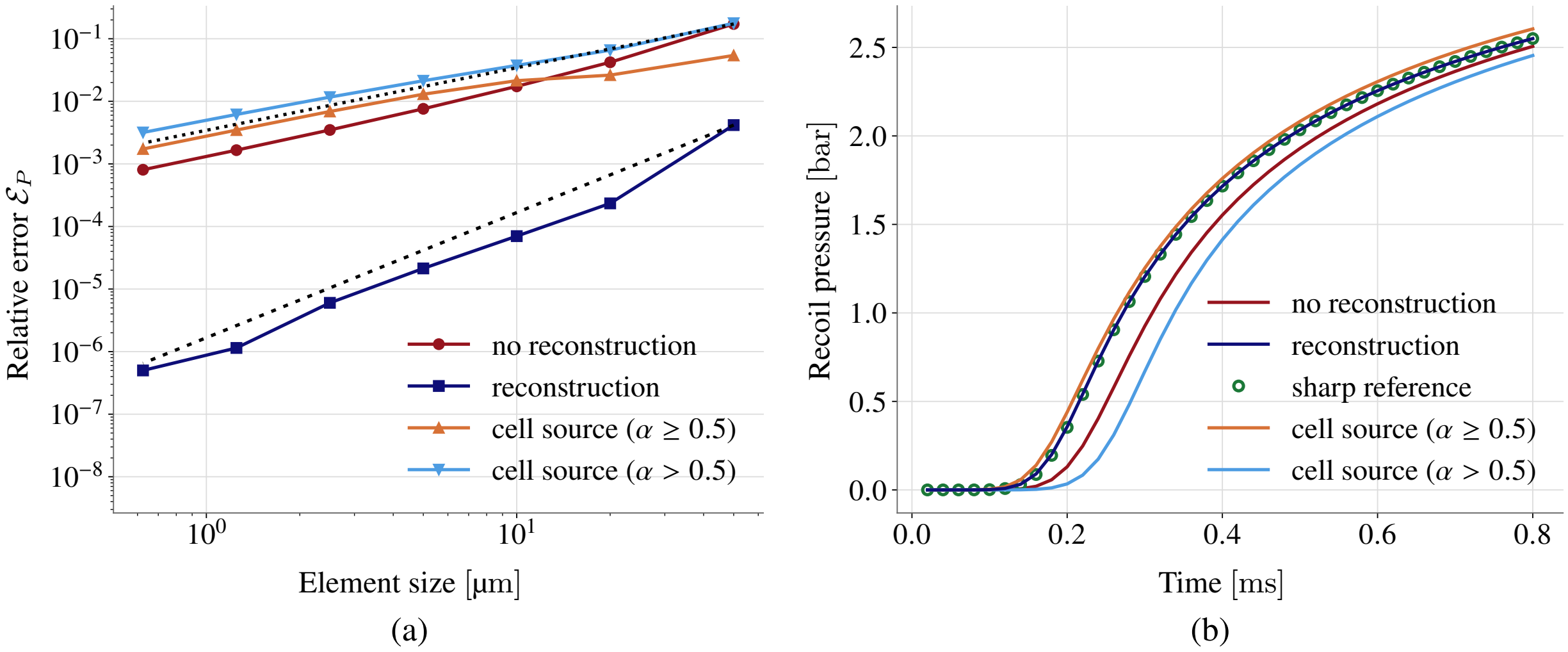
\begin{figure}[t]
    \setlength{\unitlength}{0.0025\textwidth}
    \begin{picture}(400, 175)
    \put(10,20){
        \put(0, 0){\includegraphics[width=0.46\textwidth]{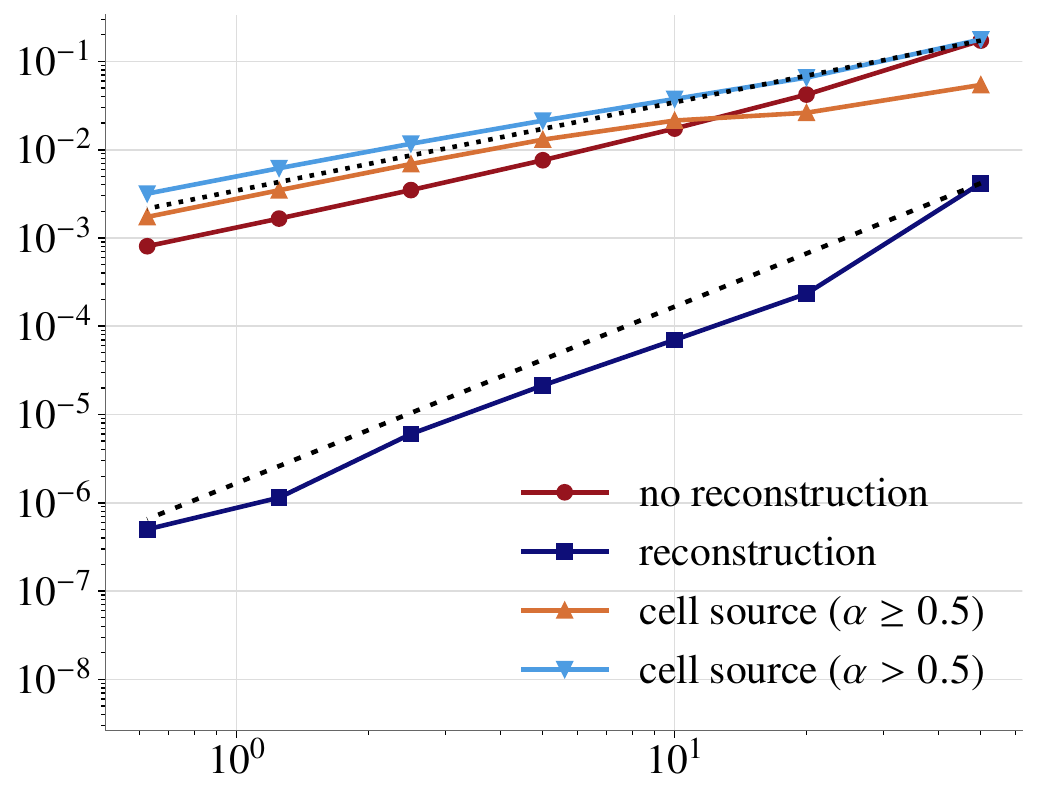}}
        \put(88, -20){(a)}
        \put(65, -8){\footnotesize{Element size $\axissi{\micro\m}$}}
        \put(-8, 45){\rotatebox{90}{\footnotesize Relative error $\mathcal{E}_P$}}
        \put(200, 0){\includegraphics[width=0.46\textwidth]{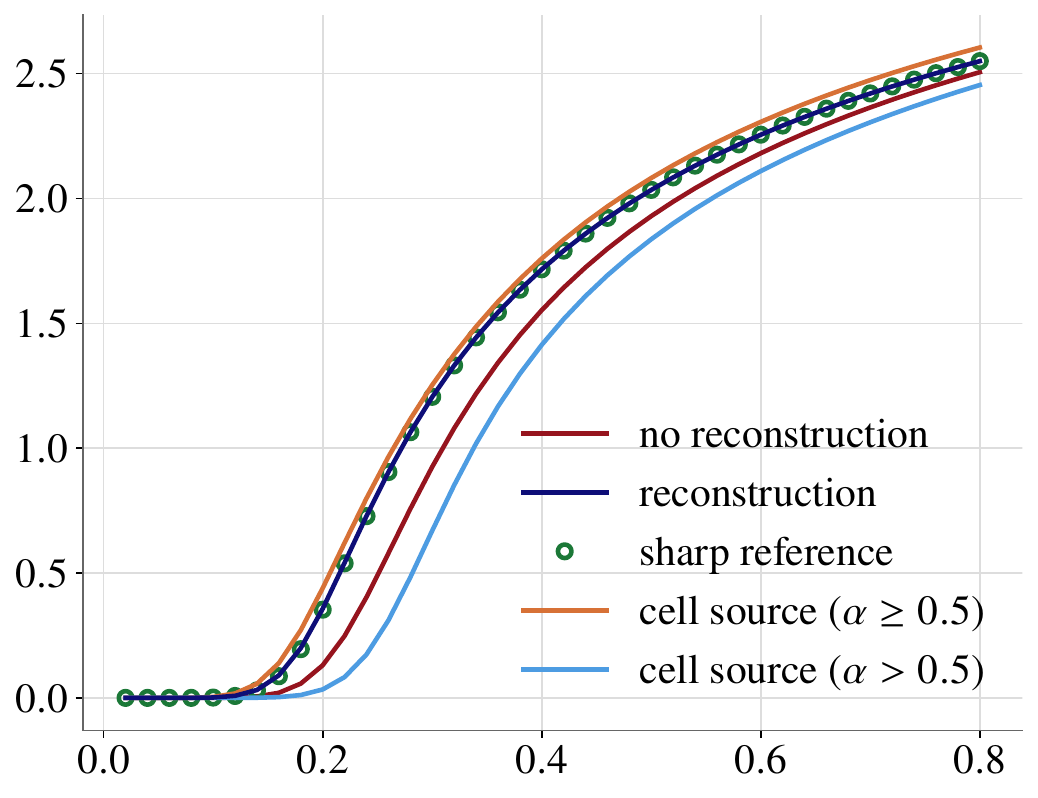}}
        \put(288, -20){(b)}
        \put(280, -8){\footnotesize{Time $\axissi{\milli\s}$}}
        \put(192, 45){\rotatebox{90}{\footnotesize Recoil pressure $\axissi{\pressurebar}$}}
        }
    \end{picture}
    \caption{Verification of the recoil pressure integrated across the interfacial layer. (a) Mesh convergence of the relative error $\mathcal{E}_P$ at $t = \SI{0.8}{\milli\s}$. (b) Time history on the mesh with $\Delta z = \SI{10}{\micro\m}$ compared with the sharp-interface reference solution. The dotted and dashed lines in (a) indicate the first and second orders of convergence.}
    \label{fig:recon_recoil}
\end{figure}

The reconstruction also improves the recoil-pressure prediction, yielding approximately second-order convergence and reducing $\mathcal{E}_P$ below $0.03\%$ on the meshes of \SI{20}{\micro\m} and finer, whereas the remaining approaches converge only at first order (Fig.~\ref{fig:recon_recoil}). The time history reveals a qualitative difference. The reconstructed recoil pressure follows the sharp-interface reference through the onset of evaporation, whereas without the reconstruction the onset is significantly delayed. This delay accounts for the later onset of depression growth observed without reconstruction in Secs.~\ref{sbsc:in718} and~\ref{sbsc:ti64}. The cell source with $\alpha \geq 0.5$ lies within about 2\% of the reference history around $t = \SI{0.8}{\milli\s}$, but this agreement is ill-conditioned, since the minor change of the criterion to $\alpha > 0.5$, which shifts the deposit by a single cell, drastically increases the error and delays the onset the most. This ill-conditioning additionally motivates the use of the proposed ray-tracing model, which distributes the absorbed energy over the interface cells consistently with the rescaled gradient of the metal fraction $|\gradf{\rho c_p}\alpha|$ instead of a threshold criterion.

\suppressfloats[t]
\subsection{\texorpdfstring{Ray-tracing verification}{Ray-tracing verification}}\label{sbsc:ray-tracing-verification}

The absorbed-power calculation of the ray-tracing algorithm is verified for a metal sphere of radius $R$ centered in $\Omega=[0,l]^3$ and surrounded by gas, with the curved interface reconstructed by the geometric VoF method. A collimated top-hat beam of power $P_\laser$ and radius $R$ is directed through the sphere center along $\bs_\laser=(0,0,-1)$ in the beam-fixed reference frame, where $\bv_\reference=-\bv_\laser$. The directional absorptivity is determined from the refractive index $n+\mathrm{i}\kappa$ using Eqs.~\eqref{eq:A}--\eqref{eq:Rperp}. The parameters are given in Table~\ref{tab:ray_tracing_verification}.

\begin{table}[!b]
    \centering
    \begin{threeparttable}[b]
    \caption{Parameters for the ray-tracing verification on an irradiated sphere.}
    \label{tab:ray_tracing_verification}
    \footnotesize
    \begin{tabular}{lccc}
        \hline\noalign{\smallskip}
        Parameter & Symbol & Value & Unit \\[3pt] \hline\noalign{\smallskip}
        Laser power & $P_\laser$ & \num{156} & \mysi{\W} \\[3pt]
        Sphere radius & $R$ & \num{250} & \mysi{\micro\m} \\[3pt]
        Domain length & $l$ & \num{1000} & \mysi{\micro\m} \\[3pt]
        Real part of refractive index & $n$ & \num{3.27} & -- \\[3pt]
        Imaginary part of refractive index & $\kappa$ & \num{4.48} & -- \\
        \hline
    \end{tabular}
    \end{threeparttable}
\end{table}

For a sphere, a specularly reflected ray has no further intersection, and only absorption at the first intersection ($m=1$) is included in the analytical reference. Integration of the absorbed flux over the illuminated hemisphere gives Eq.~\eqref{eq:ray_sphere_reference}.
\begin{equation}\label{eq:ray_sphere_reference}
    P_{\rm abs}^{\rm ref}
    =2P_\laser\int_0^{\pi/2}
    \Abso(\cos\theta_1)\cos\theta_1\sin\theta_1\,\dd\theta_1.
\end{equation}
Numerical quadrature yields $P_{\rm abs}^{\rm ref}\approx\SI{55.95}{\W}$ with a relative accuracy below \num{e-8}. The numerical absorbed power $P_{\rm abs}=\sum_c Q_{\laser,c}V_c$ is averaged over the first 20 time steps, and its relative error is defined by Eq.~\eqref{eq:ray_absorbed_power_error}.
\begin{equation}\label{eq:ray_absorbed_power_error}
    \mathcal{E}_{\rm abs}
    =\frac{\abs{P_{\rm abs}-P_{\rm abs}^{\rm ref}}}{P_{\rm abs}^{\rm ref}}.
\end{equation}

\begin{figure}[t]
    \centering
    \setlength{\unitlength}{0.0025\textwidth}
    \begin{picture}(400,175)
    \put(0,20){
        \put(0,0){\includegraphics[width=0.46\textwidth]{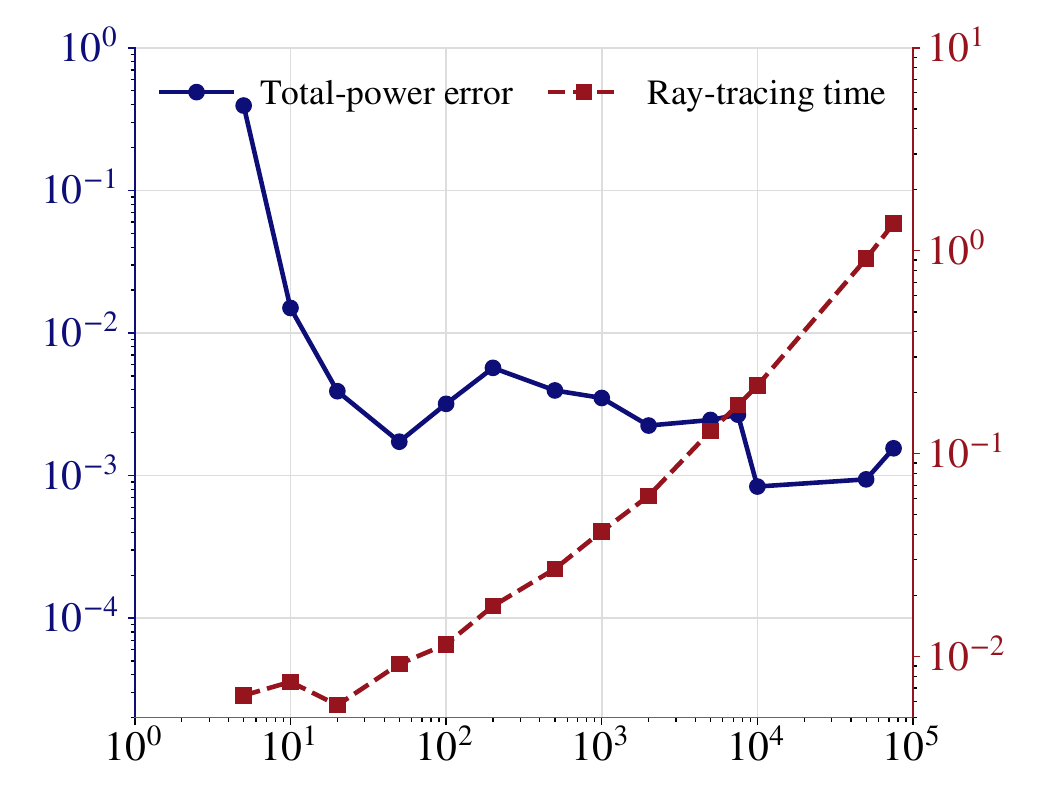}}
        \put(88,-20){(a)}
        \put(65,-8){\footnotesize{Number of rays $N_{\rm ray}$}}
        \put(0,70){\makebox(0,0){\rotatebox{90}{\footnotesize{Relative error $\mathcal{E}_{\rm abs}$}}}}
        \put(185,70){\makebox(0,0){\rotatebox{90}{\footnotesize{Time $\axissi{\s}$}}}}
        \put(215,0){\includegraphics[width=0.46\textwidth]{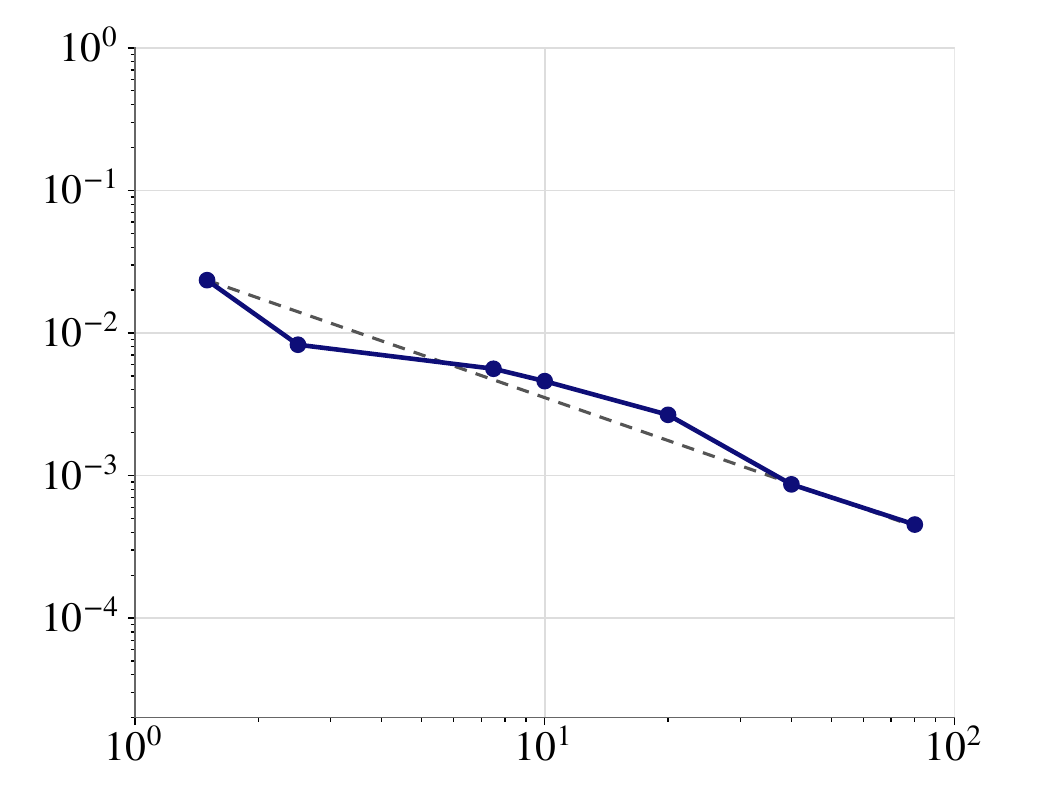}}
        \put(217,70){\makebox(0,0){\rotatebox{90}{\footnotesize{Relative error $\mathcal{E}_{\rm abs}$}}}}
        \put(303,-20){(b)}
        \put(280,-8){\footnotesize{Mesh resolution $R/\Delta x$}}
        }
    \end{picture}
    \caption{Verification of the absorbed power for an irradiated sphere. (a)~The relative error $\mathcal{E}_{\rm abs}$ (left axis, circles) and approximate ray-tracing time (right axis, squares) on the mesh with $R/\Delta x=20$. (b)~Mesh convergence at a nominal ratio of two rays per irradiated upper-interface cell. The dashed line indicates first-order convergence.}
    \label{fig:ray_tracing_verification}
\end{figure}
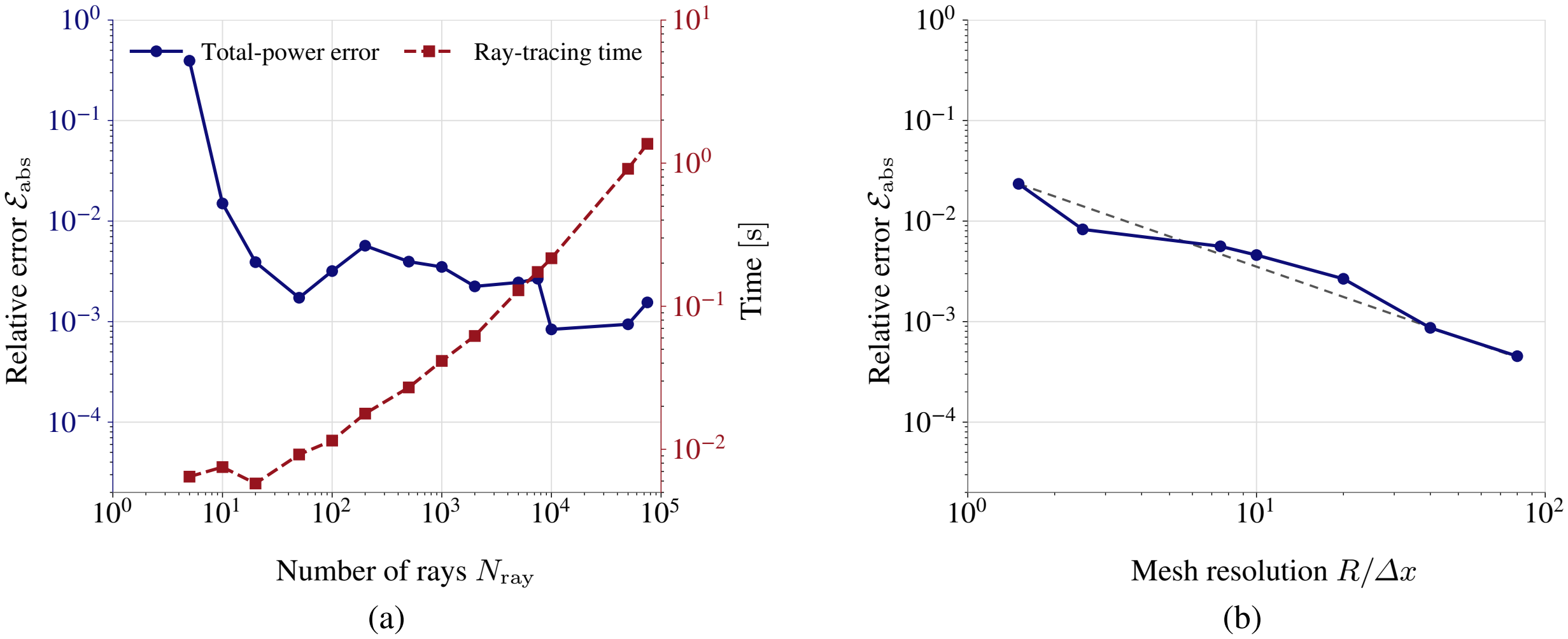

The dependence of the error and ray-tracing time on $N_{\rm ray}$ is shown in Fig.~\ref{fig:ray_tracing_verification}(a) for a fixed $80^3$ mesh. The error decreases with ray sampling until interface-discretization error limits it to approximately $10^{-3}$, after which additional rays provide little improvement. The ray-tracing time, measured on eight cores of an AMD EPYC 9355 processor, increases linearly for sufficiently large $N_{\rm ray}$. For the mesh study in Fig.~\ref{fig:ray_tracing_verification}(b), the ray count is nominally twice the number of irradiated upper-interface cells. The error is below \SI{1}{\percent} even on the coarse mesh with $R/\Delta x=2.5$ and decreases approximately at first order.

\suppressfloats[t]
\subsection{Single-track melting in thermocapillary-dominated regime}\label{sbsc:ss316}
In this benchmark, the single-track laser melting experiments of Panov~et~al.~\cite{Panov2026DataAsimilation} are reproduced numerically. In conduction melting of stainless steel 316L without evaporation, thermocapillary convection dominates the melt pool dynamics and, together with volumetric expansion, shapes the final surface topography. Capturing this micrometer-scale surface deformation relies on the temperature-dependent liquid density, the mass-correction procedure of Sec.~\ref{subseq:mass_conserv}, and the advanced curvature evaluation methods, while the laser radiation is described by the simplified heat source model, which reduces Eq.~\eqref{eq:ovv2-Q-surface} to the direct beam with a constant absorptivity. As the basic element of laser polishing and structuring by remelting, the single track serves as a starting point for simulating these technologies.

\subsubsection{Problem formulation}
The single-track melting of stainless steel 316L is simulated in a rectangular domain $\Omega = [0,l_x] \cross [0,l_y] \cross [0,l_z]$. At the initial time, the domain is filled with metal up to the level $l_\met = \SI{1.5}{\mm}$ in the $z$ direction, with the remaining space occupied by gas. All phases are initially at rest and at the uniform temperature $T_0 = \SI{293}{\K}$. The thermophysical properties of the metal are summarized in Table~\ref{tab:properties_phase_ss316} of Appendix~\ref{app:properties}, while the surface-tension parameters correspond to the sample with the lowest sulfur content, as determined in Ref.~\cite{Panov2026DataAsimilation}. In the single-track simulations described here and in Secs.~\ref{sbsc:in718} and~\ref{sbsc:ti64}, the domain $\Omega$ remains fixed. To reduce the computational cost, the calculations are confined to a window that follows the laser beam. The mesh is translated with the window using the moving-mesh functionality of OpenFOAM, and the fluxes through the cell faces are corrected for mesh motion. The temperature $T_0$ is also imposed on all boundaries. The top boundary is stress-free and open, with the prescribed pressure $p_0 = \SI{e5}{\Pa}$, while zero velocity is imposed on the remaining boundaries. These conditions are expressed mathematically as:
\begin{alignat}{4}
    p &\bigg|_{\partial \Omega(z = l_z)} = p_0,
    &\qquad {\partialderivative{\bv}{n}} &{\bigg|_{\partial \Omega(z = l_z)} = 0},
    &\qquad T &\bigg|_{\partial \Omega(z = l_z)} = T_0,
    &\qquad \partialderivative{\alpha}{n} &\bigg|_{\partial \Omega(z = l_z)} = 0,\\
    \partialderivative{p}{n} &\bigg|_{\partial \Omega(z\neq l_z)} = 0,
    &\qquad \bv &\bigg|_{\partial \Omega(z\neq l_z)} = 0,
    &\qquad T &\bigg|_{\partial \Omega(z\neq l_z)} = T_0,
    &\qquad \partialderivative{\alpha}{n} &\bigg|_{\partial \Omega(z\neq l_z)} = 0.
\end{alignat}

From the initial time, a laser beam with radius $r_\laser$, power $P_\laser$, and a top-hat intensity profile is applied at the fixed coordinates $(x_\laser, y_\laser)$ in the moving window until the time $t_\text{stop}$, after which the simulation continues until $t_\text{end}$ to capture the solidification of the melt pool. The applied simulation parameters are summarized in Table~\ref{tab:properties_sim_ss316}.

The computational window is discretized non-uniformly. The rectangular region encompassing the melt pool is resolved with a fine uniform mesh, while in the outer region the element size grows by 15\% per element in each direction. The extent of the refined region is chosen such that the molten metal remains inside it at all times. The time step is governed by the Courant--Friedrichs--Lewy-type condition, constrained by the maximum flow velocity and the capillary time scale:
\begin{equation}\label{eq:time-limits}
    \Delta t = \min{\qty(\sqrt{\frac{\Delta x^3 \qty( \rho_\liq(T_\melt) + \rho_\gas \rule{0pt}{10pt} ) }{4\pi\gamma_{\max}}},\ 0.1\frac{\Delta x}{|\bv_{\max}|})},
\end{equation}
where $\Delta x$ is the element size in the refined region, $\gamma_{\max}$ is the maximum surface tension, and $\abs{\bv_{\max}}$ is the maximum velocity magnitude.

\begin{table}[t]
    \centering
    \begin{threeparttable}[b]
    \caption[Simulation parameters for the single-track melting of stainless steel 316L.]{Simulation parameters for the single-track melting of stainless steel 316L.}
    \label{tab:properties_sim_ss316}
    \footnotesize
    \begin{tabular}{lccc}
        \hline\noalign{\smallskip}
        Parameter & Symbol & Value & Unit \\[3pt] \hline\noalign{\smallskip}
        Laser power & $P_\laser$ & \num{200}  & \mysi{\W} \\ [3pt]
        Reference velocity & $\bv_\text{ref}$ & (\num{-25},\num{0},\num{0}) & \mysi{\mm\per\s} \\ [3pt]
        Laser beam radius & $r_\laser$ & \num{250}  & \mysi{\micro \m} \\ [3pt]
        Domain sizes    & $l_x,\ l_y,\ l_z$ & \num{4.5}, \num{2.0}, \num{2.2} & \mysi{\mm} \\ [3pt]
        Laser beam coordinates & $x_\laser,\ y_\laser$ & \num{3.55}, \num{1.0} & \mysi{\mm} \\ [3 pt]
        Laser switch-off time & $t_\text{stop}$ & \num{70} & \mysi{\milli\s} \\ [3pt]
        End time & $t_\text{end}$ & \num{80} & \mysi{\milli\s} \\ [3pt]
        \hline
    \end{tabular}
    \end{threeparttable}
\end{table}

\subsubsection{Results}

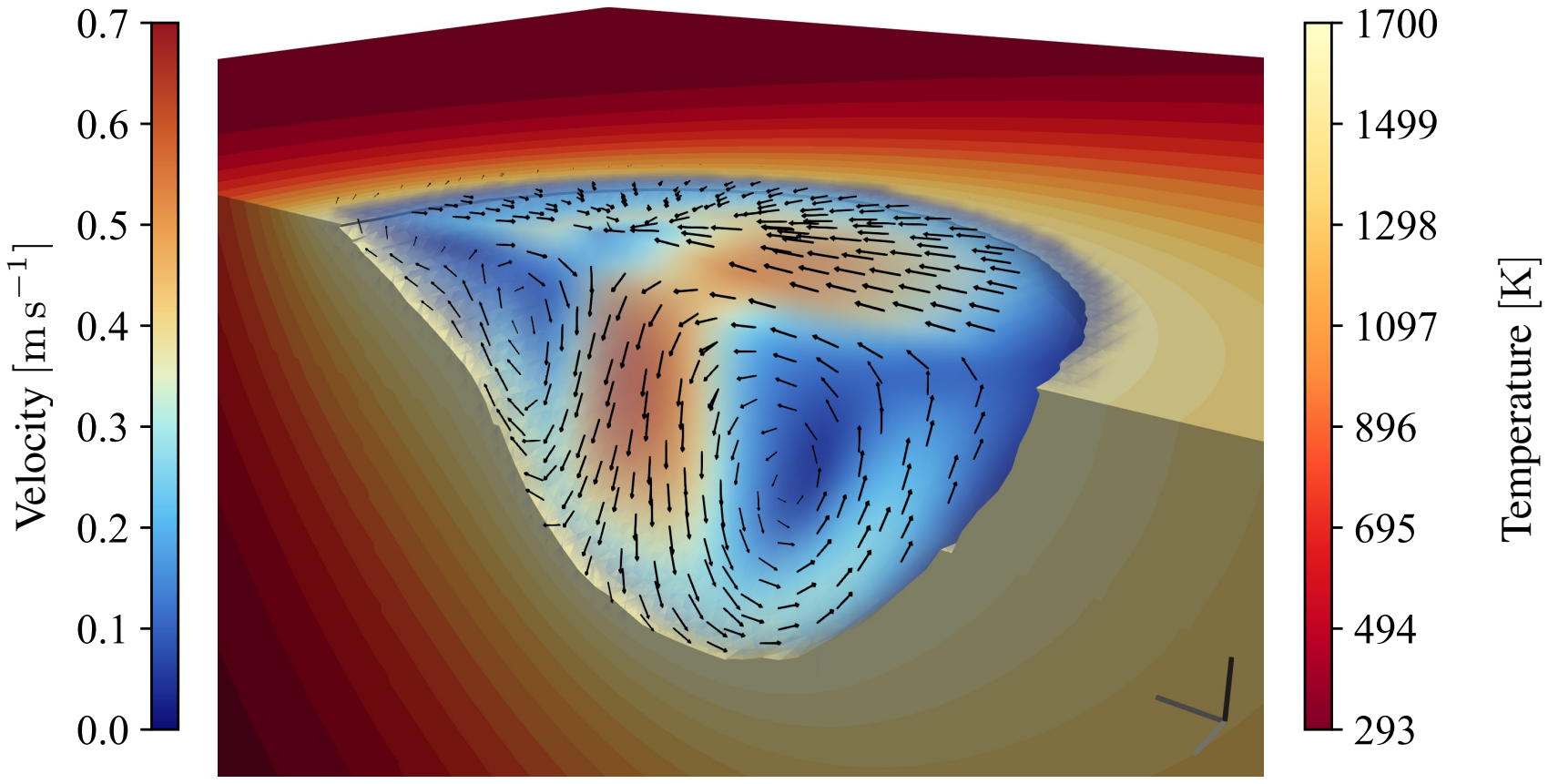
\begin{figure}[!b]
    \centering
    \setlength{\unitlength}{0.0025\textwidth}
    \begin{picture}(400, 142)
    \put(64,0){
        \put(0, 43){\rotatebox{90}{\footnotesize Velocity $\axissi{\m\per\s}$}}
        \put(8, 0){\includegraphics[height=0.348\textwidth]{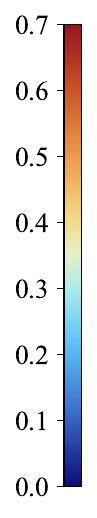}}
        \put(37, 0){\includegraphics[width=0.46\textwidth]{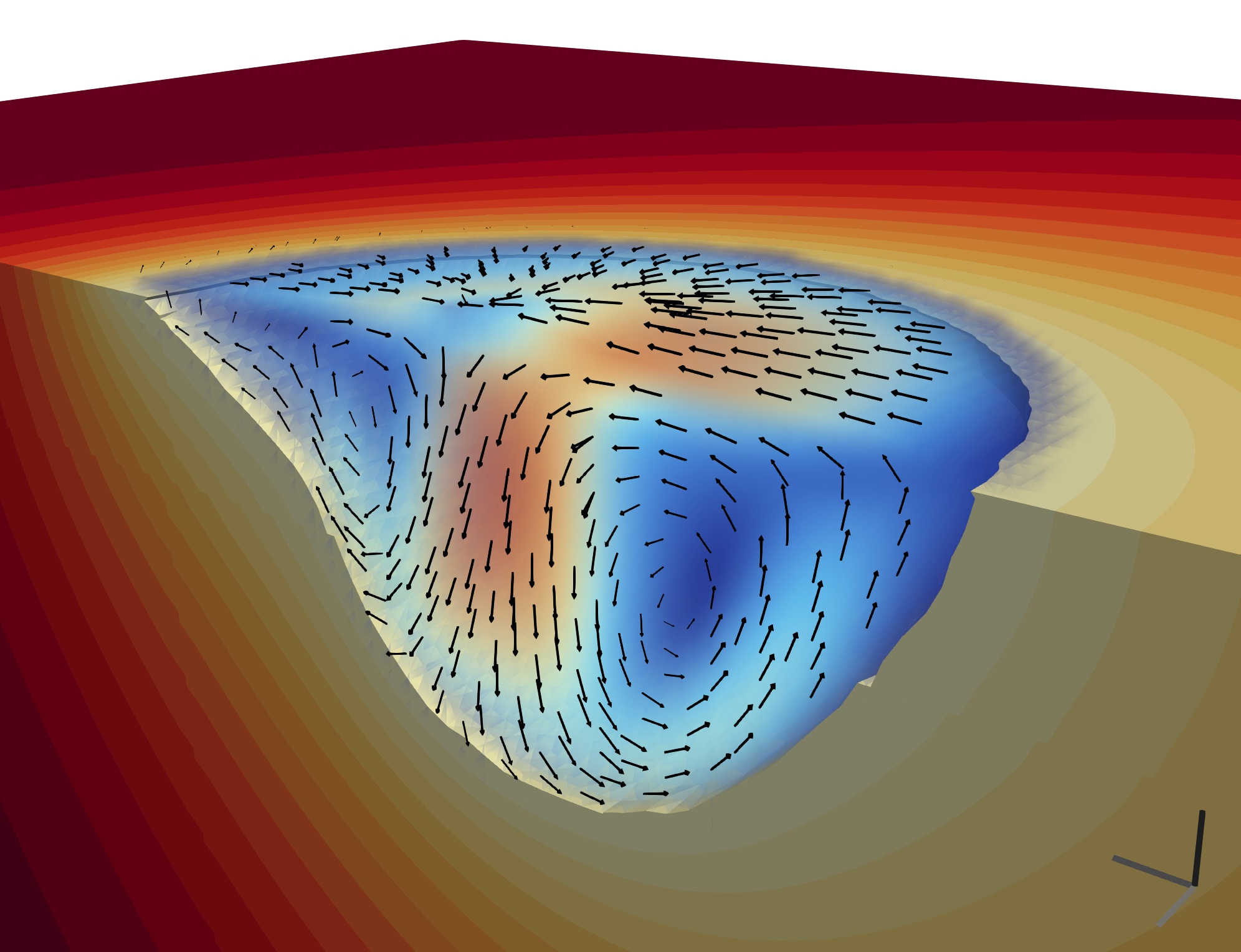}}
        \put(224, 0){\includegraphics[height=0.348\textwidth]{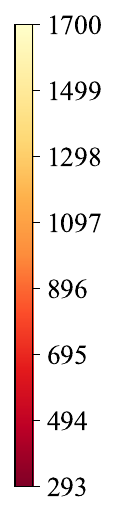}}
        \put(262, 41){\rotatebox{90}{\footnotesize Temperature $\axissi{\K}$}}
        }
    \end{picture}
    \caption{Quasi-stationary melt pool at the laser power of \SI{200}{\W}, showing the temperature field in the solid metal and the velocity field in the molten region. The axis scale bar is \SI{30}{\micro\m}.}
    \label{fig:meltpool_dynamics}
\end{figure}

The moving laser beam produces a melt pool with a large temperature gradient along its surface. The resulting gradient of surface tension drives the thermocapillary convection, which deepens the pool and, simultaneously with the volumetric expansion of the melt, deforms the free surface. After an initial transient, the flow reaches a quasi-stationary state (Fig.~\ref{fig:meltpool_dynamics}), which persists until the laser is turned off. The continuous remelting leaves a distinguishable melted region in the bulk and a permanent surface deformation along the track, whose dimensions are subsequently used for validation.

Specifically, two integral parameters are chosen, following Ref.~\cite{Panov2026DataAsimilation}. The depth of the melted region, most sensitive to the direction and strength of the thermocapillary convection, is measured from the metallographic cross-sections in the experiment and as the time-averaged depth of the lowest point of the isosurface $\phi = 0.5$ over the quasi-stationary interval $t\in[60,70]~\si{\milli\s}$ in the simulations. The surface deformation at the end of the track, where the last melt pool preserves the combined action of the capillary and thermocapillary forces and the volumetric expansion, is extracted from the measured surface topography in the experiment and from the isosurface $\alpha = 0.5$ at $t=\SI{76}{\milli\s}$ after complete solidification in the simulations.

\begin{figure}[!t]
    \centering
    \setlength{\unitlength}{0.0025\textwidth}
    \begin{picture}(210, 150)
    \put(15,10){
        \put(0, 0){\includegraphics[width=0.46\textwidth]{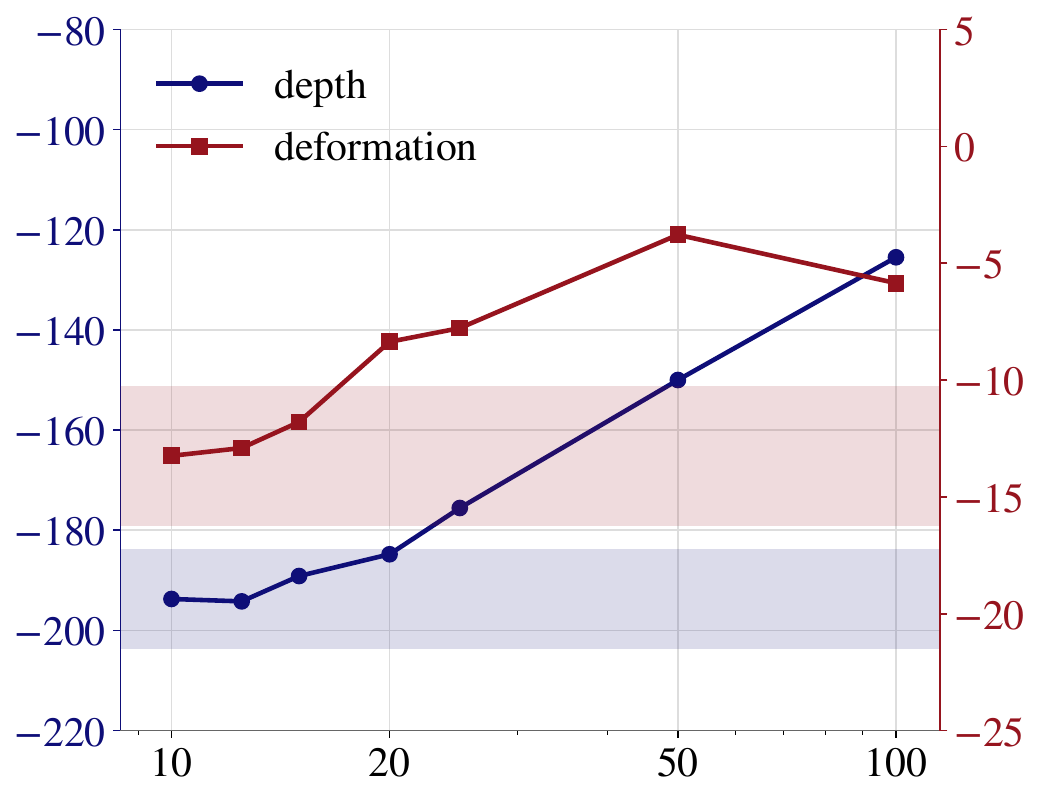}}
        \put(65, -8){\footnotesize{Element size $\axissi{\micro\m}$}}
        \put(-8, 31){\rotatebox{90}{\footnotesize \textcolor[rgb]{0,0,0.5}{Melt pool depth $\axissi{\micro\m}$}}}
        \put(188, 40){\rotatebox{90}{\footnotesize \textcolor[rgb]{0.5,0,0}{Deformation $\axissi{\micro\m}$}}}
        }
    \end{picture}
    \caption[Mesh convergence of the single track of stainless steel 316L]{Melt pool depth (left axis) and surface deformation at the end of the track (right axis) as functions of the element size at the laser power of \SI{200}{\W}. The shaded bands show the standard deviation of the experimental data for the considered parameters.}
    \label{fig:mesh_convergence}
\end{figure}
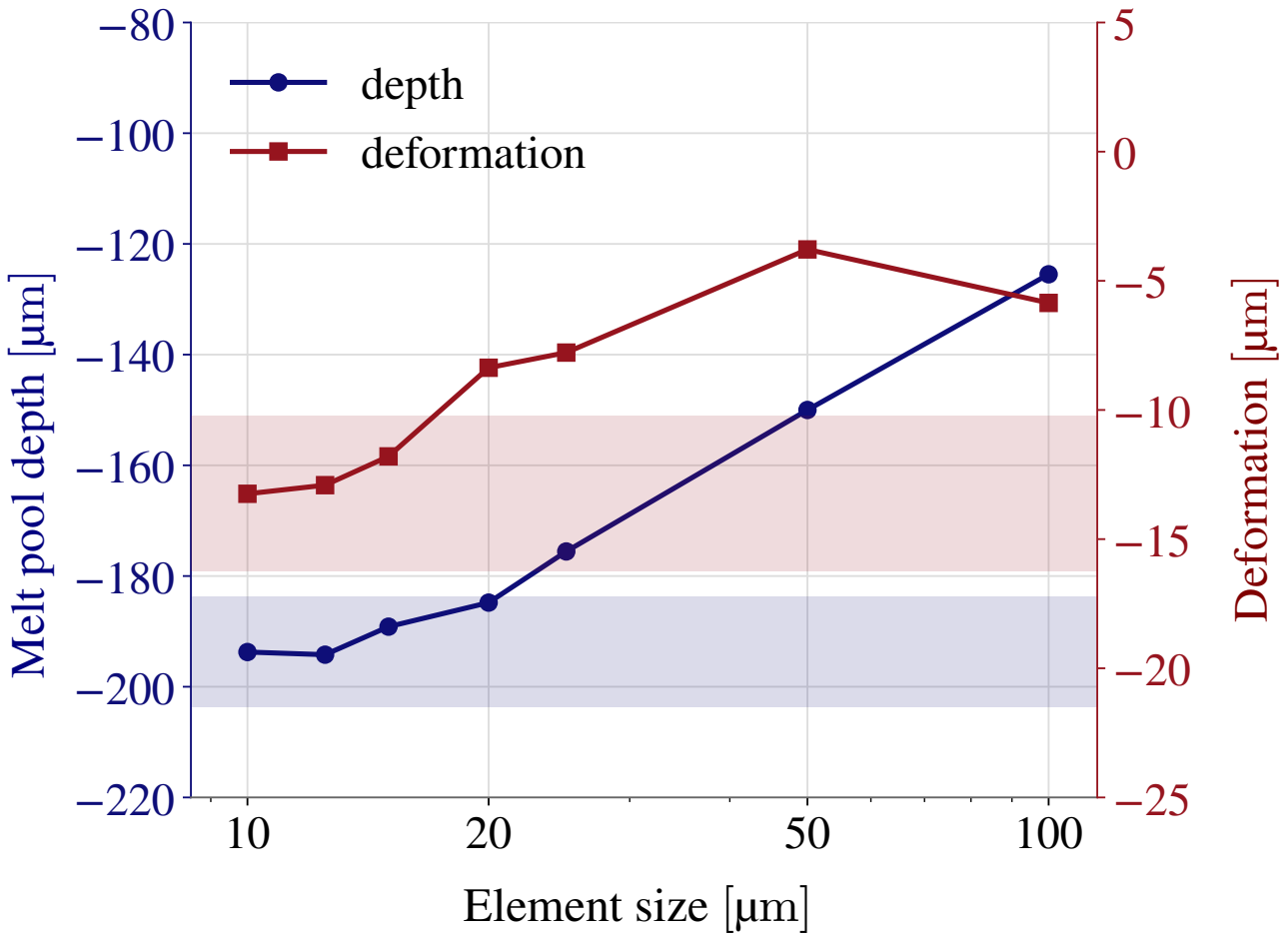

The mesh sensitivity of the validation parameters is assessed for the selected laser power of \SI{200}{\W}. As shown in Fig.~\ref{fig:mesh_convergence}, with mesh refinement, both parameters approach the experimental values and, for the element sizes of \mbox{\SI{15}{\micro\m}} and finer, fall within the standard deviation of the measurements. Consequently, balancing computational cost and accuracy, the element size in the melt pool region is set to \mbox{\SI{12.5}{\micro\m}}. At the selected resolution, the simulation of a single track lasts about \SI{6}{\hour} on 64 AMD EPYC 9355 cores.

\begin{figure}[ht]
    \setlength{\unitlength}{0.0025\textwidth}
    \begin{picture}(400, 135)
    \put(10,25){
        \put(0, 0){\includegraphics[width=0.45\textwidth]{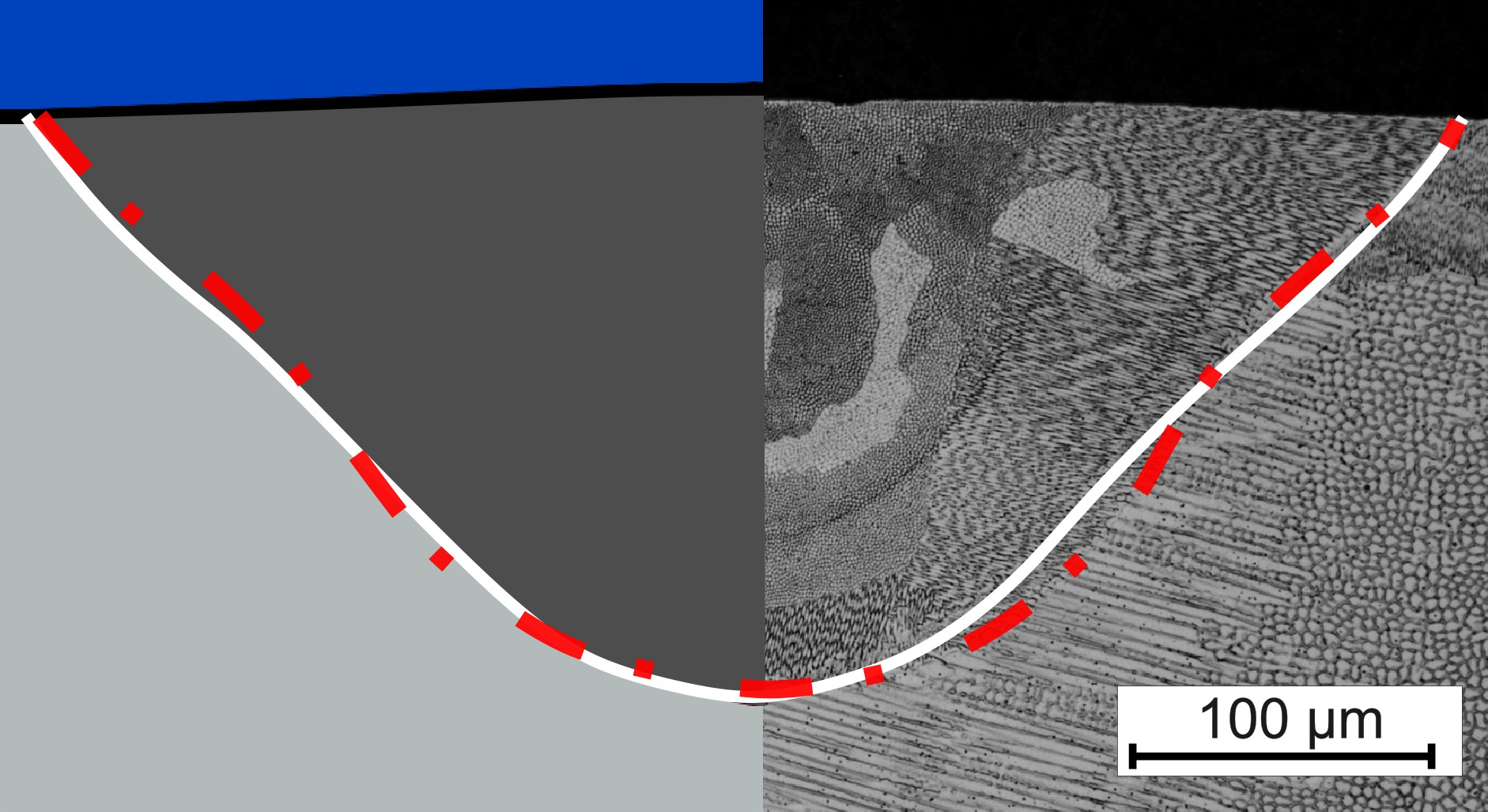}}

        \put(86, -22){(a)}

        \put(185, -10){\includegraphics[width=0.45\textwidth]{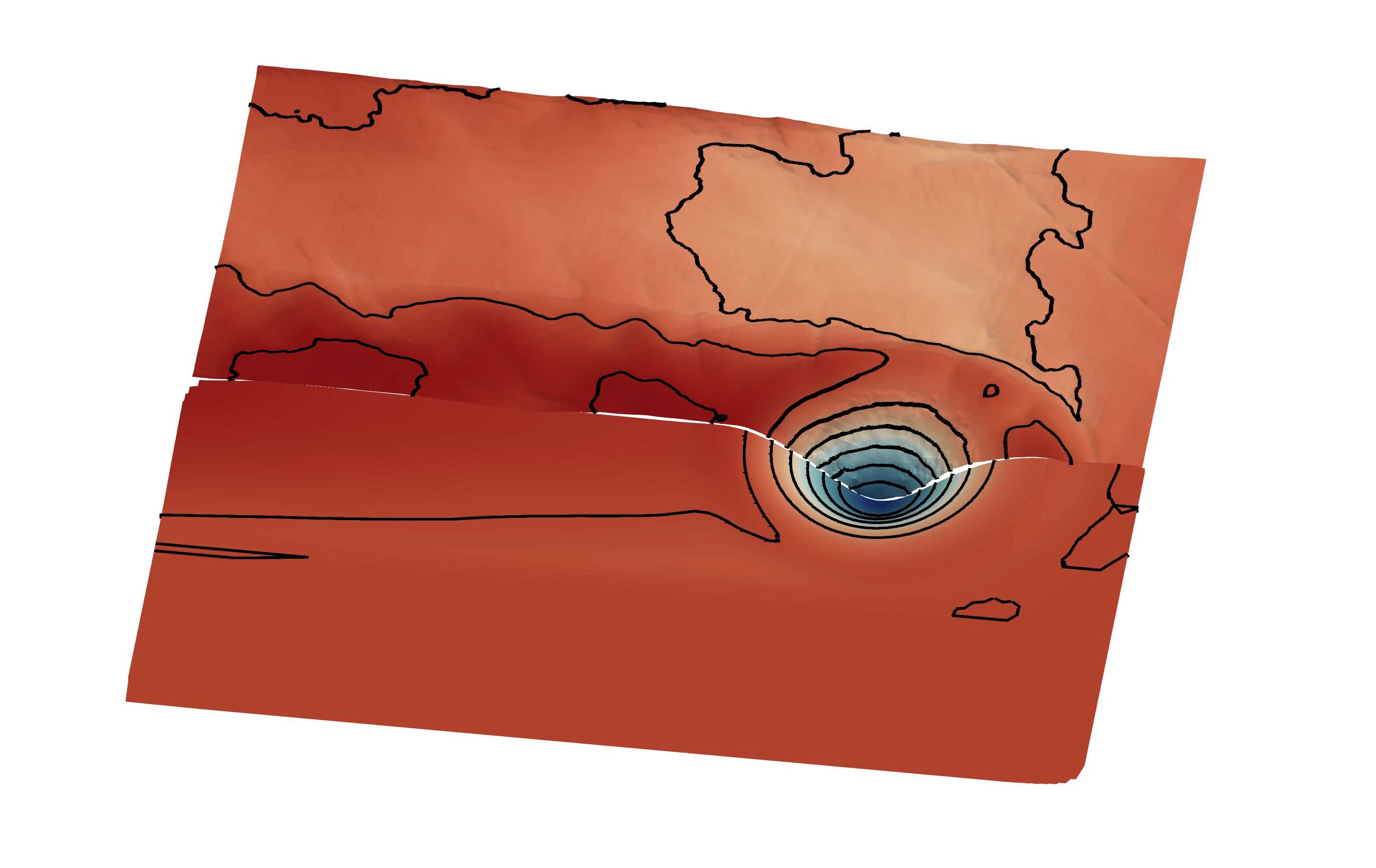}}
        \put(355, -10){\includegraphics[height=0.284\textwidth]{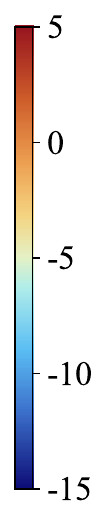}}
        \put(266, -22){(b)}
        \put(380, 25){\rotatebox{90}{\footnotesize Height $\axissi{\micro \m}$}}
        \put(200, 0){\footnotesize Simulation results}
        \put(260, 95){\footnotesize Experimental results}
        }

    \end{picture}
    \caption{Comparison of simulated and experimental data at a laser power of \SI{200}{\W}. (a) Simulated melted region (dark gray) with its boundary (white line) and experimental melted region in the metallographic cross-section with its boundary (dash-dotted red line). (b) Rendered views of the simulated and experimental surface topography at the same physical scale, colored using a false-color height map, with black height contours spaced \SI{3}{\micro\metre} apart.}
    \label{fig:sim-exp-comparison}
\end{figure}
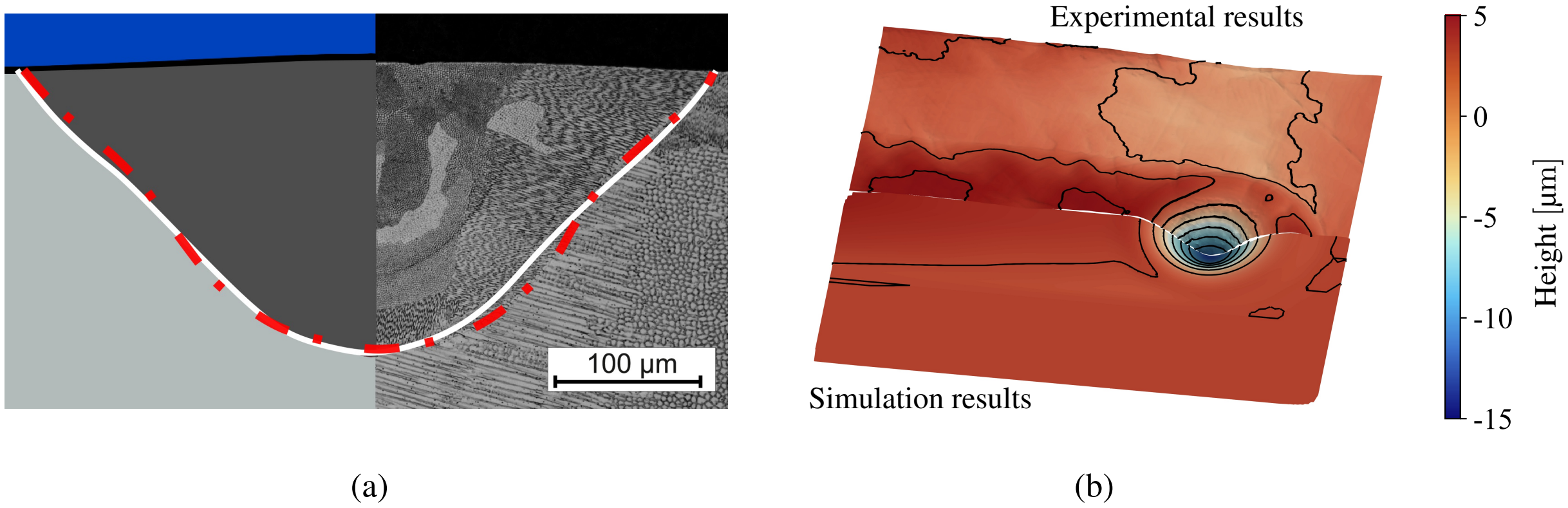

The simulated single track is compared with the experimental data in Fig.~\ref{fig:sim-exp-comparison}. The predicted shape of the melted region closely matches that observed in the metallographic cross-section, while the simulated surface topography at the end of the track reproduces the measured topography in both shape and magnitude. The underlying material redistribution is driven by thermocapillary convection, which deepens the melt pool and causes molten material to accumulate in a cap. After solidification, a surface depression remains below the initial surface. This simultaneous agreement in the bulk and at the surface indicates that the solver captures the interplay between thermocapillary and volumetric effects. Simulation results and validation for samples with varying sulfur contents and deposited power levels are presented in the original study by Panov et al.~\cite{Panov2026DataAsimilation}.

\suppressfloats[t]
\subsection{\texorpdfstring{Single- and multiple-track melting in evaporation-dominated regime}{Single- and multiple-track melting in evaporation-dominated regime}}\label{sbsc:in718}

Following Problems~6 and~7 of the Additive Manufacturing Benchmark Challenge 2025~\cite{AMBench2025}, single- and multiple-track melting of nickel alloy 718 are simulated under laser powder bed fusion conditions. To define the numerical setup, the effective laser beam radius is first calibrated against the measured depth of a single track on the bare plate, following the benchmark procedure. The calibrated value is then used without further adjustment to simulate parallel tracks both on the bare plate and on a powder layer generated with \texttt{generatePowderBed}. In this evaporation-dominated regime, the recoil pressure is evaluated from the reconstructed surface temperature (Sec.~\ref{subseq:temp_reconstruction}), while multiple reflections within the surface depression are resolved by ray tracing (Sec.~\ref{sec:ray-tracing}).

\subsubsection{Problem formulation}
Single- and multiple-track melting of nickel alloy 718 are simulated in a rectangular domain $\Omega = [0,l_x] \cross [0,l_y] \cross [0,l_z]$. In the single-track case, the computational window translates with the laser beam, whereas in the multiple-track cases the fixed computational domain extends farther in the $y$ direction to accommodate the complete scan pattern.  Initially, the domain is filled with metal up to $l_\met = \SI{0.5}{\mm}$ in the $z$ direction, and the remaining space is occupied by gas. In the cases with powder, a single layer of spherical particles of diameter \SI{80}{\micro\m} is placed on the plate using the \texttt{generatePowderBed}. All phases are initially at rest at $T_0 = \SI{293}{\K}$. The thermophysical properties are summarized in Table~\ref{tab:properties_phase_in718} of Appendix~\ref{app:properties}.

Since the domain is large enough to remain unaffected by the process at its boundaries, the temperature $T_0$ is imposed on all boundaries, which are also stress-free and open, with the prescribed pressure $p_0 = \SI{e5}{\Pa}$. These conditions are expressed mathematically as:
\begin{align}
    p &\bigg|_{\partial \Omega} = p_0,\  \partialderivative{\bv}{n} \bigg|_{\partial \Omega} = 0,\, \, \; \  T\bigg|_{\partial \Omega} = T_0,\  \partialderivative{\alpha}{n} \bigg|_{\partial \Omega} = 0.
\end{align}

From the initial time, a Gaussian beam of radius $r_\laser$ and power $P_\laser$ scans the plate with velocity $\bv_\laser$. In the single-track case, the beam remains on until the end of the simulation, $t_\text{stop}=t_\text{end}$. In the multiple-track cases, the beam scans seven parallel tracks in alternating directions. Each pass covers \SI{0.84}{\mm}, followed by a laser-off interval before the next pass. The simulation parameters are summarized in Table~\ref{table:properties_sim_in718}.

A non-uniform computational mesh with three refinement levels is employed. The highest refinement level is applied within a region that fully encompasses the molten metal throughout the simulation, while the two coarser levels are used in the remainder of the mesh. The time-step size is constrained by stability criteria analogous to those given in Eq.~\eqref{eq:time-limits}.

\begin{table}[!htb]
    \centering
    \begin{threeparttable}
    \caption[Simulation parameters for nickel alloy 718]{Simulation parameters for single- and multiple-track melting of nickel alloy 718.}
    \label{table:properties_sim_in718}
    \footnotesize
    \begin{tabular}{llcc}
        \hline
        Parameter & Symbol & Single track & Multiple tracks \\
        \hline
        Laser power (\si{\W})
            & $P_\laser$ & \multicolumn{2}{c}{285} \\
        Scan speed (\si{\mm\per\s})
            & $\abs{\bv_\laser}$ & \multicolumn{2}{c}{960} \\
        Effective beam radius (\si{\micro\m})
            & $r_\laser$ & \multicolumn{2}{c}{41.4} \\
        Domain size (\si{\mm})
            & $l_x\times l_y\times l_z$
            & $2.5\times1.0\times0.7$ & $1.8\times3.0\times0.7$ \\
        Hatch spacing (\si{\micro\m})
            & --- & --- & 110 \\
        Laser switch-off time (\si{\milli\s})
            & $t_\text{stop}$ & 1.50 & 0.875 \\
        End time (\si{\milli\s})
            & $t_\text{end}$ & 1.50 & 1.625 \\
        \hline
    \end{tabular}
    \begin{tablenotes}\footnotesize
        \item[] For multiple tracks, $t_\text{stop}$ and $t_\text{end}$ bracket the \SI{0.75}{\milli\s} turnaround after the first pass.
    \end{tablenotes}
    \end{threeparttable}
\end{table}

\subsubsection{Results}

During the single-track scanning, the moving laser beam heats the surface above the boiling temperature, so that the recoil pressure of the evaporating metal depresses the free surface under the beam. The multiple reflections of the laser rays inside the depression increase the absorbed energy, closing a feedback loop between the surface temperature, the recoil pressure, and the effective absorptivity. After an initial transient, the melt pool reaches a quasi-stationary regime, in which the depression travels with the beam and the displaced melt solidifies behind the depression. The continuous remelting leaves a distinguishable melted region in the bulk and a solidified trace on the surface. The geometrical parameters of the melted region are subsequently used for validation. Specifically, the depth of the melted region is measured as the time-averaged depth of the lowest point of the isosurface $\phi = 0.5$ in the quasi-stationary regime, as in the previous benchmark.

\begin{figure}[!t]
    \centering
    \setlength{\unitlength}{0.0025\linewidth}
    \begin{picture}(400,164)
        \put(10,26){\includegraphics[width=0.445\linewidth]{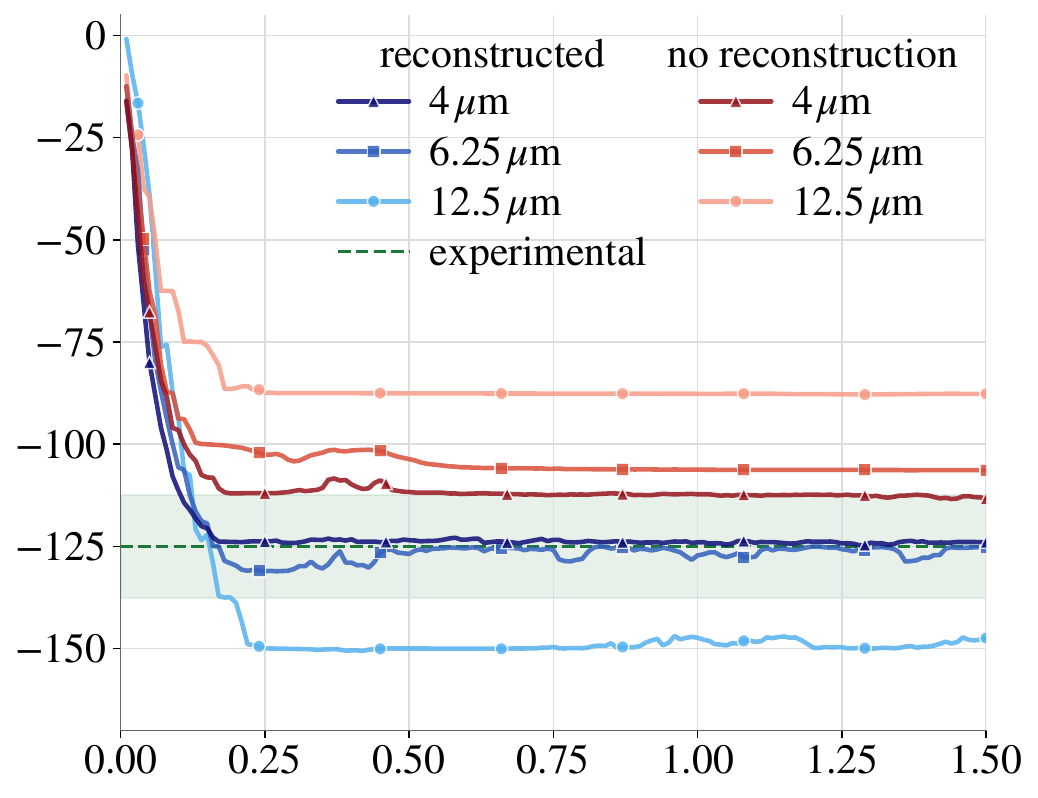}}
        \put(212,26){\includegraphics[width=0.445\linewidth]{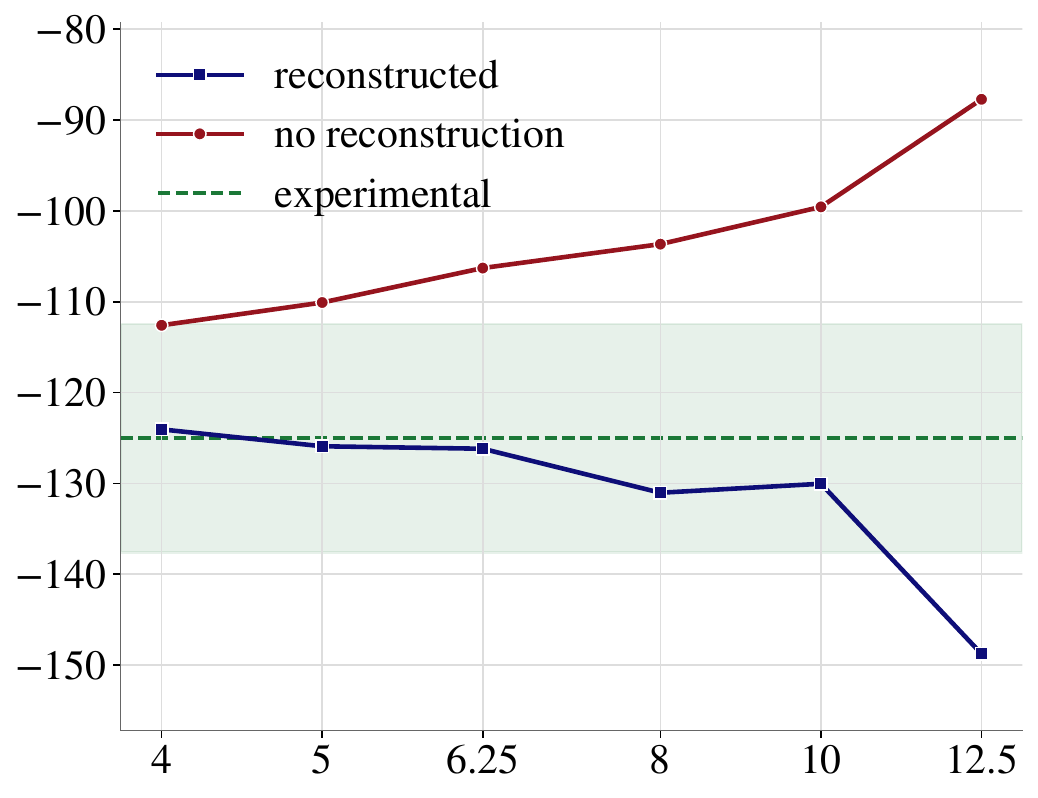}}
        \put(5,98){\makebox(0,0){\rotatebox{90}{\footnotesize Melt pool depth $\axissi{\micro\m}$}}}
        \put(207,98){\makebox(0,0){\rotatebox{90}{\footnotesize Average melt pool depth $\axissi{\micro\m}$}}}
        \put(108,19){\makebox(0,0){\footnotesize Time $t$ $\axissi{\milli\s}$}}
        \put(310,19){\makebox(0,0){\footnotesize Element size $\Delta x$ $\axissi{\micro\m}$}}
        \put(108,6){\makebox(0,0){\footnotesize (a)}}
        \put(310,6){\makebox(0,0){\footnotesize (b)}}
    \end{picture}
    \caption[Mesh convergence of the single-track melt pool depth]{Melt pool depth for a single track on the bare plate, with and without sub-surface temperature reconstruction. (a) Depth as a function of time for meshes with element sizes of 12.5, 6.25 and \SI{4}{\micro\m}. (b) Average melt pool depth over \SIrange{1.00}{1.50}{\milli\s} as a function of element size. The green band marks the expanded uncertainty of the final experimental depth.}
    \label{fig:AMbench_depth_convergence}
\end{figure}
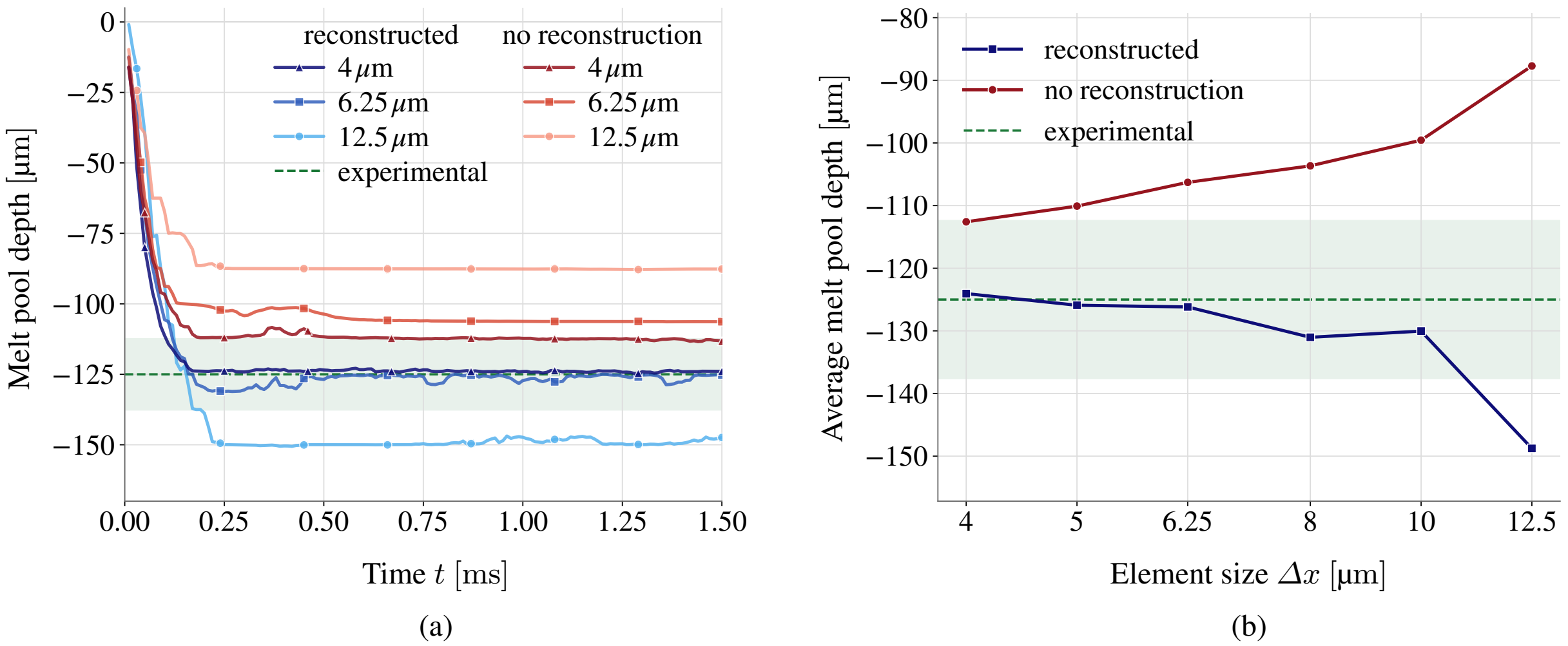

\begin{figure}[!t]
    \centering
    \setlength{\unitlength}{\dimexpr\linewidth/1152\relax}
    \newcommand{\figtext}[4][c]{\put(#2,#3){\makebox(0,0)[#1]{#4}}}
    \begin{picture}(1152,499)(0,-38)
        \put(0,128){\includegraphics[trim=0 128bp 0 0,clip,width=\linewidth]{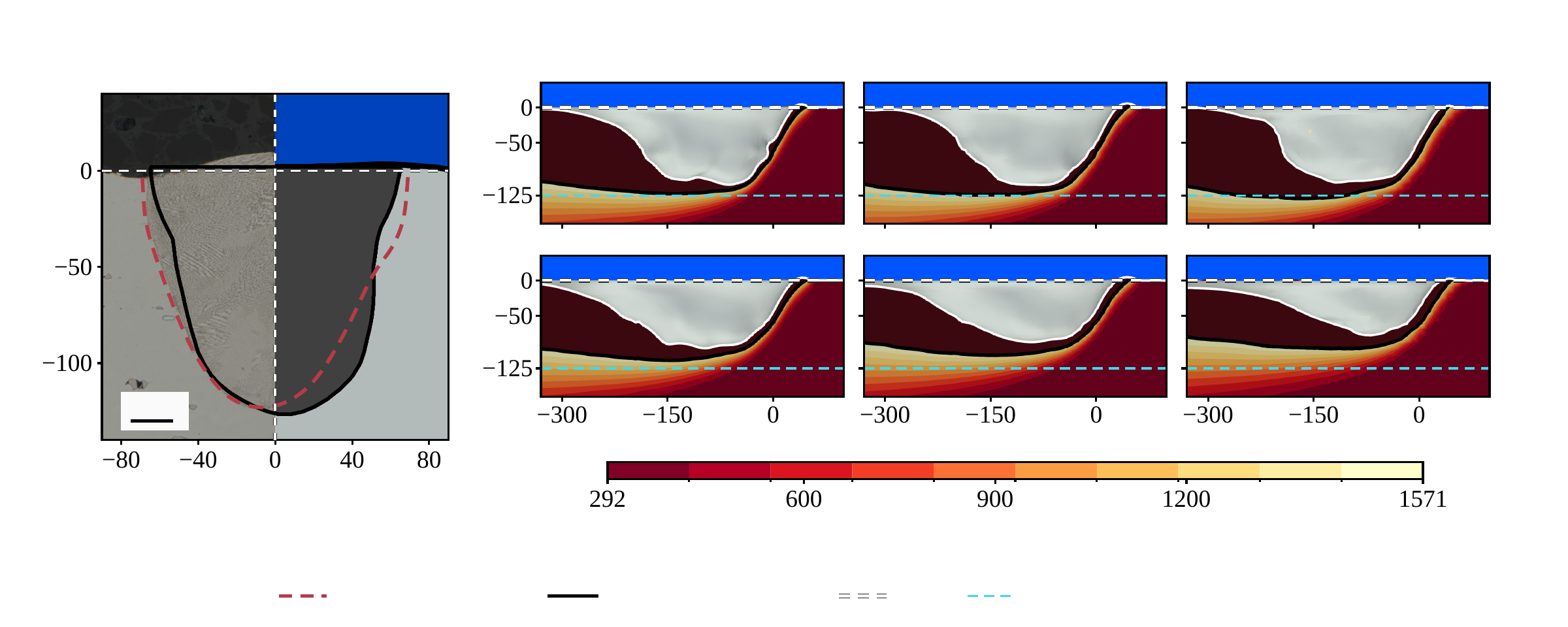}}
        \put(0,32){\includegraphics[viewport=0 32 345 128,clip,width=345\unitlength]{Fig11.pdf}}
        \put(345,12){\includegraphics[viewport=345 32 1152 128,clip,width=807\unitlength]{Fig11.pdf}}
        \footnotesize
        \figtext{112}{166}{\scriptsize \SI{20}{\micro\m}}
        \figtext{202}{99}{Transverse position $y$ $\axissi{\micro\m}$}
        \figtext{18}{265}{\rotatebox{90}{$z$ $\axissi{\micro\m}$}}

        \foreach \xmid/\mesh in {508.6/4,745.9/6.25,983.2/10}{%
            \figtext{\xmid}{415}{$\Delta x=\SI{\mesh}{\micro\m}$}
            \figtext{\xmid}{135}{$x$ $\axissi{\micro\m}$}}
        \foreach \zmid/\method in {348/Reconstruction,221/No reconstruction}{%
            \figtext{345}{\zmid}{\rotatebox{90}{$z$ $\axissi{\micro\m}$}}
            \figtext{1125}{\zmid}{\rotatebox{-90}{\scriptsize \method}}}

        \figtext{746}{53}{Solid temperature $T$ $\axissi{\K}$}
        \figtext{202}{22}{(a)}
        \figtext{746}{22}{(b)}
        \newcommand{\linesample}[1]{\tikz[baseline=-0.55ex]
            \draw[#1] (0,0) -- (2em,0);}
        \figtext{576}{-18}{%
            \linesample{draw={rgb,255:red,181;green,59;blue,72},line width=1pt,dash pattern=on 3.9pt off 2.4pt}\,Experimental boundary\quad
            \linesample{line width=1pt}\,Calculated boundary in (a)\quad
            \linesample{draw=black!86,double=white,double distance=0.8pt,line width=0.2pt,dash pattern=on 3.3pt off 2.4pt}\,$z=0$\quad
            \linesample{draw={rgb,255:red,66;green,217;blue,232},line width=0.6pt,dash pattern=on 3pt off 1.8pt}\,Experimental depth (\SI{125}{\micro\m})}
    \end{picture}
    \caption[Single-track sections of nickel alloy 718]{Single-track melting of nickel alloy 718 on the bare plate. (a) Measured fusion boundary in a transverse section of the solidified track (left) and calculated melt pool outline viewed along the scan direction at \SI{1.50}{\milli\s} on the \SI{6.25}{\micro\m} mesh (right). (b) Longitudinal sections at \SI{1.49}{\milli\s} for three element sizes with and without sub-surface temperature reconstruction.}
    \label{fig:in718_single_section}
\end{figure}

There is considerable uncertainty in the thermophysical parameters (e.g., absorptivity and surface tension), the process parameters (e.g., beam intensity and laser power after the optical components), and the model assumptions (e.g., neglecting absorption of laser radiation by plasma and vapor, neglecting denudation). Adjusting all uncertain parameters simultaneously on the basis of a single depth measurement would be impractical. Thus, only the laser beam radius is chosen for calibration, giving an effective beam radius $r_\laser$ that accounts for the accumulated discrepancy. For the effective beam radius $r_\laser = \SI{41.4}{\micro\m}$, which is 15\% larger than the value specified in the benchmark documentation, the agreement between the calculated and experimental melted regions is demonstrated in Fig.~\ref{fig:in718_single_section}~(a).

To choose an appropriate mesh resolution, the mesh convergence of the depth of the melted region is examined for the single track on the bare plate, with and without the sub-surface temperature reconstruction of Sec.~\ref{subseq:temp_reconstruction}. As shown in Fig.~\ref{fig:AMbench_depth_convergence}, the depth obtained with reconstruction lies within the experimental uncertainty band already at an element size of \SI{10}{\micro\m}. Without reconstruction, the predicted depth continues to increase with refinement down to the finest mesh shown. This difference is also visible in Fig.~\ref{fig:in718_single_section}~(b), where the keyhole profiles and melt pool depths agree closely across the three meshes with reconstruction, while both the keyhole and the melt pool deepen with refinement without reconstruction. Achieving mesh convergence without sub-surface temperature reconstruction is therefore expected to require substantially finer meshes than are computationally practical here. Balancing accuracy and computational cost, element sizes of \SI{6.25}{\micro\m} and \SI{8.33}{\micro\m} are used for the single-track comparison and the multiple-track simulations, respectively.

\begin{figure}[!htbp]
    \centering
    \setlength{\unitlength}{0.0025\linewidth}
    \begin{picture}(400,284)
        \put(18,16){\includegraphics[width=0.91\linewidth]{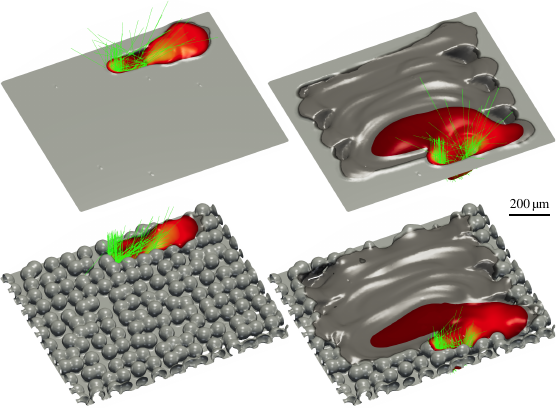}}
        \put(200,138){\makebox(0,0){\footnotesize (a)}}
        \put(200,7){\makebox(0,0){\footnotesize (b)}}
    \end{picture}
    \caption[Multiple-track melting of nickel alloy 718]{Multiple-track melting on the bare plate (a) and with an \SI{80}{\micro\m} powder layer (b). The left and right columns show the first pass at \SI{0.44}{\milli\s} and the seventh pass at \SI{10.19}{\milli\s}, respectively. The melt pool is shown in red and yellow. Green lines show a sample of approximately \SI{0.5}{\percent} of the recorded rays.}
    \label{fig:in718_multitrack_scanning}
\end{figure}

In the remaining benchmark cases, the first seven parallel tracks are simulated on the bare plate and on an \SI{80}{\micro\m} powder layer (Fig.~\ref{fig:in718_multitrack_scanning}). At a hatch spacing of \SI{110}{\micro\m}, each successive pass partially remelts the preceding track. Heat accumulates in the substrate as the scan proceeds, and the resulting temperature field provides the initial condition for the next pass. The tight coupling between substrate temperature, keyhole depth, and the amount of laser radiation absorbed can amplify errors from track to track, making the final remelted geometry more difficult to predict than that of an isolated track.

\begin{figure}[!htbp]
    \centering
    \setlength{\unitlength}{\dimexpr\linewidth/1152\relax}
    \begin{picture}(1152,543)(0,-28)
        \put(0,254){\includegraphics[trim=0 229bp 0 0,clip,width=\linewidth]{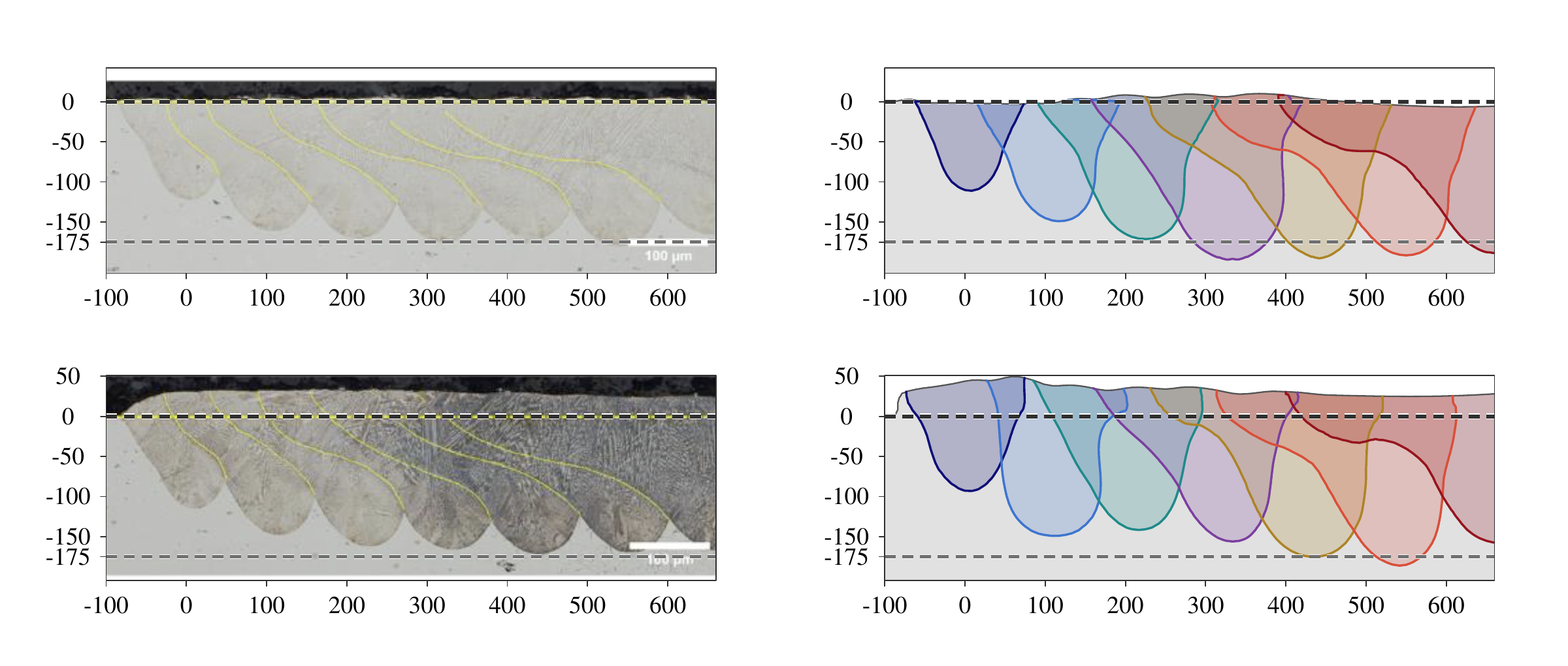}}
        \put(0,0){\includegraphics[viewport=0 0 1152 229,clip,width=\linewidth]{Fig13.pdf}}
        \footnotesize
        \put(302,494){\makebox(0,0){Experiment}}
        \put(874,494){\makebox(0,0){Calculation}}
        \foreach \axisleft/\xmid in {14/302,586/874}{%
            \foreach \zmid/\axisbottom in {389/267,138/16}{%
                \put(\axisleft,\zmid){\makebox(0,0){\rotatebox{90}{$z$ $\axissi{\micro\m}$}}}
                \put(\xmid,\axisbottom){\makebox(0,0){$y$ $\axissi{\micro\m}$}}}}
        \put(576,239){\makebox(0,0){(a)}}
        \put(576,-12){\makebox(0,0){(b)}}
    \end{picture}
    \caption[Multiple-track cross-sections of nickel alloy 718]{Transverse sections of seven tracks on the bare plate (a) and with an \SI{80}{\micro\m} powder layer (b). In the calculated sections at $x=\SI{0.42}{\mm}$, the colors identify the melted regions of passes 1 to 7 from left to right. The dashed lines mark the initial plate surface at $z=0$ and the reference depth at $z=\SI{-175}{\micro\m}$.}
    \label{fig:AMbench_comparison}
\end{figure}

The effects of heat accumulation and remelting of adjacent tracks are illustrated in Figs.~\ref{fig:in718_multitrack_scanning} and~\ref{fig:AMbench_comparison}. On both the bare plate and the powder layer, the melt pool is wider on the seventh pass than on the first. In the bare-plate cross-section, the calculated melted regions overlap laterally, and several of the later tracks extend below $z=\SI{-175}{\micro\m}$, deeper than the first track. With powder, both the calculated and experimental sections show a buildup of material above the initial plate surface. The predicted widening and deepening of the melt pool are consistent with heat accumulation over successive passes. A quantitative comparison of individual contours is limited, since the micrographs show the boundaries preserved after remelting and solidification, from which the melt pool shape at a particular instant cannot be inferred directly. Moreover, portions of the experimental boundaries are difficult to distinguish because the dendritic structures on either side are similar~\cite{AMBench2025}.

The solver wall times give a measure of the computational effort at the selected mesh resolutions. For the mesh with an element size of \SI{6.25}{\micro\m} in the refined zone, the single-track simulation required approximately \SI{6}{\hour} on 32 AMD EPYC 9355 cores to reach \SI{1.50}{\milli\s} of simulated time. The seven-pass simulations used an element size of \SI{8.33}{\micro\m} in the refined zone and required approximately \SI{43}{\hour} on the bare plate and \SI{78}{\hour} with the powder layer, using 64 cores of AMD EPYC 9355 in both cases.

\suppressfloats[t]
\subsection{Transient keyhole dynamics in single-point and single-track melting} \label{sbsc:ti64}
In this benchmark, the predicted evolution of the keyhole is compared with the \textit{in situ} X-ray images obtained by Cunningham~et~al.~\cite{Cunningham2019Xray} during single-point and single-track melting of Ti--6Al--4V. Resolving the rapid deepening of the surface depression relies on the sub-surface temperature reconstruction of Sec.~\ref{subseq:temp_reconstruction} and the ray-tracing algorithm of Sec.~\ref{sec:ray-tracing}. As the keyhole instability is a major source of porosity in laser powder bed fusion, capturing its transient dynamics is essential for predicting process defects.

\subsubsection{Problem formulation}
Single-point and single-track melting of Ti--6Al--4V are simulated in a rectangular domain $\Omega=[0,l_x]\cross[0,l_y]\cross[0,l_z]$. A stationary mesh is used for single-point melting. For single-track melting, the computational window and its mesh move through the fixed domain with the laser velocity $\bv_\laser$. The mesh motion is accounted for through the face-flux correction, and no reference-velocity transformation is applied to the cell-centered fields. Initially, the domain is filled with metal to the height $l_\met$ given in Table~\ref{table:properties_sim_Ti64}, with gas above the plate. Both phases are initially at rest at the uniform temperature $T_0=\SI{293}{\K}$. The thermophysical properties are summarized in Table~\ref{tab:properties_phase_Ti64} of Appendix~\ref{app:properties}.

For single-point melting, the top boundary is open and $\bv=0$ is imposed on the bottom and lateral walls, whereas all boundaries are open for single-track melting. As in Sec.~\ref{sbsc:in718}, the far-field conditions at the open boundaries are written in terms of the ambient pressure $p_0=\SI{e5}{\Pa}$ and temperature $T_0$:
\begin{equation}
    p=p_0,\qquad \partialderivative{\bv}{n}=0,\qquad
    T=T_0,\qquad \partialderivative{\alpha}{n}=0.
\end{equation}

From the initial time, a normally incident Gaussian beam of power $P_\laser$ and effective diameter $d_\laser$ irradiates the plate until $t_\text{stop}$. For single-point melting, the beam remains fixed at the center of the plate. For single-track melting, the beam scans the plate in the positive $x$ direction with velocity $\bv_\laser$. The laser power, scan speed, domain dimensions, irradiation time $t_\text{stop}$, and simulation end time $t_\text{end}$ are given in Table~\ref{table:properties_sim_Ti64}.

The effective $1/e^2$ beam diameter $d_\laser$ is calibrated against the measured depression depth for both stationary and moving beams. Calibration at \SI{104}{\W} for the nominal \SI{95}{\micro\m} spot and at \SI{156}{\W} for the nominal \SI{140}{\micro\m} spot gives $d_\laser=\SI{111.6}{\micro\m}$ and $d_\laser=\SI{168.0}{\micro\m}$, respectively. Each calibrated diameter is retained throughout the corresponding power series. For single-track melting, an effective diameter of $d_\laser=\SI{90.3}{\micro\m}$ is used for the nominal \SI{95}{\micro\m} spot at all three scan speeds.

In both cases, the mesh is non-uniform, with fine, uniformly spaced cells in the rectangular region encompassing the melt pool. The element size in the refined region is \SI{6.25}{\micro\m} for the single-point power series and for seven of the 19 single-track cases, while in the remaining twelve single-track cases the element size is \SI{8.33}{\micro\m}. The mesh resolution for single-point melting is selected on the basis of the convergence study of Fig.~\ref{fig:cunningham_depression_convergence} at \SI{208}{\W} with the nominal \SI{140}{\micro\m} spot. The time-step size is limited by the Courant--Friedrichs--Lewy-type conditions of Eq.~\eqref{eq:time-limits}, with a maximum Courant number of \num{0.1} for the single-point power series and \num{0.2} for the single-track cases.

\begin{table}[!t]
    \centering
    \caption[Simulation parameters for laser melting of Ti--6Al--4V]{Simulation parameters for laser melting of Ti--6Al--4V with a \SI{0.2}{\mm} gas layer.}
    \label{table:properties_sim_Ti64}
    \vspace{3pt}
    \footnotesize
    \setlength{\tabcolsep}{4pt}
    \begin{tabular}{@{}lcc@{}c@{}ccc@{}}
        \hline\noalign{\vskip 3pt}
        & \multicolumn{2}{c}{\textit{Single-point melting}} & \hspace{1.5em}
        & \multicolumn{3}{c}{\textit{Single-track melting}} \\[2pt]
        \cline{2-3}\cline{5-7}\noalign{\vskip 2pt}
        Parameter & Nominal \SI{95}{\micro\m} & Nominal \SI{140}{\micro\m}
            & & \SI{600}{\mm\per\s} & \SI{900}{\mm\per\s} & \SI{1200}{\mm\per\s} \\[2pt]
        \hline\noalign{\smallskip}
        Laser power $P_\laser$ (\si{\W})
            & 104--208 & 156--312 & & 156--364 & 208--520 & 156--468 \\
        Effective beam diameter $d_\laser$ (\si{\micro\m})
            & 111.6 & 168.0 & & \multicolumn{3}{c}{90.3} \\[3pt]
        Domain length $l_x$ (\si{\mm})
            & \multicolumn{2}{c}{0.8} & & 2.5--3.0 & 2.5--3.0 & 2.5--4.0 \\
        Domain width $l_y$ (\si{\mm})
            & \multicolumn{2}{c}{0.4} & & 0.6--0.8 & 0.4 & 0.6--0.8 \\
        Domain height $l_z$ (\si{\mm})
            & \multicolumn{2}{c}{0.8} & & 1.0--1.4 & 1.0--1.4 & 1.0 \\
        Metal height $l_\met$ (\si{\mm})
            & \multicolumn{2}{c}{0.6} & & 0.8--1.2 & 0.8--1.2 & 0.8 \\[3pt]
        Laser switch-off time $t_\text{stop}$ (\si{\milli\s})
            & \multicolumn{2}{c}{0.25--2.00} & & \multicolumn{3}{c}{2.00--2.50} \\
        End time $t_\text{end}$ (\si{\milli\s})
            & \multicolumn{2}{c}{0.30--2.20} & & \multicolumn{3}{c}{2.50} \\
        \noalign{\vskip 2pt}\hline
    \end{tabular}
\end{table}

\subsubsection{Results}

\begin{figure}[!b]
    \centering
    \setlength{\unitlength}{0.0025\textwidth}
    \begin{picture}(210, 149)
    \put(15,10){
        \put(0, 0){\includegraphics[trim=0 0 0 138bp,clip,width=0.46\textwidth]{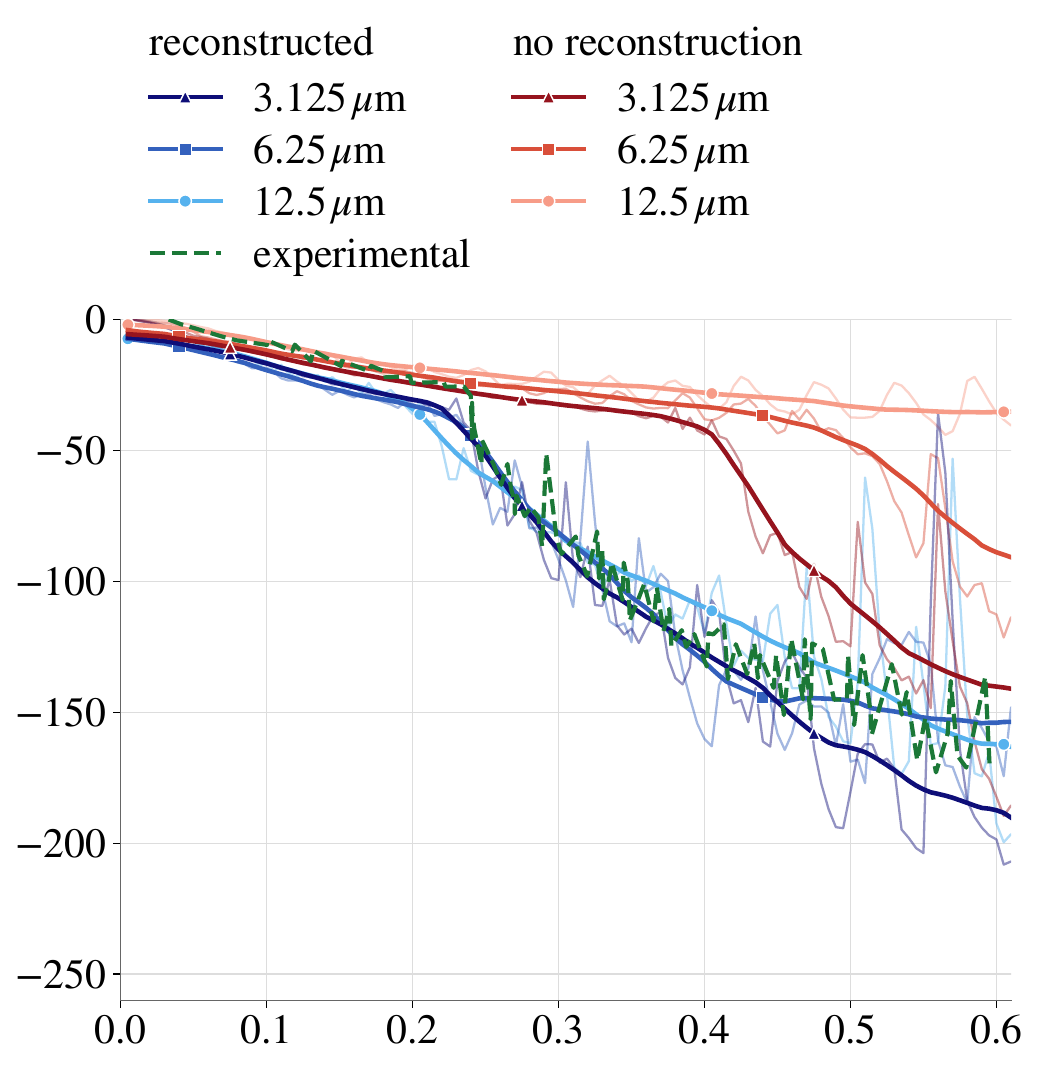}}
        \put(24, 14){\includegraphics[viewport=66bp 376bp 390bp 507bp,clip,width=0.254\textwidth]{Fig14.pdf}}
        \put(100, -5){\makebox(0,0){\footnotesize Time $\axissi{\milli\s}$}}
        \put(-5, 72){\makebox(0,0){\rotatebox{90}{\footnotesize Depression depth $\axissi{\micro\m}$}}}
        }
    \end{picture}
    \caption{Mesh convergence of the centerline depression depth during single-point melting at \SI{208}{\W} with a nominal beam diameter of \SI{140}{\micro\m}. Results are shown with and without sub-surface temperature reconstruction. Thick lines show the smoothed depth and thin lines show the raw signal. The dashed line is the experimental depression depth from the \textit{in-situ} X-ray imaging of Cunningham~et~al.~\cite{Cunningham2019Xray}.}
    \label{fig:cunningham_depression_convergence}
\end{figure}

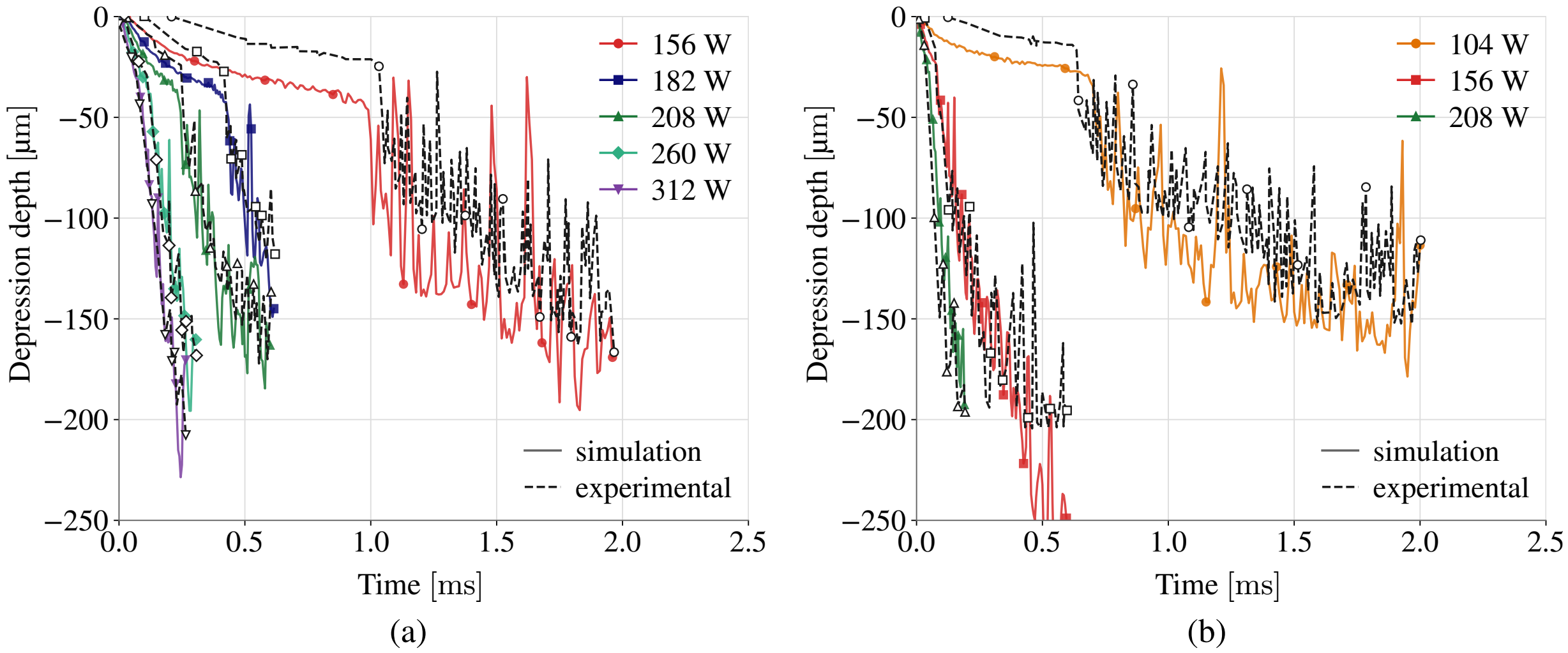
\begin{figure}[t]
    \setlength{\unitlength}{0.0025\textwidth}
    \begin{picture}(400, 170)
    \put(10,20){
        \put(0, 0){\includegraphics[width=0.46\textwidth]{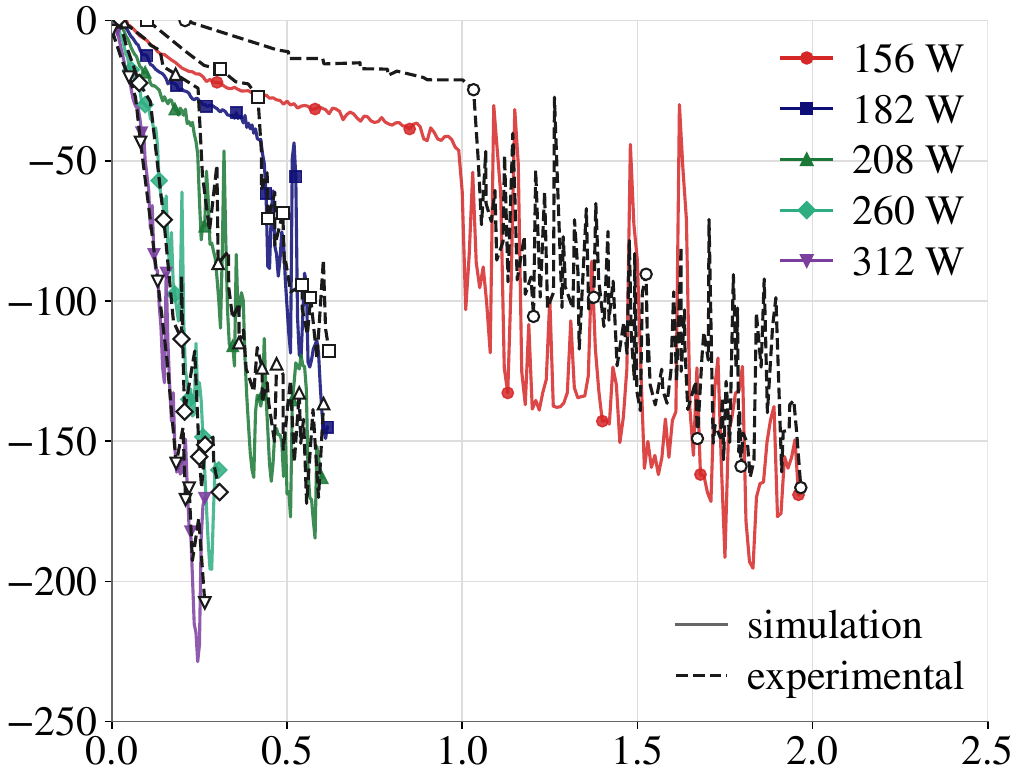}}
        \put(88, -20){(a)}
        \put(80, -8){\footnotesize{Time $\axissi{\milli\s}$}}
        \put(-8, 45){\rotatebox{90}{\footnotesize Depression depth $\axissi{\micro\m}$}}
        \put(200, 0){\includegraphics[width=0.46\textwidth]{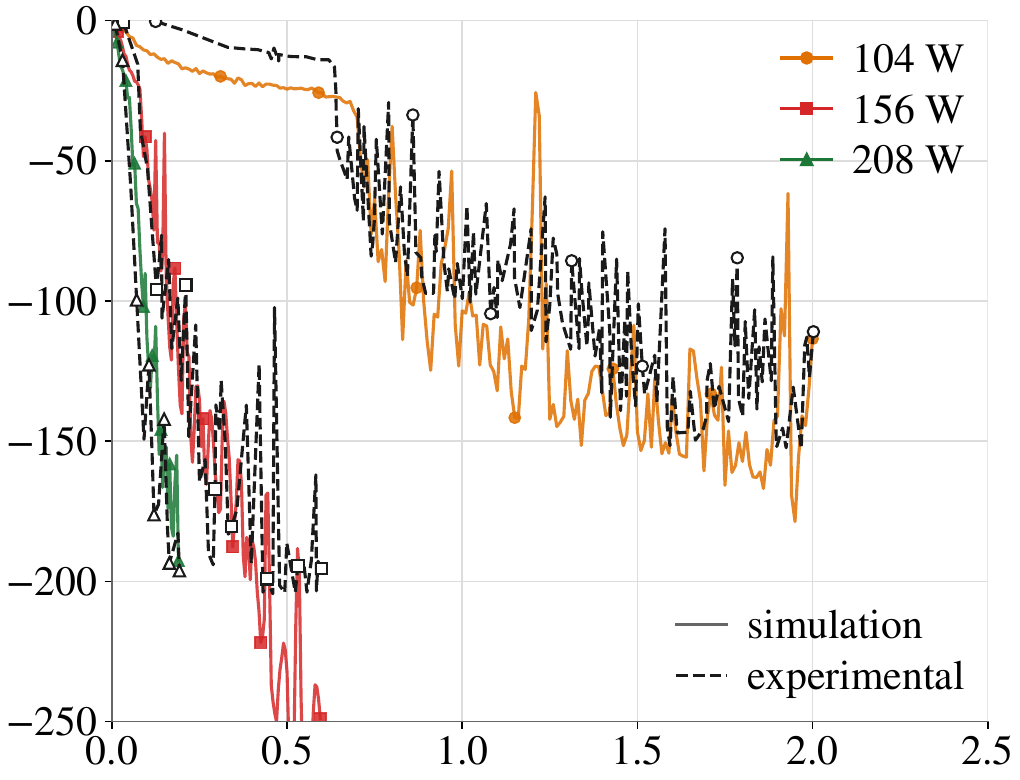}}
        \put(288, -20){(b)}
        \put(280, -8){\footnotesize{Time $\axissi{\milli\s}$}}
        \put(192, 45){\rotatebox{90}{\footnotesize Depression depth $\axissi{\micro\m}$}}
        }
    \end{picture}
    \caption[Single-point melting of Ti--6Al--4V]{Evolution of the surface depression during single-point melting of Ti--6Al--4V. Centerline depths for nominal beam diameters of (a) \SI{140}{\micro\m} at \SIlist{156;182;208;260;312}{\W} and (b) \SI{95}{\micro\m} at \SIlist{104;156;208}{\W} are compared with the X-ray measurements of Cunningham~et~al.~\cite{Cunningham2019Xray}. Solid lines show simulations on the \SI{6.25}{\micro\m} mesh up to the last measurement at each power. Black dashed lines with open markers show the measurements.}
    \label{fig:cunningham_depression_powers}
\end{figure}

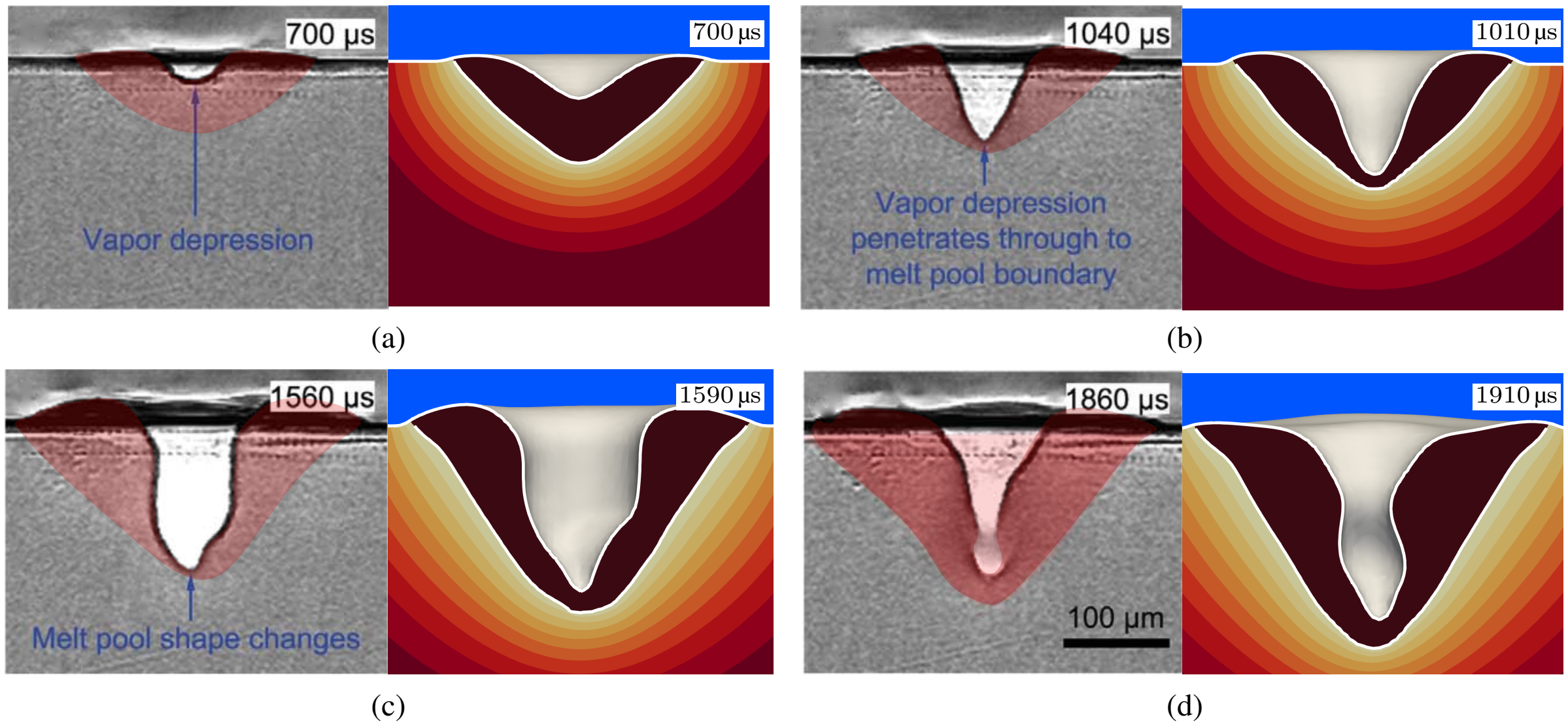
\begin{figure}[!b]
    \centering
    \setlength{\unitlength}{0.0025\linewidth}
    \setlength{\fboxsep}{0.8pt}
    \newcommand{\simtime}[3]{\put(#1,#2){\makebox(0,0)[r]{\colorbox{white}{\scriptsize\SI{#3}{\micro\s}}}}}
    \begin{picture}(400,182)
        \put(8,14){\includegraphics[width=0.96\linewidth]{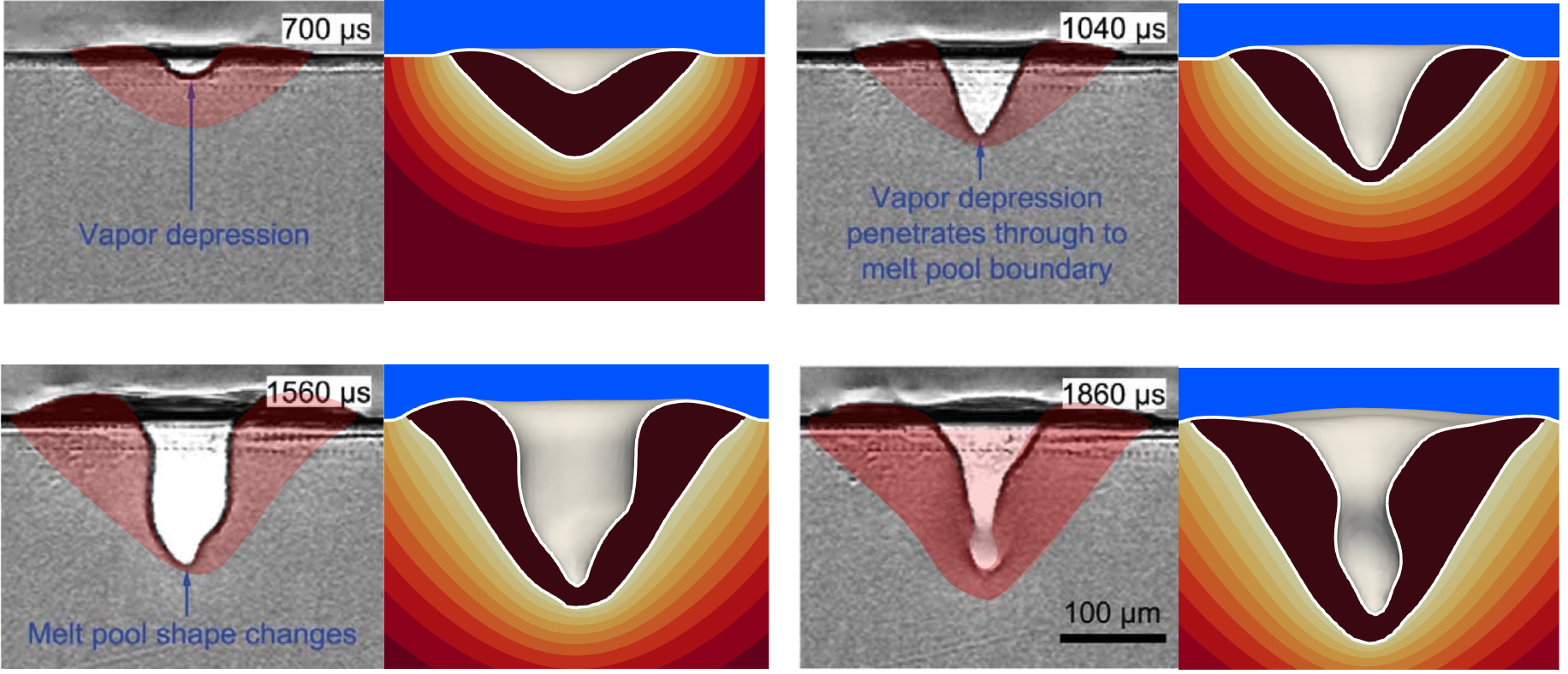}}
        \simtime{194}{172}{700}
        \simtime{389}{172}{1010}
        \simtime{194}{83}{1590}
        \simtime{389}{83}{1910}
        \put(102,97){\makebox(0,0){\footnotesize (a)}}
        \put(297,97){\makebox(0,0){\footnotesize (b)}}
        \put(102,7){\makebox(0,0){\footnotesize (c)}}
        \put(297,7){\makebox(0,0){\footnotesize (d)}}
    \end{picture}
    \caption[Single-point melting of Ti--6Al--4V at 156 W]{Evolution of the surface depression during single-point melting of Ti--6Al--4V at \SI{156}{\W} with a nominal beam diameter of \SI{140}{\micro\m}. Panels (a)--(d) show successive X-ray images (left) paired with simulated sections through the beam axis (right). Times are given separately for each image. X-ray images adapted from Cunningham~et~al.~\cite{Cunningham2019Xray}.}
    \label{fig:ti64_stationary_profiles}
\end{figure}

\begin{figure}[!htbp]
    \centering
    \setlength{\unitlength}{0.0025\linewidth}
    \begin{picture}(400,408)
        \put(20,15){\includegraphics[viewport=21bp 27bp 601bp 642bp,clip,width=0.92\linewidth]{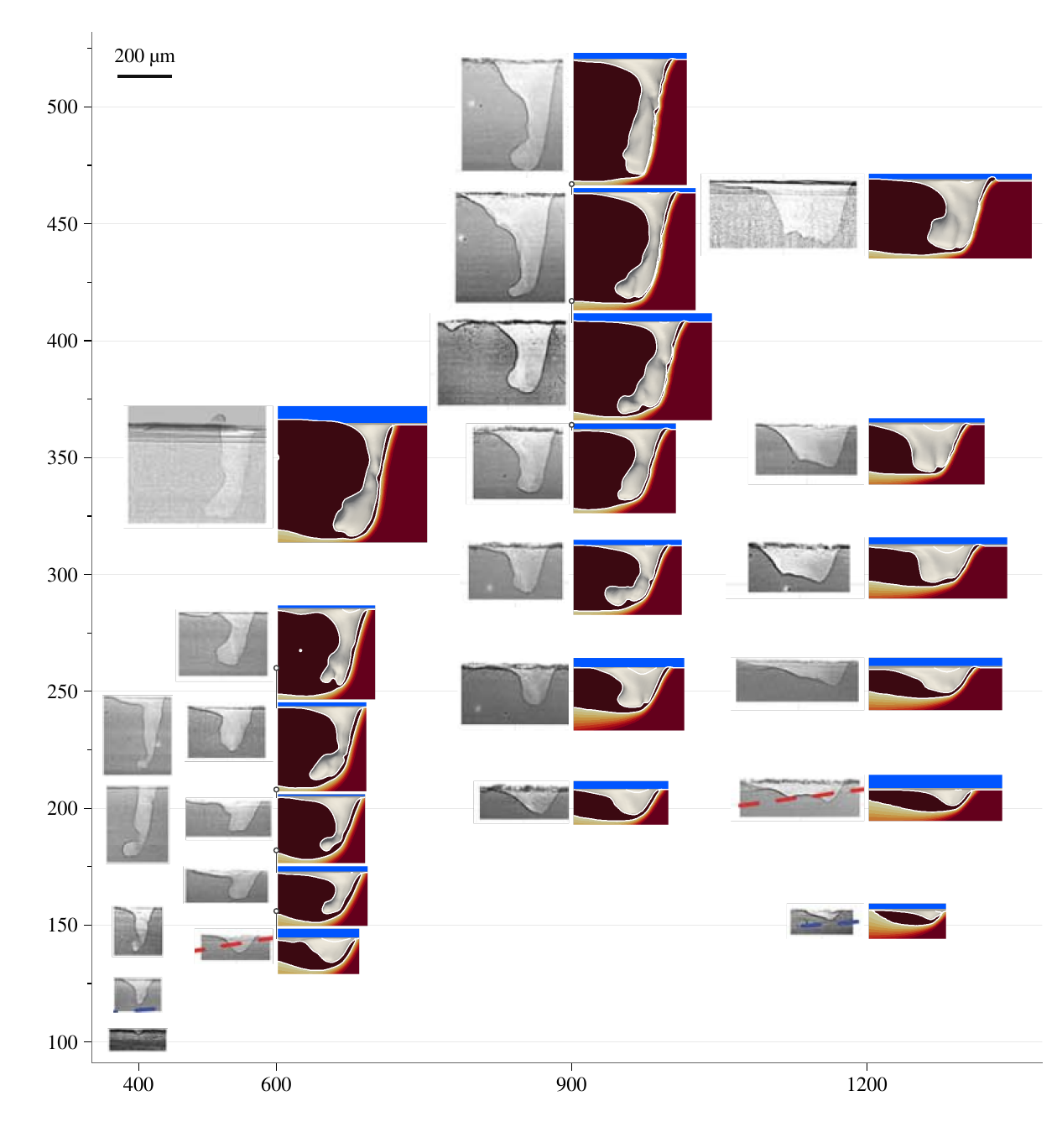}}
        \put(212,7){\makebox(0,0){\footnotesize Scan speed $\axissi{\mm\per\s}$}}
        \put(11,214){\makebox(0,0){\rotatebox{90}{\footnotesize Laser power $\axissi{\W}$}}}
    \end{picture}
    \caption[Keyhole profiles during single-track melting of Ti--6Al--4V]{Keyhole profiles during single-track melting of Ti--6Al--4V with a nominal \SI{95}{\micro\m} beam diameter. Each pair shows an X-ray image (left) and the corresponding simulation (right), aligned at the initial plate surface and shown at the same scale. The simulation snapshots are taken between \SI{1.175}{\milli\s} and \SI{1.625}{\milli\s}. The \SI{400}{\mm\per\s} column contains experimental images only. Short lines indicate the nominal power of pairs displaced vertically for clarity. X-ray images adapted from Cunningham~et~al.~\cite{Cunningham2019Xray}.}
    \label{fig:ti64_single_track_profiles}
\end{figure}

\begin{figure}[!t]
    \centering
    \setlength{\unitlength}{0.0025\linewidth}
    \begin{picture}(210,199)
        \put(15,15){\includegraphics[viewport=14bp 25bp 345bp 340bp,clip,width=0.46\linewidth]{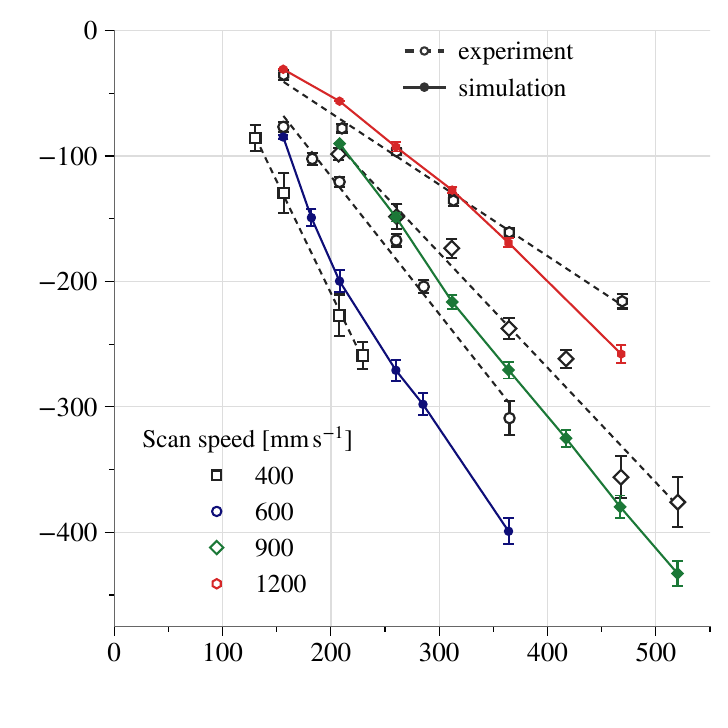}}
        \put(115,7){\makebox(0,0){\footnotesize Laser power $\axissi{\W}$}}
        \put(7,110){\makebox(0,0){\rotatebox{90}{\footnotesize Mean depression depth $\axissi{\micro\m}$}}}
    \end{picture}
    \caption{Mean depression depth as a function of laser power for single-track melting of Ti--6Al--4V at a nominal beam diameter of \SI{95}{\micro\m}. Open symbols show X-ray measurements from Cunningham~et~al.~\cite{Cunningham2019Xray}, with dashed lines fitted to each scan speed. Filled symbols show simulated depths averaged from \SI{1}{\milli\s} to \SI{2}{\milli\s}. Error bars indicate one standard deviation.}
    \label{fig:ti64_single_track_depth_power}
\end{figure}

Under stationary laser irradiation, Cunningham~et~al.~\cite{Cunningham2019Xray} observed five stages in the evolution of the melt pool and the surface depression.
(i)~A melt pool forms beneath a nearly flat surface.
(ii)~As the surface temperature approaches the boiling point, vapor recoil produces a shallow depression that deepens at an approximately constant rate.
(iii)~Fluctuations in the shape of the depression mark the onset of instability.
(iv)~The depression deepens rapidly into a conical keyhole.
(v)~The melt pool develops a narrow central extension beneath its broad, rounded upper region.
The transition from a shallow depression to a deep keyhole is visible in both the radiographs and the simulated profiles at \SI{156}{\W} (Fig.~\ref{fig:ti64_stationary_profiles}).
During single-track scanning, vapor recoil likewise sustains a surface depression that travels with the beam. At fixed laser power and spot size, a lower scan speed increases the irradiation time at each point along the track, producing a deeper depression with a steeper front wall.

To select an appropriate mesh resolution, the dependence of the predicted depression depth on mesh refinement is examined for single-point melting at \SI{208}{\W} with a nominal beam diameter of \SI{140}{\micro\m} (Fig.~\ref{fig:cunningham_depression_convergence}). The element sizes in the refined region are \SIlist{12.5;6.25;3.125}{\micro\m}, and the depth is measured along the beam axis relative to the initial surface. With sub-surface temperature reconstruction, a similar evolution of the depression is predicted on all three meshes throughout stages~(i)--(v). In particular, the transition from stage~(iii) to stage~(iv) occurs at nearly the same time on all three meshes, although its timing is highly sensitive to the input parameters. At $t=\SI{0.6}{\milli\s}$, the smoothed depths on the three meshes differ by about \SI{33}{\micro\m}. These mesh-to-mesh differences are comparable in magnitude to the stochastic oscillations of the unstable keyhole, making it difficult to distinguish the effect of mesh resolution from stochastic variability. Without reconstruction, rapid deepening begins later on the two finer meshes, with a different onset time and drilling rate on each, whereas on the coarsest mesh the depression remains shallow throughout the observation interval. Without sub-surface temperature reconstruction, mesh convergence is therefore expected only at element sizes well below those that are computationally practical for this case. Thus, an element size of \SI{6.25}{\micro\m} is chosen for the refined zone in subsequent single-point simulations with sub-surface temperature reconstruction.

At the selected mesh resolution, the predicted evolution of the depression depth for nominal beam diameters of \SI{95}{\micro\m} and \SI{140}{\micro\m} is compared with the X-ray measurements of Cunningham~et~al.~\cite{Cunningham2019Xray} in Fig.~\ref{fig:cunningham_depression_powers}. The numerical results reproduce the main experimental trends, although the depression depth is significantly overpredicted during stages~(i) and~(ii). This discrepancy may be attributed to the use of the Anisimov model for intense evaporation. Good agreement between the predicted and measured depression depths is obtained for stages~(iii) and~(iv) across the investigated parameter range, except at \SI{156}{\W} with the \SI{95}{\micro\m} spot, where the measured depth reaches a plateau of about \SI{200}{\micro\m} while the predicted depth continues to increase. In general, such a plateau is not expected during keyhole formation and is likely associated with experimental difficulties. In Fig.~\ref{fig:ti64_stationary_profiles}, the simulated profiles are compared with the X-ray images. The principal features of stages~(ii)--(iv) identified experimentally by Cunningham~et~al. are reproduced in the simulations.

Cunningham~et~al.~\cite{Cunningham2019Xray} investigated keyhole dynamics over a broad range of laser powers and scan speeds. Here, the solver is assessed by predicting the keyhole dynamics throughout the same process window. Following the calibration procedure used for the previous cases, the effective beam diameter is calibrated against the measured depression depth at a single power--scan-speed combination, namely $P_\laser=\SI{260}{\W}$ and $\abs{\bv_\laser}=\SI{900}{\mm\per\s}$, giving $d_\laser=\SI{90.3}{\micro\m}$. This calibrated value is subsequently kept fixed for all other power--scan-speed combinations, with element sizes of \SI{6.25}{\micro\m} or \SI{8.33}{\micro\m} in the refined region, as specified in the problem formulation.

Both the X-ray images and the simulated profiles show a transition from a shallow depression to a deep, J-shaped keyhole as the laser power increases at fixed scan speed (Fig.~\ref{fig:ti64_single_track_profiles}). The simulations capture the principal stages of this transition, from shallow, stable depressions through the onset of instability to deep keyhole formation. The calculated mean depression depth exceeds the measured value in 13 of the 18 cases outside the calibration point (Fig.~\ref{fig:ti64_single_track_depth_power}). The use of a single power and scan speed to calibrate the effective beam diameter may contribute to the discrepancy. A more sophisticated calibration based on measurements at several powers and scan speeds could improve quantitative agreement. The single-point and single-track results demonstrate the ability of the solver to capture the principal features of transient keyhole dynamics across the investigated process window.

The solver wall times give a measure of the computational effort at the selected mesh resolutions. For the mesh with an element size of \SI{6.25}{\micro\m} in the refined zone, the eight single-point simulations required approximately \SIrange{2}{18}{\hour} on 32 cores, with simulated end times of \SIrange{0.30}{2.20}{\milli\s}, corresponding to \numrange{62}{581}~core-hours per run. The 19 single-track simulations used element sizes of \SI{6.25}{\micro\m} or \SI{8.33}{\micro\m} in the refined zone and required approximately \SIrange{4}{46.5}{\hour} on 32 or 64 cores to reach \SI{2.50}{\milli\s} of simulated time.

\section{Conclusions}\label{sec:conclusions}

The open-source solver \texttt{meltPoolFoam} has been presented for simulations of material redistribution during laser melting. Its applicability to laser polishing, additive manufacturing, and welding has been demonstrated for thermocapillary-dominated and evaporation-dominated regimes. The effects of thermal expansion and shrinkage are taken into account, which is crucial for accurate prediction of surface topography in laser surface processing. For evaporation-dominated processes, multiple reflections and angle-dependent absorption are described by a newly developed ray-tracing algorithm coupled to the geometric VoF reconstruction of the gas--metal interface. Recoil pressure and evaporative cooling are evaluated using a newly developed sub-surface temperature reconstruction, which reduces mesh sensitivity and the mesh resolution required for accurate predictions.

The newly developed ray-tracing and sub-surface temperature reconstruction algorithms were verified separately. The ray-tracing error for an irradiated sphere was reduced by increasing the number of rays until interface-discretization error became dominant, while approximately first-order convergence was demonstrated under mesh refinement. The reconstruction was verified for one-dimensional laser heating against analytical and fine-mesh reference solutions. Approximately second-order convergence of the surface temperature and integrated recoil pressure was obtained with reconstruction, allowing mesh-converged predictions to be obtained on computationally affordable meshes, whereas the driving force exhibited only first-order convergence without reconstruction, regardless of the formal order of the discretization scheme, making mesh-converged predictions computationally prohibitive.

Validation of the solver was performed for various materials and processing conditions. In conduction-mode melting of stainless steel 316L, both the melted region and the final surface topography were predicted within the experimental uncertainty. The widening and partial remelting of successive nickel alloy 718 tracks were reproduced on the bare plate and with a powder layer using the beam radius calibrated for a single track. The principal stages of transient keyhole formation and the transition from shallow depressions to deep, J-shaped keyholes in Ti--6Al--4V were reproduced for stationary and moving beams.

\section*{Acknowledgements}

The authors acknowledge the Computational Engineering Laboratory at Skolkovo Institute of Science and Technology and Shared Research Facilities ``High Performance Computing and Big Data'' of FRC CSC RAS (Moscow) for providing the computational resources that contributed to the research results reported in this paper.

\appendix
\section{Thermophysical parameters for the simulations}\label{app:properties}
Temperatures in the property laws are in kelvin. Liquid viscosities are given in the form $\mu_0\exp(B/T)$ for $T\ge T_\melt$. For 316L, the liquid density at the melting temperature is used to evaluate the prefactor $\mu_0$. Optical properties are given at the laser wavelength of \SI{1}{\micro\m}.

\begin{table}[!t]
    \centering
    \begin{threeparttable}
    \caption[Thermophysical properties of stainless steel 316L.]{Thermophysical properties of stainless steel 316L.}
    \label{tab:properties_phase_ss316}
    \footnotesize
    \begin{tabular*}{\linewidth}{@{}p{.30\linewidth}@{}p{.125\linewidth}@{}p{.335\linewidth}@{}p{.145\linewidth}@{}l@{}}
        \hline
        Property & Symbol & Value & Unit & Reference \\ \hline
        Molar mass & $M_\liq$ & $56$ & \si{\gram\per\mol} & -- \\
        Density & $\rho_\liq$ & $6979-0.77\,(T-T_\melt)$ & \si{\kg\per\cubic\m} & \cite{mills2002recommended} \\
        & $\rho_\sol$ & $7256$ & \si{\kg\per\cubic\m} & \cite{mills2002recommended} \\
        Dynamic viscosity & $\mu_\liq$ & $\num{2.36e-4}\exp(5490/T)$ & \si{\Pa\s} & \cite{kim1975thermophysical} \\
        Thermal conductivity & $k_\liq$ & $5.54+0.0131\,T$ & \si{\W\per\m\per\K} & \cite{mills2002recommended} \\
        & $k_\sol$ & $10.9+0.014\,T$ & \si{\W\per\m\per\K} & \cite{mills2002recommended} \\
        Specific heat capacity & $c_{p\liq}$ & $770$ & \si{\J\per\kg\per\K} & \cite{kim1975thermophysical} \\
        & $c_{p\sol}$ & $459+0.133\,T$ & \si{\J\per\kg\per\K} & \cite{kim1975thermophysical} \\
        Enthalpy of fusion & $\fusion{h}$ & $290$ & \si{\kJ\per\kg} & \cite{pichler2020thermophysical} \\
        Enthalpy of evaporation & $\evapor{h}$ & $7410$ & \si{\kJ\per\kg} & \cite{kim1975thermophysical} \\
        Melting temperature & $T_\melt$ & $1700$ & \si{\K} & \cite{kim1975thermophysical} \\
        Surface tension at melting & $\gamma(T_\melt)$ & $0.67$ & \si{\N\per\m} & \cite{Panov2026DataAsimilation} \\
        Temperature coefficient & $\dv*{\gamma}{T}$ & $\num{0.625e-4}$ & \si{\N\per\m\per\K} & \cite{Panov2026DataAsimilation} \\
        Absorptivity & $\Abso$ & $0.32$ & --- & \cite{Adachi2012handbook} \\
        \multirow{2}{=}{\raggedright Brinkman penalization parameters} & $K$ & $\num{5e8}$ & \si{\kg\per\cubic\m\per\s} & -- \\
        & $\epsilon$ & $\num{1e-15}$ & --- & -- \\ \hline
    \end{tabular*}
    \end{threeparttable}

\vspace{6pt}
    \centering
    \begin{threeparttable}
    \caption[Thermophysical properties of nickel alloy 718.]{Thermophysical properties of nickel alloy 718.}
    \label{tab:properties_phase_in718}
    \footnotesize
    \begin{tabular*}{\linewidth}{@{}p{.30\linewidth}@{}p{.125\linewidth}@{}p{.335\linewidth}@{}p{.145\linewidth}@{}l@{}}
        \hline
        Property & Symbol & Value & Unit & Reference \\ \hline
        Molar mass & $M_\liq$ & $58$ & \si{\gram\per\mol} & -- \\
        Density (model value) & $\rho_\liq=\rho_\sol$ & $7433$ & \si{\kg\per\cubic\m} & \cite{mills2002recommended} \\
        Dynamic viscosity & $\mu_\liq$ & $\num{2.08e-4}\exp(5765/T)$ & \si{\Pa\s} & \cite{Andot1999ViscosityCommercial} \\
        Thermal conductivity & $k_\liq$ & $29.6$ & \si{\W\per\m\per\K} & \cite{mills2002recommended} \\
        & $k_\sol$ & $4.77+0.0175\,T$ (linear approximation) & \si{\W\per\m\per\K} & \cite{mills2002recommended} \\
        Specific heat capacity & $c_{p\liq}$ & $720$ & \si{\J\per\kg\per\K} & \cite{mills2002recommended} \\
        & $c_{p\sol}$ & $386+0.19\,T$ & \si{\J\per\kg\per\K} & \cite{mills2002recommended} \\
        Enthalpy of fusion & $\fusion{h}$ & $210$ & \si{\kJ\per\kg} & \cite{mills2002recommended} \\
        Enthalpy of evaporation & $\evapor{h}$ & $7340$ & \si{\kJ\per\kg} & \cite{CaoYuan2019In718} \\
        Melting temperature & $T_\melt$ & $1571$ & \si{\K} & \cite{mills2002recommended} \\
        Boiling temperature & $T_\boil$ & $3070$ & \si{\K} & \cite{Coen2022MeltPool} \\
        Evaporation coefficient & $\evapor{b}$ & $0.82$ & --- & \cite{Klassen2014Evaporation,anisimov1968evaporation} \\
        Surface tension at melting & $\gamma(T_\melt)$ & $1.63$ & \si{\N\per\m} & -- \\
        Temperature coefficient & $\dv*{\gamma}{T}$ & $\num{-1.0e-4}$ & \si{\N\per\m\per\K} & -- \\
        Refractive index & $n$ & $2.91$ & --- & \cite{Adachi2012handbook} \\
        Extinction index & $\kappa$ & $5.24$ & --- & \cite{Adachi2012handbook} \\
        \multirow{2}{=}{\raggedright Brinkman penalization parameters} & $K$ & $\num{5e8}$ & \si{\kg\per\cubic\m\per\s} & -- \\
        & $\epsilon$ & $\num{1e-15}$ & --- & -- \\ \hline
    \end{tabular*}
    \end{threeparttable}

\vspace{6pt}
    \centering
    \begin{threeparttable}
    \caption[Thermophysical properties of Ti--6Al--4V.]{Thermophysical properties of Ti--6Al--4V.}
    \label{tab:properties_phase_Ti64}
    \footnotesize
    \begin{tabular*}{\linewidth}{@{}p{.30\linewidth}@{}p{.125\linewidth}@{}p{.335\linewidth}@{}p{.145\linewidth}@{}l@{}}
        \hline
        Property & Symbol & Value & Unit & Reference \\ \hline
        Molar mass & $M_\liq$ & $47$ & \si{\gram\per\mol} & -- \\
        Density (model value) & $\rho_\liq=\rho_\sol$ & $3800$ & \si{\kg\per\cubic\m} & \cite{mills2002recommended} \\
        Dynamic viscosity & $\mu_\liq$ & $\num{6.36e-4}\exp(3221/T)$ & \si{\Pa\s} & \cite{Postovalov2003Viscosity} \\
        Thermal conductivity & $k_\liq$ & $-5.24+0.0177\,T$ & \si{\W\per\m\per\K} & \cite{Boivineau2006Ti64} \\
        & $k_\sol$ & $2.10+0.0144\,T$ & \si{\W\per\m\per\K} & \cite{mills2002recommended} \\
        Specific heat capacity & $c_{p\liq}$ & $1126$ & \si{\J\per\kg\per\K} & \cite{Boivineau2006Ti64} \\
        & $c_{p\sol}$ & $560+0.093\,T$ & \si{\J\per\kg\per\K} & \cite{mills2002recommended} \\
        Enthalpy of fusion & $\fusion{h}$ & $290$ & \si{\kJ\per\kg} & \cite{Boivineau2006Ti64} \\
        Enthalpy of evaporation & $\evapor{h}$ & $9820$ & \si{\kJ\per\kg} & \cite{Yang2021Absorption} \\
        Melting temperature & $T_\melt$ & $1903$ & \si{\K} & \cite{Yang2021Absorption} \\
        Boiling temperature & $T_\boil$ & $3560$ & \si{\K} & \cite{RoyalSocietyChemistryTitanium,Lide2010CrcHandbook} \\
        Evaporation coefficient & $\evapor{b}$ & $0.82$ & --- & \cite{Klassen2014Evaporation,anisimov1968evaporation} \\
        Surface tension at melting & $\gamma(T_\melt)$ & $1.30$ & \si{\N\per\m} & -- \\
        Temperature coefficient & $\dv*{\gamma}{T}$ & $\num{-1.0e-4}$ & \si{\N\per\m\per\K} & -- \\
        Refractive index & $n$ & $4.08$ & --- & \cite{Zenz2024MassOfFluid} \\
        Extinction index & $\kappa$ & $4.83$ & --- & \cite{Zenz2024MassOfFluid} \\
        \multirow{2}{=}{\raggedright Brinkman penalization parameters}& $K$ & $\num{5e8}$ & \si{\kg\per\cubic\m\per\s} & -- \\
        & $\epsilon$ & $\num{1e-15}$ & --- & -- \\ \hline
    \end{tabular*}
    \end{threeparttable}
\end{table}

\clearpage
\section{Ray-tracing algorithm pseudocode}\label{app:ray-tracing}
The complete implementation of the ray-tracing algorithm of Sec.~\ref{sec:ray-tracing} is given in Algorithm~\ref{alg:ray_tracing}, in which each of the eleven interaction cases of Fig.~\ref{fig:cases} is treated individually.
In the OpenFOAM tracking routines, each Lagrangian particle represents a ray or a branch of a ray. The increment $\Delta P$ in the absorption step is the contribution $\Delta P^i_{k,c}$ of the current branch to cell $c$ in Eq.~\eqref{eq:ovv2-Qc}. The tracked cell segment runs from $\bp$ to $\bx_{\rm f}$ and has length $\Delta s=\abs{\bx_{\rm f}-\bp}$. The parameter $\zeta_{\rm hit}$ locates the intersection of the ray with the interface plane, whereas $\ell_\met$ is the length used in the absorption step. For example, if the interface is crossed at $\zeta_{\rm hit}=1/4$, the ray travels $3\Delta s/4$ in the metal on entering it and $\Delta s/4$ on leaving it. For a nonparallel ray, a value of $\zeta_{\rm hit}$ outside $[0,1]$ places the intersection outside the segment. In Algorithm~\ref{alg:ray_tracing}, a parallel ray is classified by the sign of $(\bx_c-\bp)\vdot\bn$ without evaluating the quotient.

\begin{algorithm}
\caption{The ray-tracing algorithm.}
\label{alg:ray_tracing}
\begin{algorithmic}[1]
    \Require metal fraction tolerance $\alpha_\text{tol}$, power tolerance $P_\text{tol}$.
    \State Initialize the volumetric laser source of Eq.~\eqref{eq:ovv2-Qc} as $Q_{\laser,c}\gets0$ in each cell.
    \State Initialize one ray for each elementary area $\Delta\Sigma_i$ with $\bp=\bx_0(\vb*{\xi}_i)$, $\bs=\bs_0(\vb*{\xi}_i)$, and $P_0=P=P_0^i$ of Eq.~\eqref{eq:ovv2-Pi}.
    \ForAll{ray-tracing particles with current origin $\bp$ inside the current cell,
            direction of propagation $\bs$, initial power $P_0$, remaining power $P$,
            and a Boolean flag \VAR{isBeingAbsorbed} indicating that the particle is being absorbed}

        \State Find the exit point $\bx_{\rm f}$ along $\bs$ and set $\Delta s\gets\abs{\bx_{\rm f}-\bp}$.

        \Procedure{hitFace}{$\bx_{\rm f}$}
            \If{point $\bx_{\rm f}$ belongs to a boundary face}
                \State Terminate the particle.
            \Else
                \State Set $\bp\gets\bx_{\rm f}$ and continue in the neighboring cell.
            \EndIf
        \EndProcedure

        \Procedure{absorb}{$\ell_\met$}
            \State $f \gets \min(\ell_\met/\Delta{x}, \alpha)$, where $\Delta{x}$ is the element size of the current cell.
            \State $\Delta P \gets \min(P, f P_0)$, where $P_0$ is the power of the branch at its creation.
            \State $Q_{\laser,c} \gets Q_{\laser,c} + \Delta P/V_c$ and $P \gets P - \Delta P$, where $V_c$ is the current cell volume.
            \If{$P = 0$}
                \State Terminate the particle.
            \EndIf
        \EndProcedure

        \Procedure{addParticle}{$P$, $\bp$, $\bs$, \VAR{isBeingAbsorbed}}
            \State Add a new particle with initial position $\bp$ inside the current cell,
                direction of propagation $\bs$, remaining power $P$ and initial power $P_0=P$,
                and a Boolean flag \VAR{isBeingAbsorbed} indicating that the particle is being absorbed.
        \EndProcedure

        \Function{getPathToInterface}{$\bn$}
            \State \Return $\dfrac{(\bx_c-\bp)\vdot\bn}{(\bx_{\rm f}-\bp)\vdot\bn}$,
                where $\bx_c$ is the center of the VoF facet.
        \EndFunction

        \Function{pathGoesInsideGas}{$\cos\theta$, $\zeta_{\rm hit}$, $\bn$}
            \State \Return $(\cos\theta < 0 \AND \zeta_{\rm hit} \leq 0)
                \OR (\cos\theta > 0 \AND \zeta_{\rm hit} \geq 1)
                \OR (\cos\theta = 0 \AND (\bx_c-\bp)\vdot\bn > 0)$
        \EndFunction

        \Function{pathGoesInsideMetal}{$\cos\theta$, $\zeta_{\rm hit}$, $\bn$}
            \State \Return $(\cos\theta < 0 \AND \zeta_{\rm hit} \geq 1)
                \OR (\cos\theta > 0 \AND \zeta_{\rm hit} \leq 0)
                \OR (\cos\theta = 0 \AND (\bx_c-\bp)\vdot\bn \leq 0)$
        \EndFunction

        \If{$\alpha < \alpha_\text{tol}$}
            \If{\VAR{isBeingAbsorbed}}
                \RTcase\label{case:gas_only}
                \State \VAR{isBeingAbsorbed} $\gets$ \FALSE.
            \EndIf
            \State \Call{hitFace}{$\bx_{\rm f}$}.
        \ElsIf{$P < P_\text{tol}$}
            \RTcase\label{case:low_energy}
            \State \Call{absorb}{$\Delta s$}.
            \State \Call{hitFace}{$\bx_{\rm f}$}.
        \algstore{myalg}
\end{algorithmic}
\end{algorithm}

\begin{algorithm}
\begin{algorithmic}[1]
        \algrestore{myalg}
        \ElsIf{\VAR{isBeingAbsorbed}}
            \If{the current cell is the first absorbing cell}
                \RTcase\label{case:first_absorbing_cell}
                \State \Call{absorb}{$\Delta s$}
            \ElsIf{the current cell contains the VoF reconstructed interface with normal $\bn_{\rm VoF}$}
                \State $\cos\theta \gets \bs\vdot\bn_{\rm VoF}$
                    and set $\zeta_{\rm hit}$ to \Call{getPathToInterface}{$\bn_{\rm VoF}$} if $\cos\theta\ne0$.
                \If{\Call{pathGoesInsideGas}{$\cos\theta$, $\zeta_{\rm hit}$, $\bn_{\rm VoF}$}}
                    \RTcase\label{case:no_longer_absorb}
                    \State \VAR{isBeingAbsorbed} $\gets$ \FALSE.
                \Else
                    \RTcase\label{case:absorb_with_interface}
                    \If{\Call{pathGoesInsideMetal}{$\cos\theta$, $\zeta_{\rm hit}$, $\bn_{\rm VoF}$}}
                        \State $\ell_\met \gets \Delta s$.
                    \ElsIf{$\cos\theta > 0$}
                        \State $\ell_\met \gets (1-\zeta_{\rm hit})\Delta s$.
                    \Else
                        \State $\ell_\met \gets \zeta_{\rm hit}\Delta s$.
                    \EndIf
                    \State \Call{absorb}{$\ell_\met$}.
                \EndIf
            \Else
                \RTcase\label{case:absorb_without_interface}
                \State \Call{absorb}{$\Delta s$}.
            \EndIf
            \State \Call{hitFace}{$\bx_{\rm f}$}.
        \Else
            \State Set the interacting fraction $\chi \gets 1$.
            \If{the current cell contains the VoF reconstructed interface with normal $\bn_{\rm VoF}$}
                \State $\cos\theta \gets \bs\vdot\bn_{\rm VoF}$
                    and set $\zeta_{\rm hit}$ to \Call{getPathToInterface}{$\bn_{\rm VoF}$} if $\cos\theta\ne0$.
                \If{\Call{pathGoesInsideGas}{$\cos\theta$, $\zeta_{\rm hit}$, $\bn_{\rm VoF}$}}
                    \RTcase\label{case:no_hitting}
                    \State \Call{hitFace}{$\bx_{\rm f}$} and \textbf{continue}.
                \ElsIf{$\cos\theta > 0 \AND \zeta_{\rm hit} > 0$}
                    \RTcase\label{case:internal_hit}
                    \State $\bn_{\rm hit} \gets \bn_{\rm VoF}$.
                \Else
                    \RTcase\label{case:face_hit}
                    \State $\bn_{\rm hit} \gets \bn_\alpha$ and $\zeta_{\rm hit} \gets 0$.
                \EndIf
            \Else
                \State $\bn_{\rm hit} \gets \bn_\alpha$.
                \If{$\alpha > 1 - \alpha_\text{tol}$}
                    \RTcase\label{case:only_metal}
                    \State $\zeta_{\rm hit} \gets 0$.
                \Else
                    \RTcase\label{case:scatter_without_interface}
                    \State $\chi \gets \alpha$ and $\zeta_{\rm hit} \gets 1-\alpha$.
                \EndIf
            \EndIf

            \If{$\cos\theta \gets \bs\vdot\bn_{\rm hit} < 0$}
                \State \Call{hitFace}{$\bx_{\rm f}$} and \textbf{continue}.
            \EndIf

            \State $\bx_{\rm hit} \gets \bp + \zeta_{\rm hit}(\bx_{\rm f}-\bp)$ is the estimated ray--interface intersection.
            \State Evaluate $A_{\rm hit}$ and $\bs^{\rm r}$ from Eqs.~\eqref{eq:A}--\eqref{eq:Rperp} and \eqref{eq:ovv2-reflection} using the selected normal $\bn_{\rm hit}$.
            \State Calculate $P^{\rm r}$, $P^{\rm a}$, and $P^{\rm pass}$ from Eq.~\eqref{eq:ray-power-split}.
            \State \Call{addParticle}{$P^{\rm r}$, $\bx_{\rm hit}$, $\bs^{\rm r}$, \FALSE}.

            \State \Call{addParticle}{$P^{\rm a}$, $\bx_{\rm hit}$, $\bs^{\rm a}$, \TRUE},
                where $\bs^{\rm a}$ is calculated from Eq.~\eqref{eq:refraction}.

            \If{$P \gets P^{\rm pass} > 0$}
                \State \Call{hitFace}{$\bx_{\rm f}$}.
            \Else
                \State Move the particle to $\bx_{\rm hit}$ and terminate it.
            \EndIf
        \EndIf
    \EndFor
\end{algorithmic}
\end{algorithm}

\bibliographystyle{elsarticle-num}

\bibliography{biblio}

\end{document}